\documentclass[11pt]{article}
 \usepackage{jheppub}
\usepackage{amsmath,amssymb,amsfonts}
\usepackage{hyperref}
\usepackage{booktabs}
\usepackage{longtable}
\usepackage{xcolor}
\usepackage{graphicx}
\usepackage{tikz,subcaption}
\usetikzlibrary{arrows.meta,decorations.markings}

\providecommand{\Z}{\mathbb{Z}}
\newcommand{\hexcell}[1]{\draw[thick,fill=#1] (0,0) -- (1.5,0) -- (0.75,1.299) -- (-0.75,1.299) -- cycle;
  \draw[gray,thin] (1.5,0) -- (-0.75,1.299);}
\newcommand{\sqcell}[1]{\draw[thick,fill=#1] (0,0) rectangle (1.3,1.3);}
\newcommand{\fp}[1]{\fill[red] #1 circle (0.06);}
\newcommand{\fpo}[1]{\draw[red,fill=white] #1 circle (0.06);}

\title{Heterotic selection rules, sheet by sheet, line by line}

\author[a]{Paul-Konstantin Oehlmann}
\author[b,c]{Sunit A. Patil} 
\affiliation[a]{Department of Physics, University of California, Santa Barbara, CA 93106, USA
}  
\affiliation[b]{Department of Physics, Virginia Tech, Blacksburg, VA 24061, USA}
\affiliation[c]{Department of Biomedical Sciences and Pathobiology, Virginia Tech, Blacksburg, VA 24061, USA}
\emailAdd{oehlmann@ucsb.edu} 
\emailAdd{sunitpatil@vt.edu}

\abstract{  
In this work we explore selection rules across phases of $(2,2)$ heterotic string compactifications that originate from non-invertible symmetries on the 2D worldsheet, matching them explicitly to 4D $\mathcal{N}=1$ target-space physics which cannot be explained by usual group-like symmetries. We construct these 2D theories and their 4D target-space spectra explicitly in Landau--Ginzburg orbifolds deep in the non-geometric regime and obtain their transformations under non-invertible Verlinde and matrix-factorization lines. By matching non-Fermat worldsheet deformations to the 4D Higgs mechanism, we explore phases that preserve subsets of these selection rules. Showing that 2D non-invertible topological defect lines are preserved under mirror symmetry, we also probe large-volume phases, where the non-invertible symmetries are generally broken in the full CFT, yet holomorphy of the 4D superpotential can still preserve the vanishing tree-level couplings. We demonstrate this in several examples, including the quintic and models with a toroidal orbifold phase such as $T^6/\mathbb{Z}_6$-II. Finally, we construct a Kramers--Wannier-like duality defect via half-space gauging of mirror symmetry on the worldsheet itself. This defect line can persist at finite volume along special loci in the K\"ahler and complex-structure moduli space, where it relates classical and worldsheet instanton-corrected 4D Yukawa couplings.
}
\begin{document}

\maketitle

\section{Introduction}
\label{sec:intro}

A central goal of string phenomenology is to connect ten-dimensional string theory to four-dimensional particle physics, explaining the structure of the Standard Model (SM) within a UV-complete theory of quantum gravity and uncovering constraints on low-energy effective field theories. 

Considerable work has been done in several different frameworks, such as Type IIA and IIB model building~\cite{BlumenhagenCveticLangackerShiu2005,BlumenhagenKorsLustStieberger2007,IbanezUranga2012}, F-theory~\cite{BeasleyHeckmanVafa2009,DonagiWijnholt2011,Weigand2018,CveticKleversMayorgaPenaOehlmannReuter2015,CveticHalversonLinLiuTian2019}, and heterotic string compactifications on various backgrounds~\cite{BraunHeOvrutPantev2005,BouchardDonagi2006,AndersonGrayLukasPalti2011,AndersonGrayLukasPalti2012,BHLR2006,Lebedev}, where the construction of SM-like gauge groups and chiral matter has matured considerably.
Taking the next step, providing full moduli stabilization as well as computing explicit Yukawa couplings and higher-order superpotential interactions, has only become tractable in very recent times~\cite{DemirtasKimMcAllisterMoritz2020,DemirtasKimMcAllisterMoritzRiosTascon2021,McAllisterMoritzNallySchachner2024,ButbaiaEtAl2024,ConstantinEtAl2024,BerglundEtAl2024} due to progress in modern algebraic and numerical methods~\cite{BlesneagBuchbinderCandelasLukas2016,Ruehle2020,AshmoreHeOvrut2020,AndersonGerdesGrayKrippendorfRaghuramRuehle2021,DouglasLakshminarasimhanQi2020,LarforsLukasRuehleSchneider2022,DemirtasRiosTasconMcAllister2022}. 

However, even before computing those couplings explicitly, several structural puzzles have appeared in heterotic compactifications where large families of models exhibit vanishing Yukawa textures with no apparent symmetry or worldsheet reasoning~\cite{AndersonGray2021,AndersonGray2022,Gray2024,Gray2025}. An important question for those couplings is thus, if they are inherently ``stringy" in nature or just appear as accidental with no real UV origin. For perturbative theories, such as heterotic or Type II theories in a smooth Calabi-Yau however, there is generally no exact world sheet CFT known and thus a direct 2D way of inferring those symmetries is not possible from there. 

On the other hand, our understanding of symmetries has been vastly increased in the last few years, starting with higher form symmetries \cite{GKSW2015} to categorical generalization \cite{CordovaDumitrescuIntriligatorShao2022,McGreevy2023,SchaferNameki2023,BhardwajEtAl2023,Shao2023}. Understanding
and potentially classifying such symmetries in a D-dimensional theory is still a very active and ongoing research topic.

This picture on the other hand, looks much more complete in 2D theories, where symmetries and their various non-invertible and categorical generalizations have been understood far more broadly in recent times \cite{PetkovaZuber2000,FRS2002,BhardwajTachikawa2017,Chang2018,ThorngrenWang2021,KomargodskiOhmoriRoumpedakisSeifnashri2021}, as they are generated solely by
topological defect lines (TDLs) acting on local operators. This is great, as the string worldsheet is a 2D theory and it is thus natural to ask, what the fate of such 2D symmetries would be for the target space theory. Indeed, in \cite{Heckman,KaidiTachikawaZhang2024}
this question was answered, by showing that it would act as (non-invertible) global symmetry that is broken in quantum gravity and higher order (string-) loop effects. 
From that perspective, it is also clear that any 4D artifact of such non-invertible symmetries must be a symmetry that is only approximate in perturbative string theories, i.e.\ at the boundary of the (non-perturbative) M-theory moduli space, such as the heterotic string~\cite{Heckman,KaidiTachikawaZhang2024,CordovaOhmoriRudelius2022}. 

In four-dimensional $\mathcal{N}=1$ heterotic compactifications, however, this tree-level protection is remarkably robust: sphere amplitudes are exact to all orders in $\alpha'$ (including worldsheet instantons), and zeros of the holomorphic superpotential are protected to all orders in string perturbation theory by the $\mathcal{N}=1$ non-renormalization theorem, leaving only spacetime non-perturbative effects to lift them \cite{DineSeiberg1986}. While all these individual pieces are known, the direct dictionary from 2D to 4D symmetries has not yet been worked out.
 In order to do so, 4D $\mathcal{N}=1$ theories are a great starting point, as the low amount of supersymmetry does not completely fix the selection rules to begin with, while for heterotic theories with $(2,2)$ worldsheet SUSY in particular we still retain a large amount of control. 
 Thus we only need a good starting point where the string worldsheet is under control and has some non-trivial TDLs. 
This is possible at the Gepner point, deep in the stringy regime of Calabi--Yau moduli space, where we have a  $c=9$ superconformal field theory (SCFT) with an exactly solvable rational conformal field theory (RCFT) realized as the infrared fixed point of a Landau--Ginzburg orbifold (LGO)~\cite{VafaWarner1989,Martinec1989,BlaszczykOehlmann2016}. Hence, such theories are ideal starting points for finding non-invertible defect lines, as recently analyzed by C\'ordova and Rizi~\cite{CordovaRizi2023}.

In this work, we establish a concrete dictionary translating worldsheet TDLs of $(2,2)$ heterotic Gepner models into four-dimensional target-space selection rules and track their fate across phases of the $(2,2)$ theories, with the goal of finding slices of moduli space where some of the selection rules or their explicit vanishing terms may persist.
Before presenting the structure of the paper, we summarize our key results below:
\begin{itemize}
    \item We derive the explicit 4D target-space selection rule from the 2D TDLs and their actions on the primaries, and demonstrate its effectiveness in concrete five-point couplings at the Gepner point of the quintic. 

    \item
    We  show generally that mirror symmetry preserves the entire TDL category and verify this explicitly for the quintic.
    \item We match the breakdown of TDLs due to deformations of the worldsheet theory to the 4D Higgs mechanism and find that TDLs are generically broken for smooth large-volume compactifications. Due to strong non-renormalization theorems, vanishing couplings can still persist beyond the breakdown of the TDLs.
    \item We give a direct worldsheet realization of the 4D  group-theoretical selection rules in toroidal orbifold compactifications such as $T^6/\mathbb{Z}_6$-II, originating from deformation-invariant Verlinde and matrix-factorization lines. 
    \item We construct a duality defect by half-space gauging of mirror symmetry on the worldsheet itself and show that it is preserved at finite volume along special complex-structure deformations. 
\end{itemize}

The remainder of this paper is organized as follows. Section~\ref{sec:review} is devoted to reviewing Gepner models, Landau--Ginzburg orbifolds, their Verlinde lines, and the 4D heterotic massless spectrum. 
In Section~\ref{sec:4D_rules}, we extract 4D selection rules from the 2D lines and check the couplings against localization computations. 
In Section~\ref{sec:mirror}, we show that mirror symmetry preserves the TDL category and follow their breakdown to large volume. 
In Section~\ref{sec:orbifolds}, we study toroidal orbifold phases of certain Gepner models and match their 4D symmetries and selection rules explicitly to the 2D TDLs. 
In Section~\ref{sec:selfdual}, we construct the Greene--Plesser self-duality defect $D$ and analyze its effects on 4D physics.
We conclude with a summary and outlook in Section~\ref{sec:conclusions}. Four appendices provide technical details:  Appendix~\ref{app:altcomp} contains independent computations of the five-point couplings. Appendix~\ref{app:A4line} constructs the $\mathrm{Rep}(A_4)$ matrix-factorization defect; Appendix~\ref{app:spectrum} lists the complete massless spectra and symmetry labels of the Fermat quintic and $T^6/\mathbb{Z}_6$-II  (for $T^6/\mathbb{Z}_3$ see Table~\ref{tab:z3_full_spectrum}); and Appendix~\ref{app:toroidal} catalogs the surviving TDLs and self-mirror loci across Gepner models with toroidal orbifold phases.

\section{Review: LGOs, heterotic spectra and Verlinde lines}
\label{sec:review}

This section collects the background we need; none of it is new. We first recall Landau--Ginzburg orbifolds (LGOs) and their infrared description at the Fermat point, the Gepner model. We then explain how such a model defines a heterotic vacuum, how its massless spectrum and its symmetries are computed, and we present the spectrum of the quintic, our main example. Finally, we review the Verlinde lines of Gepner models, following C\'ordova and Rizi~\cite{CordovaRizi2023}, and what is known about such worldsheet symmetries in the target space. We end with deformations away from the Gepner point and their 4D interpretation as a Higgs mechanism. We keep details to a minimum and refer to the literature for them.

\subsection{Landau--Ginzburg orbifolds and Gepner models}
\label{subsec:worldsheet_prereq}

A two-dimensional $\mathcal{N}=(2,2)$ Landau--Ginzburg theory is defined by $r$ chiral superfields $x_1,\dots,x_r$ and a holomorphic superpotential $W(x_i)$~\cite{VafaWarner1989,Martinec1989,Cecotti1991}. For the theory to flow to a superconformal fixed point, $W$ has to be quasi-homogeneous, $W(\lambda^{q_i}x_i)=\lambda\,W(x_i)$. The weights $q_i$ are then the charges of $x_i$ under the left- and right-moving $U(1)_R$ symmetry, under which $W$ has charge one. The infrared SCFT has central charge
\begin{equation}
    c=\bar c=3\sum_{i=1}^r\left(1-2q_i\right),
    \label{eq:review_c}
\end{equation}
and its chiral ring of $(c,c)$ primaries is the Jacobian ring of $W$,
\begin{equation}
    \mathcal R_W=\mathbb C[x_1,\dots,x_r]\big/\left(\partial_1W,\dots,\partial_rW\right).
    \label{eq:review_jacobian}
\end{equation}
To obtain a string vacuum we need $c=9$ and integral $U(1)_R$ charges. The latter is achieved by orbifolding by $J:x_i\mapsto e^{2\pi iq_i}x_i$, the exponentiated R-charge. The resulting LGO is the Landau--Ginzburg phase of a gauged linear sigma model, whose other phase is a Calabi--Yau threefold, so the LGO describes a point deep in the stringy region of the Calabi--Yau moduli space~\cite{BlaszczykOehlmann2016}.

Our main example will be the Fermat quintic LGO, with five fields of charge $q_i=1/5$,
\begin{equation}
    W=\sum_{i=1}^5x_i^5,\qquad J:\ x_i\longmapsto e^{2\pi i/5}x_i ,
    \label{eq:review_quintic}
\end{equation}
and $c=5\cdot 3\cdot\frac35=9$. The Jacobian ring is generated by the monomials $x^a=\prod_ix_i^{a_i}$ with $a_i\in\{0,1,2,3\}$. Those of charge one, i.e.\ of degree five, are the $101$ marginal deformations of $W$. Geometrically, they are the complex-structure deformations $H^{2,1}(X)$ of the quintic threefold $X=\{W=0\}\subset\mathbb P^4$.

The point $W=\sum_ix_i^5$ is special because there the infrared theory is exactly solvable. Consider first a single field with $W=x^{k+2}$, so $q=1/(k+2)$. By~\eqref{eq:review_c} it flows to an SCFT with
\begin{equation}
    c_k=3\left(1-\frac{2}{k+2}\right)=\frac{3k}{k+2}<3 .
    \label{eq:review_ck}
\end{equation}
Unitary $\mathcal N=2$ SCFTs with $c<3$ are very constrained: their central charges must lie in the discrete series $c_k$, $k=1,2,\dots$, and they are realized by the $\mathcal N=2$ minimal models~\cite{Gepner1987}. The chiral ring $\mathbb C[x]/(x^{k+1})=\{1,x,\dots,x^k\}$, with charges $l/(k+2)$, agrees with the chiral primaries of the level-$k$ minimal model, which identifies the infrared fixed point~\cite{VafaWarner1989,Martinec1989}. The minimal model can be written as the coset
\begin{equation}
    \frac{\mathfrak{su}(2)_k\times\mathfrak u(1)_2}{\mathfrak u(1)_{k+2}},
    \label{eq:review_coset}
\end{equation}
so its representations are labeled by an $\mathfrak{su}(2)_k$ spin $a=l\in\{0,\dots,k\}$ and a $\mathfrak u(1)$ charge $c\in\mathbb Z_{2(k+2)}$. The parity $[a+c]\equiv a+c$ mod $2$ distinguishes the NS ($[a+c]=0$) and R ($[a+c]=1$) sectors. Conformal weights and $U(1)_R$ charges are
\begin{equation}
    h_{a,c}=\frac{a(a+2)-c^2}{4(k+2)}+\frac{[a+c]}{8}\ \bmod 1,\qquad
    q_{a,c}=\frac{c}{k+2}-\frac{[a+c]}{2}\ \bmod 2 ,
    \label{eq:review_weights}
\end{equation}
and the LG chiral primary $x^l$ is the representation $(a,c)=(l,l)$, with $h=q/2=\frac{l}{2(k+2)}$~\cite{Gepner1987,CordovaRizi2023}.

The minimal model is a rational CFT. It has finitely many primaries, which transform under the modular $S$-matrix
\begin{equation}
    S_{ac;\,a'c'}=\frac{1}{k+2}\,\sin\!\left(\frac{\pi(a+1)(a'+1)}{k+2}\right)e^{i\pi cc'/(k+2)}\,e^{-i\pi[a+c][a'+c']/2} .
    \label{eq:review_Smatrix}
\end{equation}
This is the rough reason why Gepner models have non-invertible symmetries. In a rational CFT with diagonal partition function, there is a topological line for every primary, the Verlinde line, which acts on the primaries through ratios of $S$-matrix elements~\cite{PetkovaZuber2000,FRS2002}. By~\eqref{eq:review_Smatrix}, the lines of the minimal model are products of three pieces: a phase from $\mathfrak u(1)_{k+2}$, a sign from the NS/R parity, and a part from $\mathfrak{su}(2)_k$. The first two are invertible symmetries that are already visible in the Landau--Ginzburg model, for example the phase rotation $x\mapsto e^{2\pi i/(k+2)}x$. The $\mathfrak{su}(2)_k$ part is new. It cannot be seen in the Lagrangian, and it gives non-invertible lines, which we discuss in Section~\ref{subsec:verlinde_review}.\footnote{In the Landau--Ginzburg model these lines can be described as matrix factorizations of $W(x)-W(y)$~\cite{BrunnerRoggenkamp2007}.}

For a Fermat superpotential $W=\sum_ix_i^{k_i+2}$ the fields do not interact, so the infrared theory is a product of minimal models. Together with the $J$ orbifold this gives the Gepner model $\prod_i(k_i)$: the tensor product of minimal models with aligned NS and R sectors, projected onto integral total $U(1)_R$ charge~\cite{Gepner1987,Gepner1988}. The Gepner model is the exact worldsheet CFT at the Fermat point of the LGO. For the quintic it is $(3)^5$, with $c=5\,c_3=9$. Once $W$ is deformed away from the Fermat point the theory is no longer rational and the Verlinde lines need not survive. 

The Fermat superpotential has a larger group of phase symmetries,
\begin{equation}
    G_{\max}=\prod_{i=1}^r\mathbb Z_{k_i+2},\qquad g_n:\ x_i\longmapsto e^{2\pi i\,n_iq_i}x_i ,
    \label{eq:review_Gmax}
\end{equation}
which contains $J=g_{(1,\dots,1)}$. One can also orbifold by a larger subgroup $H\subseteq G_{\max}$ that contains $J$. Spacetime supersymmetry is preserved if $\sum_in_iq_i\in\mathbb Z$ for all elements of $H$~\cite{Vafa1989LG,IntriligatorVafa1990}. The twisted sectors of such an orbifold carry a dual ``quantum'' symmetry $\hat H$, which acts on them by phases~\cite{Vafa1989}. The most important example is the Greene--Plesser construction of the mirror~\cite{GreenePlesser1990}. For the quintic, $H$ is the largest such group, $H/\langle J\rangle\cong\mathbb Z_5^3$. Table~\ref{tab:review_LGO_fields} lists the fields and the orbifold actions of both models.

\begin{table}[t]
\begin{center}
\small
\begin{minipage}[t]{0.32\textwidth}\centering
quintic LGO\\[3pt]
\begin{tabular}{c|c}
\toprule
 & $q_R$ \\
\midrule
$x_1$ & $\tfrac15$ \\
$x_2$ & $\tfrac15$ \\
$x_3$ & $\tfrac15$ \\
$x_4$ & $\tfrac15$ \\
$x_5$ & $\tfrac15$ \\
\bottomrule
\end{tabular}
\end{minipage}
\begin{minipage}[t]{0.48\textwidth}\centering
mirror quintic LGO\\[3pt]
\begin{tabular}{c|c|ccc}
\toprule
 & $q_R$ & $\Z_5^{(1)}$ & $\Z_5^{(2)}$ & $\Z_5^{(3)}$ \\
\midrule
$x_1$ & $\tfrac15$ & $\phantom{-}0$ & $\phantom{-}0$ & $\phantom{-}0$ \\
$x_2$ & $\tfrac15$ & $\phantom{-}0$ & $\phantom{-}0$ & $\phantom{-}1$ \\
$x_3$ & $\tfrac15$ & $\phantom{-}0$ & $\phantom{-}1$ & $\phantom{-}0$ \\
$x_4$ & $\tfrac15$ & $\phantom{-}1$ & $\phantom{-}0$ & $\phantom{-}0$ \\
$x_5$ & $\tfrac15$ & $-1$ & $-1$ & $-1$ \\
\bottomrule
\end{tabular}
\end{minipage}
\end{center}
\caption{Worldsheet fields of the quintic LGO and of its Greene--Plesser mirror. Both have $W=\sum_ix_i^5$ and are orbifolded by $J$, generated by $q_R$; the mirror has three further $\Z_5$ orbifolds, with the charges listed (in units of $2\pi i/5$).}
\label{tab:review_LGO_fields}
\end{table}

The Fermat superpotential is invariant under all of these actions: $x_i^5$ has $q_R=1$, and under every $\Z_5^{(j)}$ it carries charge $5Q_{ij}\equiv0$. The table also shows how the orbifold restricts the deformations. A degree-five monomial $x^a$ carries the charges $(a_4-a_5,\,a_3-a_5,\,a_2-a_5)$ under $\Z_5^3$, so it is invariant iff $a_2\equiv a_3\equiv a_4\equiv a_5$ mod $5$. Apart from the five Fermat terms, the only such monomial is $P=x_1x_2x_3x_4x_5$.  The mirror therefore has a single complex-structure deformation, $W\to W-5\psi P$, which is mirror to the K\"ahler modulus of the quintic, while the $101$ quintic deformations reappear as twisted states of the mirror. As CFTs the two models are isomorphic, up to the mirror automorphism $\omega:(J_L,G_L^\pm,T_L)\mapsto(-J_L,G_L^\mp,T_L)$ that exchanges the $(c,c)$ and $(a,c)$ rings~\cite{GreenePlesser1990}. We come back to this in Section~\ref{sec:mirror}. 

\subsection{The heterotic string and its 4D spectrum}
\label{subsec:spacetime_prereq}

An internal $c=\bar c=9$ SCFT defines a four-dimensional $\mathcal N=1$ vacuum of the $E_8\times E_8$ heterotic string. This needs less worldsheet symmetry than type II: right-moving $\mathcal N=2$ superconformal symmetry, whose spectral flow builds the spacetime supercharge, and a left-moving $U(1)$ current, which combines with left-moving gauge fermions into $E_6$~\cite{Gepner1987,DistlerGreene1988,DixonKaplunovskyLouis1990}. An LGO has $(2,2)$ supersymmetry. It gives the standard embedding, in which the gauge bundle is the tangent bundle of the Calabi--Yau, and the gauge group is $E_6\times E_8$. The charged matter consists of $h^{2,1}$ multiplets in the $\mathbf{27}$, which come from the $(c,c)$ ring and are the complex-structure deformations, and $h^{1,1}$ multiplets in the $\overline{\mathbf{27}}$, which come from the $(a,c)$ ring and are the K\"ahler deformations~\cite{DistlerGreene1988}. The $E_6$ singlets include the same $h^{2,1}+h^{1,1}$ moduli and the bundle moduli $h^1(\mathrm{End}\,T_X)$, which deform the gauge bundle away from the standard embedding but keep $(0,2)$ supersymmetry. For the quintic these are $101$ $\mathbf{27}$s, one $\overline{\mathbf{27}}$ and $101+1+224$ singlets.

\label{subsec:spectrum_method}
The massless spectrum of an LGO can be computed directly, with the method of Kachru and Witten~\cite{KachruWitten1993}. We use its implementation in \texttt{LGOR}~\cite{BlaszczykOehlmann2016} and only sketch the main steps here, referring to~\cite[Sec.~2]{BlaszczykOehlmann2016} for details. The LG theory is completed to a critical heterotic string by the light-cone fields of $\mathbb R^{1,3}$, ten left-moving fermions that give $SO(10)$, and an $E_8$ lattice. The GSO projection keeps the states with
\begin{equation}
    \hat g\equiv e^{-\pi i\,(J_0^-+F)}=1 ,
    \label{eq:review_GSO}
\end{equation}
where $J_0^-$ is the left-moving R-charge and $F$ the fermion number. It projects onto integral left- and right-moving R-charges, which gives spacetime supersymmetry and enhances $SO(10)\times U(1)$ to $E_6$~\cite{Gepner1988}. Since the $q_i$ are rational, $\hat g$ has a finite order $N$ ($N=10$ for the quintic), and we have to include the twisted sectors $T(k_0)$, $k_0=0,\dots,N-1$. Every further orbifold by a $\Z_{n_j}$ phase symmetry, such as those of the mirror quintic, adds a twist label of its own, and a general sector is $T(k_0;k_1,\dots)$. In this sector the boson $\phi_i$ and the left-moving fermion $\psi_i$ of $x_i$ have their modes shifted by
\begin{equation}
    \nu_i=\frac{k_0\,q_i}{2}+\sum_jk_jQ_{ij}\ \bmod 1,\qquad
    \tilde\nu_i=\frac{k_0\,(q_i-1)}{2}+\sum_jk_jQ_{ij}\ \bmod 1,
    \label{eq:review_shifts}
\end{equation}
where $Q_{ij}$ is the $\Z_{n_j}$ charge of $x_i$. The twisted vacuum $|k_0;k_1,\dots\rangle$ acquires an energy and charges that follow from these shifts~\cite[eqs.~(2.4)--(2.9)]{BlaszczykOehlmann2016}.

The massless states are then obtained in three steps. In every sector, we act with the oscillators of $\phi_i$, $\psi_i$ and their conjugates on the vacuum and keep the states of zero energy. Of these, we keep the states that are invariant under the GSO projection and under all further orbifold projections. Finally, the massless states are the cohomology of the right-moving supercharge, which raises $q_+$ by one unit. On the states that can contribute it reduces to its superpotential part~\cite{KachruWitten1993},
\begin{equation}
    \bar Q_+=\oint\psi^i_-\,\partial_iW(\phi),\qquad
    \mathcal H_{\text{massless}}=\frac{\ker\bar Q_+}{\operatorname{im}\bar Q_+} .
    \label{eq:review_cohomology}
\end{equation}
In the untwisted sector the bosonic zero modes generate polynomials in the $x_i$, and $\bar Q_+$ maps a state with a fermion zero mode $\bar\psi_i$ to $\partial_iW$ times the state without it. The cohomology is therefore the Jacobian ring~\eqref{eq:review_jacobian}: states proportional to some $\partial_iW$ are exact and drop out. In a twisted sector only the untwisted fields have zero modes, and the same happens with the Jacobian ring of $W$ restricted to these fields. This makes the dependence on $W$ explicit. A new term in $W$ changes the ideal $(\partial_iW)$, so states that are massless at the Fermat point can pair up and become massive. This is the worldsheet version of the Higgs mechanism that we meet in Section~\ref{sec:4D_rules}.

The 4D quantum numbers are read off from the left and right charges $(q_-,q_+)$. The left charge combines $SO(10)$ representations into $E_6$ ones,
\begin{equation}
    \mathbf{78}\to\mathbf{45}_0\oplus\mathbf{16}_{-3/2}\oplus\overline{\mathbf{16}}_{3/2}\oplus\mathbf 1_0,\qquad
    \mathbf{27}\to\mathbf{16}_{-1/2}\oplus\mathbf{10}_{1}\oplus\mathbf 1_{-2},
    \label{eq:review_E6}
\end{equation}
whose components typically come from different twisted sectors. For instance, the gauginos of $E_6$ are spread over $T(0)$, $T(1)$ and $T(2)$. The right charge fixes the 4D Lorentz representation: states with $q_+=-\frac12$ are the fermions of chiral multiplets, and those with $q_+=-\frac32$ are gauginos~\cite{KachruWitten1993,BlaszczykOehlmann2016}.

\label{subsec:symmetries}
Besides the topological lines of Section~\ref{subsec:verlinde_review}, a few ordinary symmetries of the worldsheet theory will be important throughout. All of them become symmetries of the 4D theory, and we always have to check whether they already explain a vanishing coupling. The first is the R-symmetry itself. Since $W$ must have R-charge one, the only allowed deformations are quasi-homogeneous of the same degree, i.e.\ all degree-five polynomials for the quintic. At the Fermat point the phase symmetries $G_{\max}$ of~\eqref{eq:review_Gmax} that are not gauged act as discrete symmetries. In the heterotic string they are part of a continuous group. Each field $x_i$ has its own left-moving phase rotation at the Fermat point which yields a $U(1)_i$ symmetry with charge $q^i$ which is due to the $U(1)$ of the left-moving $\mathcal N=2$ algebra of the $i$-th minimal model, with current $\mathcal J_i$. On the components of $x_i$ and their conjugates this acts as 
\begin{equation}
    q^i(\phi_i)=q_i,\qquad q^i(\psi_i)=q_i-1,\qquad q^i(\bar\phi_i)=-q_i,\qquad q^i(\bar\psi_i)=1-q_i,\qquad \sum_iq^i=q_- ,
    \label{eq:review_qi}
\end{equation}
while all other fields are neutral.  The sum $q_-$ is the left R-charge, i.e.\ the $U(1)$ inside $E_6$. Each $U(1)_i$ gives a 4D gauge boson~\cite{BlaszczykOehlmann2016}, and the $r-1$ combinations orthogonal to the $E_6$ one form the extra gauge group $U(1)^{r-1}$. However, these additional factors are not automatically orthogonal in the LGO description. 
Orthogonality and normalization are measured by the two-point functions of the currents,
\begin{equation}
 \mathcal J_i(z)\,\mathcal J_j(0)\sim\frac{c_i}{3}\,\frac{\delta_{ij}}{z^2},
    \label{eq:review_JJ}
\end{equation} 
so the combination $\sum_ia_iq^i$ is orthogonal to $q_-$ iff $\sum_ia_ic_i=0$. For the quintic all $c_i=\frac95$, and we use the integral basis
\begin{equation}
    U_k=5\left(q^{k+1}-q^1\right),\quad k=1,\dots,4,\qquad\Rightarrow\qquad
    Q(x_1)=(-1,-1,-1,-1),\quad Q(x_{k+1})=e_k ,
    \label{eq:quintic_U1}
\end{equation}
with $\langle U_kU_l\rangle=15\,(1+\delta_{kl})$ in the normalization of~\eqref{eq:review_JJ}. We write $Q_i\equiv Q(x_i)$ and $Q(d)=\sum_id_iQ_i$ for a monomial $x^d$. Note that each twisted sector, maps to an additional discrete (non-R) symmetry in 4D, as each correlator must be orbifold invariant and thus all twist sector labels must sum up to zero. 
Finally, identical superpotential terms may also be permuted, realizing additional non-Abelian permutation symmetries. For the quintic this gives $S_5$, which acts on the lines below by $W_i\mapsto W_{\sigma(i)}$.

The 4D R-symmetry is more subtle, because spacetime supersymmetry is not manifest on the worldsheet. It has to act with the same charge on all gauginos, which however sit in different twisted sectors
and thus highlights a mixing of the discrete R-and non-R symmetries. 
The linear combination that does this is the quantum R-symmetry  \cite{DistlerKachru1994}, with the correction for non-abelian enhancements of~\cite{BlaszczykOehlmann2016}
\begin{equation}
    Q^R_{3N}=3k_0-2q_-+\sum_in_iq^i\ \bmod 3N ,
    \label{eq:QR}
\end{equation}
where $k_0$ is the twist label\footnote{The non-Abelian enhancement occurs only for the $(1)^9$ Gepner model in Section~\ref{sec:z3control}.}. The gauginos with $q_+=-\frac32$ have $Q^R_{3N}=3$, i.e.\ $-3$ for the left-handed ones, superpotential terms have $Q^R_{3N}=-6$, and the R-charge of a chiral superfield is that of its fermion minus $3$. 
 For the quintic $N=10$ and no correction is needed, so
\begin{equation}
    \Z_{30}^R:\quad Q^R_{30}=3k_0-2q_-\bmod 30 \, .
    \label{eq:QR_quintic} 
\end{equation}
We can now collect the spectrum of the quintic, which we use throughout the paper. We find the gauge group $E_6\times E_8\times U(1)^4$ with $101$ $\mathbf{27}$s, one $\overline{\mathbf{27}}$ and $330$ singlets, in agreement  with \cite{KachruWitten1993}.
Table~\ref{tab:spectrum} summarizes all non-trivial $E_6$ representations and their quantum numbers 
up to $S_5$ permutations. We also give the 
Fibonacci labels non-trivial transformations under the five 2D-non invertible symmetry factors as derived in Section~\ref{subsec:verlinde_review}. The complete list of states, which includes all 330 singlets is given in the Appendix~\ref{app:spectrum}. 
\begin{table}[t]
\centering\small
\setlength{\tabcolsep}{5pt}
\begin{tabular}{@{}lrlcc@{}}
\toprule
 \qquad Fib$^5$ label& \# & example & $U(1)^4$ & $Q^R_{30}$\\
\midrule
$\mathbf{27}$, $(1,\tau,1,1,1)$ & 20 & $x_1^3x_2^2$ & $(-1,-3,-3,-3)$ & $28$\\
$\mathbf{27}$, $(1,\tau,\tau,1,1)$ & 30 & $x_1^3x_2x_3$ & $(-2,-2,-3,-3)$ & $28$\\
$\mathbf{27}$, $(\tau,\tau,\tau,1,1)$ & 30 & $x_1^2x_2^2x_3$ & $(0,-1,-2,-2)$ & $28$\\
$\mathbf{27}$, $(\tau,\tau,\tau,\tau,1)$ & 20 & $x_1^2x_2x_3x_4$ & $(-1,-1,-1,-2)$ & $28$\\
$\mathbf{27}$, $(\tau,\tau,\tau,\tau,\tau)$ & 1 & $x_1x_2x_3x_4x_5$ & $(0,0,0,0)$ & $28$\\
\midrule
$\overline{\mathbf{27}}$, $(\tau,\tau,\tau,\tau,\tau)$ & 1 & twisted, $T(4)$ & $(0,0,0,0)$ & $8$\\
\bottomrule
\end{tabular}
\caption{The $E_6$ charged matter of the heterotic quintic at the Gepner point up to $S_5$ permutations
with total number $\#$. We give $\mathbb{Z}_{30}^R$-charges, $U(1)^4$ and Fibonacci labels ( explained in Section~\ref{sec:4D_rules}) on which the $S_5$ permutation act.}
\label{tab:spectrum}
\end{table}

\subsection{Topological defect lines in Gepner models}
\label{subsec:verlinde_review}

A topological defect line (TDL) $L$ is a line operator that commutes with the left- and right-moving stress tensors. It can therefore be moved freely on the worldsheet without changing correlators~\cite{PetkovaZuber2000,FRS2002,BhardwajTachikawa2017,Chang2018}. Lines can be fused, $L_x\times L_y=\sum_zN_{xy}^{\ z}L_z$. Shrinking a loop of $L$ around a local operator $\mathcal O$ gives back $\mathcal O$ times a number $\lambda_L(\mathcal O)$, and an empty loop gives the quantum dimension $\langle L\rangle$. A line is invertible, i.e.\ an ordinary symmetry, iff $\langle L\rangle=1$, and then $\lambda_L$ is a character. For $\langle L\rangle>1$ the line is non-invertible and its eigenvalues are not multiplicative. If moreover $\langle L\rangle^2\notin\mathbb Z$, the line cannot be obtained from a group symmetry by gauging~\cite{Chang2018}.

As explained in Section~\ref{subsec:worldsheet_prereq}, a minimal model has one Verlinde line for every primary, and the non-invertible part of these lines comes from $\mathfrak{su}(2)_k$. A line $L_r$, $r\in\{0,\dots,k\}$, acts on a primary of spin $l$ by
\begin{equation}
    \lambda_{L_r}(l)=\frac{\sin \left(\frac{\pi(r+1)(l+1)}{k+2}\right)}{\sin\left(\frac{\pi(l+1)}{k+2}\right)},\qquad
    \langle L_r\rangle=\frac{\sin \left(\frac{\pi(r+1)}{k+2}\right)}{\sin\left(\frac{\pi}{k+2}\right)},
    \label{eq:su2k_lines}
\end{equation}
and the lines fuse like the $\mathfrak{su}(2)_k$ representations. With $t_{\min}=|r-s|$ and $t_{\max}=\min(r+s,\,2k-r-s)$,
\begin{equation}
    L_r\times L_s=L_{t_{\min}}+L_{t_{\min}+2}+\dots+L_{t_{\max}} .
    \label{eq:su2k_fusion}
\end{equation}
$L_0$ and $L_k$ are invertible, with $L_k\times L_k=1$, while all other $L_r$ are non-invertible. Table~\ref{tab:su2k_examples} lists the first four levels. For $k=1$ all lines are invertible, so a model built only from $k=1$ factors, like the $1^9$ model of Section~\ref{sec:orbifolds}, has no non-invertible Verlinde lines. For $k=2$, $L_1$ is the Kramers--Wannier line of the Ising model, a Tambara--Yamagami line for $\Z_2$~\cite{TambaraYamagami1998}. For $k=3$, $L_2$ generates the Fibonacci category, the simplest fusion category that is not related to any group~\cite{Ostrik2003}. For k=3 the four lines are the Fibonacci lines $\{1, L_2\}$ times the invertible $\mathbb{Z}_2$ which is generated by $L_3$, which we write as $Fib \times \mathbb{Z}_2$. Only $L_2$ (and $L_1 = L_2 L_3$) is genuinely non-invertible.
For $k=4$, the even lines have the fusion rules of $\mathrm{Rep}(S_3)$, and they appear in the $\Z_6$-II example of Section~\ref{sec:orbifolds}.

\begin{table}[t]
\centering\small
\renewcommand{\arraystretch}{1.2}
\begin{tabular}{@{}c|ccll@{}}
\toprule
$k$ & line & $\langle L\rangle$ & fusion & category\\
\midrule
1 & $L_1$ & $1$ & $L_1^2=1$ & $\Z_2$\\
\midrule
2 & $L_1$ & $\sqrt2$ & $L_1^2=1+L_2$ & Ising\\
  & $L_2$ & $1$ & $L_2^2=1$,\ \ $L_1L_2=L_1$ & \\
\midrule
3 & $L_1$ & $\varphi$ & $L_1=L_2L_3$ & $\mathrm{Fib}\boxtimes\Z_2$\\
  & $L_2$ & $\varphi$ & $L_2^2=1+L_2$ & \\
  & $L_3$ & $1$ & $L_3^2=1$ & \\
\midrule
4 & $L_1$ & $\sqrt3$ & $L_1^2=1+L_2$,\ \ $L_1L_2=L_1+L_3$ & \\
  & $L_2$ & $2$ & $L_2^2=1+L_2+L_4$,\ \ $L_2L_4=L_2$ & even part $\mathrm{Rep}(S_3)$ \\
  & $L_3$ & $\sqrt3$ & $L_3=L_1L_4$ & \\
  & $L_4$ & $1$ & $L_4^2=1$ & \\
\bottomrule
\end{tabular}
\caption{The $\mathfrak{su}(2)_k$ lines for $k\le4$, with quantum dimensions~\eqref{eq:su2k_lines} and fusion rules~\eqref{eq:su2k_fusion}. $\varphi=\frac{1+\sqrt5}{2}$ is the Golden ratio.}
\label{tab:su2k_examples}
\end{table}

For the quintic we need the case $k=3$ in more detail. With the labels $(a,c)$ of~\eqref{eq:review_weights}, the $40$ Verlinde lines $L_{r,s}$ of the minimal model act as~\cite{CordovaRizi2023}
\begin{equation}
    L_{r,s}\,\Phi_{a,c}=\frac{\sin \left(\frac{\pi(r+1)(a+1)}{5}\right)}{\sin\left(\frac{\pi(a+1)}{5}\right)}\;e^{i\pi sc/5}\,e^{-i\pi[r+s][a+c]/2}\;\Phi_{a,c},
    \label{eq:review_verlinde_action}
\end{equation}
which is $S_{rs;ac}/S_{00;ac}$ by~\eqref{eq:review_Smatrix}. The lines with $r\in\{0,3\}$ form the invertible group $\Z_{20}$, and every other line is $L_{2,0}$ times an invertible one. Hence the fusion ring is $\mathrm{Fib}\boxtimes\Z_{20}$ .

\label{subsec:cordova_rizi_review}
Not all of these lines are symmetries of the Gepner model, and even fewer of the heterotic string. C\'ordova and Rizi worked out which ones are, and how they behave under deformations~\cite{CordovaRizi2023}. A line first has to commute with the $\mathcal N=2$ superconformal algebra. The supercurrents $G^\pm$ map the two coset halves of an $\mathcal N=2$ representation into each other, and $L_{r,s}$ acts on them with a relative sign $(-1)^{r+s}$, so only the lines with $r+s$ even are supersymmetric. For $k=3$ they form  $\mathrm{Fib}\boxtimes\Z_{10}$ , where $\Z_{10}$ is generated by the LG phase $L_{0,2}$ and the NS/R parity $L_{3,5}$. The latter are just
 the phase $x\mapsto e^{2\pi i/5}x$ of the superpotential $W=x^5$ and the fermion parity of the factor, so they are not new symmetry factors. Next, the Gepner model is an orbifold of the product of minimal models by simple currents, which align the NS and R sectors and implement the $J$ projection. A product of minimal-model lines descends to the orbifold, with the same eigenvalues, if it has trivial monodromy with respect to these currents. Otherwise it has to be dressed with the dual quantum symmetries~\cite{FRS2002,CordovaRizi2023}. For the quintic, a general line of the Gepner model then acts on a state in the twisted sector $A$ with quantum-symmetry charge $x$ as
\begin{equation}
    L_{\{r_i,s_i\};B,\eta}\,\Phi_{\{a_i,c_i\},A,x}=\zeta_{AB}\,e^{2\pi i\eta x/5}\prod_{i=1}^5\frac{S_{r_is_i;a_ic_i}}{S_{00;a_ic_i}}\,\Phi_{\{a_i,c_i\},A,x},
    \label{eq:review_gepner_lines}
\end{equation}
where $B$ and $\eta$ label the dressing of the line and $\zeta_{AB}$ is a phase. Finally, a line stays topological after a marginal deformation by an operator $\mathcal O$ iff it can be moved through $\mathcal O$ without leaving a junction behind, which happens exactly when it acts on $\mathcal O$ by its quantum dimension,
\begin{equation}
    \lambda_L(\mathcal O)=\langle L\rangle .
    \label{eq:review_CR_criterion}
\end{equation}
Such a line commutes with the deformation to all orders in conformal perturbation theory and remains a topological line of the deformed, no longer rational, CFT~\cite{CordovaRizi2023}.  For the quintic, C\'ordova and Rizi find that the K\"ahler modulus breaks all non-invertible lines, while some of them survive on loci in complex-structure moduli space.

\label{subsec:quintic_fib}
In the quintic Gepner model $(3)^5$ this leaves five Fibonacci lines, one in each factor,
\begin{equation}
    W_i\equiv L^{(i)}_{2,0},\qquad W_i\times W_i=1+W_i,\qquad\langle W_i\rangle=\varphi,\qquad i=1,\dots,5 .
    \label{eq:review_Wi_def}
\end{equation}
$L_{2,0}$ has trivial monodromy with every simple current of a $k=3$ factor~\cite{CordovaRizi2023}. The $W_i$ therefore need no dressing and survive all the projections that build the heterotic string (orbifold, GSO, spectral flow), as well as the Greene--Plesser orbifold of the mirror (Sections~\ref{sec:4D_rules} and~\ref{sec:mirror}). By~\eqref{eq:review_verlinde_action}, $W_i$ acts on a primary only through its spin $l_i$ in factor $i$, with the two values of Table~\ref{tab:review_W_eigenvalues}. Every state therefore carries a label $f\in\{1,\tau\}^5$, with $f_i=\tau$ iff $l_i\in\{1,2\}$. For the $\mathbf{27}$ on $x^d$ this means $f_i=\tau$ iff $d_i\in\{1,2\}$, while the $\overline{\mathbf{27}}$ and the K\"ahler singlets $K_i$ carry $\tau$ in every factor (Table~\ref{tab:spectrum} and Appendix~\ref{app:spectrum}).

\begin{table}[t]
\centering
\begin{tabular}{@{}lcccc@{}}
\toprule
spin $l$ in factor $i$ & $0$ & $1$ & $2$ & $3$\\
chiral primary & $1$ & $x_i$ & $x_i^2$ & $x_i^3$\\
\midrule
eigenvalue of $W_i$ & $\varphi$ & $-1/\varphi$ & $-1/\varphi$ & $\varphi$\\
label & $1$ & $\tau$ & $\tau$ & $1$\\
\bottomrule
\end{tabular}
\caption{Action of the Fibonacci line $W_i$ on the primaries of factor $i$ and their associated labels.}
\label{tab:review_W_eigenvalues}
\end{table}

The eigenvalues are not multiplicative: $\lambda(x)\lambda(x^2)=1/\varphi^2$, while $\lambda(x^3)=\varphi$. What is preserved instead is the fusion $\tau\times\tau=1+\tau$. Applied to deformations,~\eqref{eq:review_CR_criterion} says that the K\"ahler modulus, with $\tau$ in every factor, breaks all five lines, while a complex-structure deformation $x^d$ preserves $W_i$ at first order iff $d_i\in\{0,3\}$. We come back to deformations in Section~\ref{subsec:higgsing}.

So, the non-invertible symmetry fusion rule, becomes also a selection rule in 4D. A key question, that was considered  \cite{Heckman,KaidiTachikawaZhang2024} was what may be the fate of those selection rule in a quantum gravity.
There are no global symmetries in quantum gravity and a worldsheet symmetry that can be gauged becomes a gauge symmetry in spacetime, like the $U(1)^4$ above. An intrinsically non-invertible line such as $W_i$, with $\langle W_i\rangle^2\notin\mathbb Z$, cannot be gauged in this way, and in spacetime it acts only as a selection rule on string amplitudes~\cite{Heckman,KaidiTachikawaZhang2024} so it appears rather as a global symmetry that should be absent. 
There is no contradiction here however, as on the sphere, a loop of $L$ around one vertex operator can be pulled around the back of the sphere until it surrounds all the others, which we will use explicitly in the next sections.

 Tree-level amplitudes, which are sphere correlators, therefore obey the selection rules of $L$. On a surface of higher genus the loop can wrap non-contractible cycles such as the handles. Thus the higher string loops in general violate the rule~\cite{Heckman}. So a non-invertible worldsheet line gives an approximate symmetry of the 4D effective theory.

In the heterotic string this approximate symmetry is actually of very high degree: Sphere correlators are exact in $\alpha'$, including all worldsheet instantons, so the selection rules hold to all orders in the field insertions and in $\alpha'$ at string tree level. Zeros of the superpotential are moreover protected against string loops by $\mathcal N=1$ non-renormalization theorems. They can be introduced only by spacetime non-perturbative effects, such as NS5-brane instantons or gaugino condensation, which are of order $e^{-8\pi^2/g^2}$ with $g^2\propto g_s^2$ and hence invisible at any order of string perturbation theory. Invertible symmetries of the LGO, such as the quantum $\mathbb Z_{30}^R$, survive these effects as long as they are free of anomalies, which is the case for the instanton configurations allowed by anomaly cancellation in string theory~\cite{DistlerKachru1994}. The non-invertible lines are already broken at one string loop, so nothing protects the superpotential zeros they enforce beyond perturbation theory, and spacetime instantons can in principle introduce them. Constraints on the K\"ahler potential, on the other hand, hold only at tree level.

\subsection{Deformations and Higgsing}
\label{subsec:higgsing}  
\begin{figure}[t]
\centering
\begin{tikzpicture}[scale=1.0]
\fill[green!7] (0,0) rectangle (7.2,4.6);
\fill[blue!9] (0,0) rectangle (2.8,4.6);
\draw[-{Stealth[length=2.5mm]},thick] (0,0)--(7.6,0) node[below left]{K\"ahler $t$};
\draw[-{Stealth[length=2.5mm]},thick] (0,0)--(0,5.0) node[above]{complex structure};
\draw[dashed,gray,thick] (2.8,0)--(2.8,4.6);
\node[gray,font=\scriptsize,align=center] at (2.8,-0.45) {phase boundary};
\node[blue!70!black,align=center] at (1.4,4.15) {LG phase};
\node[green!40!black,align=center] at (5.0,4.05) {geometric phase\\(large volume CY)};
\fill[red] (0,0) circle (0.11);
\node[red,font=\small,anchor=north] at (0.3,-0.12) {Gepner};
\draw[blue!70!black,line width=1.3pt,-{Stealth[length=2.5mm]}] (0.3,0.3)--(0.3,2.9);
\node[blue!70!black,font=\scriptsize,align=left,anchor=west] at (0.4,1.7) {non-Fermat\\deformations\\$\delta W=\epsilon\,x^d$};
\draw[orange!90!black,line width=1.3pt,-{Stealth[length=2.5mm]}] (0.3,0.3)--(6.8,0.3);
\node[orange!90!black,font=\scriptsize,anchor=south] at (5.0,0.35) {K\"ahler modulus};
\end{tikzpicture}
\caption{The LGO and its Gepner point in the moduli space of the quintic: non-Fermat deformations stay in the Landau--Ginzburg phase, while large volume lies across the phase boundary.}
\label{fig:moduli_higgs}
\end{figure}
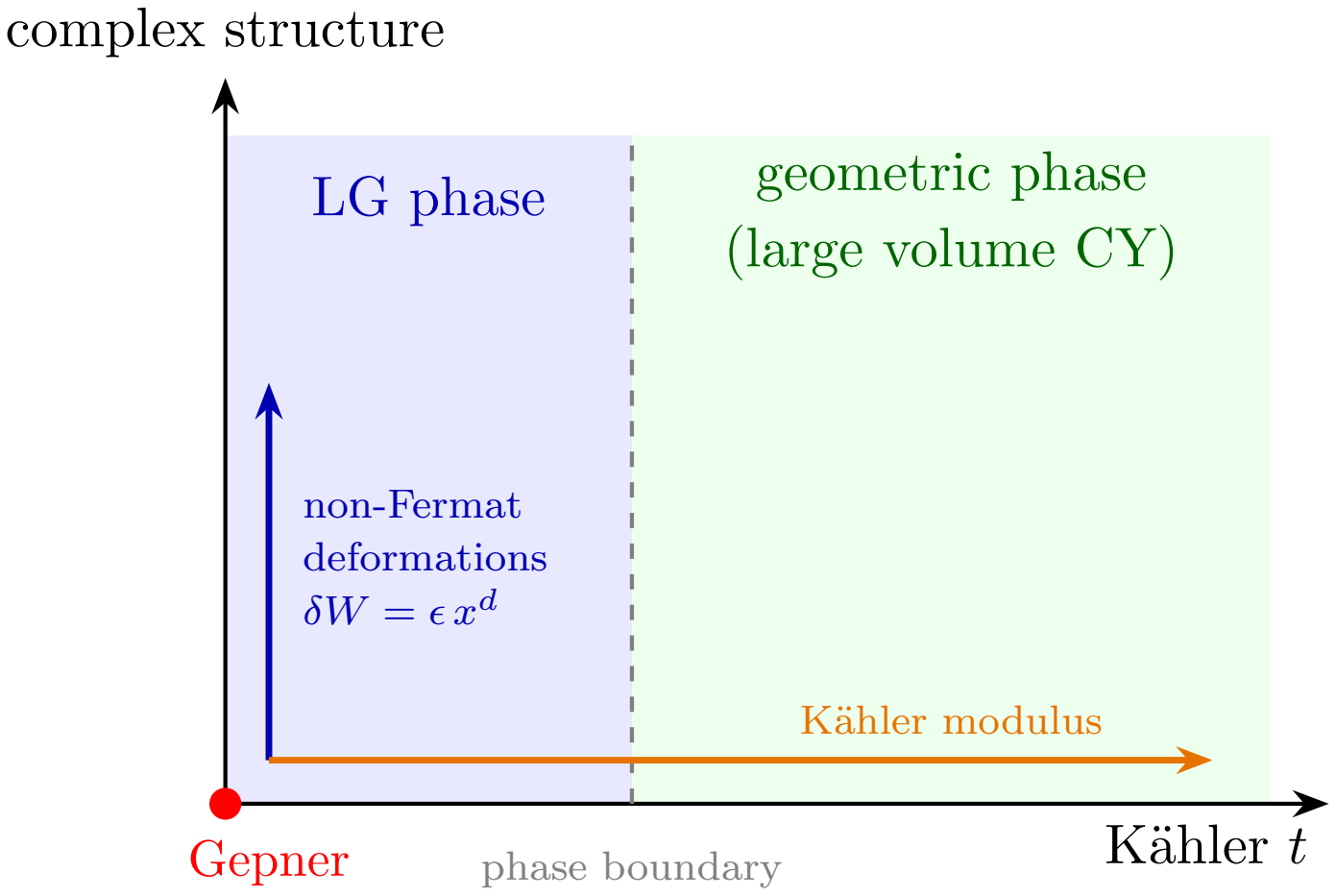

The Gepner point is a very special point in moduli space, and the question of this paper is what happens to its lines when we move away from it. Figure~\ref{fig:moduli_higgs} shows where we are. The LGO is the Landau--Ginzburg phase of a gauged linear sigma model~\cite{Witten1993}, which is separated from the geometric phase of the large-volume Calabi--Yau by a phase boundary in the K\"ahler moduli space. The Gepner point sits at the Fermat point of the Landau--Ginzburg phase, deep in the non-geometric regime and far away from large volume. There are two kinds of deformations. Complex-structure deformations, i.e.\ non-Fermat terms in $W$, keep us inside the Landau--Ginzburg phase, and we can follow them exactly with the methods of Section~\ref{subsec:spacetime_prereq}. The K\"ahler modulus instead moves us across the phase boundary, out of the LG description. To follow it we will use the mirror in Section~\ref{sec:mirror}, where it becomes a complex-structure deformation as well and we can use the LG tools. In this section we simply discuss the change of spectrum when adding a non-Fermat deformation

On the worldsheet, a deformation $\delta W=\epsilon\,x^d$ has two effects. First, it breaks some of the extra $U(1)$s. A $U(1)$ is broken exactly when its gaugino leaves the massless spectrum. On the worldsheet this happens because $\delta W$ changes the right-moving supercharge~\eqref{eq:review_cohomology}, which now pairs gauginos with singlets. In 4D it is the gaugino mass $\lambda\,\psi_S\,Q(S)\langle\bar S\rangle$ from the gauge coupling of each singlet $S$, here the $\mathbf 1_{d,j}=\psi_j\,x^d/x_j$ of Appendix~\ref{app:spectrum}, which get a VEV, see~\eqref{eq:higgs_vev} below, and carry charge $Q(d)-5Q_j$. Hence the $U(1)$ with charge $a\cdot Q$ survives iff it does not act on any of these singlets, 
\begin{equation} 
    a\cdot\big(Q(d)-5Q_j\big)=0\qquad\text{for all $j$ with $d_j\neq0$}.
    \label{eq:higgs_U1}
\end{equation}
Second, it can break topological lines. By the criterion~\eqref{eq:review_CR_criterion}, $W_i$ survives at first order iff it acts on $x^d$ by its quantum dimension, i.e.\ iff $d_i\in\{0,3\}$ (Table~\ref{tab:review_W_eigenvalues}).\footnote{Beyond first order the surviving locus is curved. For example, $W_1$ survives along $x_1^5+\epsilon\,x_1^3x_2x_3+\frac{\epsilon^2}{5}\,x_1x_2^2x_3^2+\dots$, where $x_1$ enters through a Dickson polynomial; see  Appendix~\ref{app:altcomp_quintic}.}

Effectively, we can simply add the world sheet deformation to the 2d superpotential, and then compute the change of the massless fields. 
This breakdown of symmetry can be mapped perfectly to the 4D higgs mechanism: 
In the 4D theory the same deformation is a VEV. The parameter $\epsilon$ is the VEV of the modulus $M_d\propto\sum_jG^-_j\,x^d$, which in terms of the singlets $ \mathbf 1_{d,j}$ means
\begin{equation}
    \langle \mathbf 1_{d,j}\rangle\propto\epsilon\,\sqrt{d_j},\qquad Q( \mathbf 1_{d,j})=Q(d)-5Q_j,\qquad Q^R_{30}( \mathbf 1_{d,j})=0 ,
    \label{eq:higgs_vev}
\end{equation}
for the canonically normalized fields. 
To preserve supersymmetry the VEVs must be D- and F-flat; we check this in the example below. 
The VEVs~\eqref{eq:higgs_vev} break exactly the $U(1)$s  of~\eqref{eq:higgs_U1}. Every broken generator eats one combination of the $\mathbf 1_{d,j}$. That the extra massless singlets of special Landau--Ginzburg points give masses to the extra gauge bosons once $W$ is perturbed was already noted in~\cite{KachruWitten1993}; here we make the matching explicit. 
Note that there is exactly one linear combination of all singlets, which is now uncharged under any remaining symmetry: These fields are exactly the fluctuations around the VEV itself, i.e. the moduli fields.  

\begin{table}[t]
\centering\small
\begin{tabular}{@{}lccccc@{}}
\toprule
4D field & 2D state &  parent monomial & $U(1)^4$ & $Q^R_{30}$ & label\\
\midrule
$ \mathbf 1_{41}$ & $\psi_1\,\phi_1^2\phi_2\phi_3|1\rangle$ &  $x_1^3x_2x_3$ & $(3,3,2,2)$ & $0$ & $(1,\tau,\tau,1,1)$\\
$ \mathbf 1_{42}$ & $\psi_2\,\phi_1^3\phi_3|1\rangle$ &  $x_1^3x_2x_3$ & $(-7,-2,-3,-3)$ & $0$ & $(1,\tau,\tau,1,1)$\\
$ \mathbf 1_{43}$ & $\psi_3\,\phi_1^3\phi_2|1\rangle$ & $x_1^3x_2x_3$ & $(-2,-7,-3,-3)$ & $0$ & $(1,\tau,\tau,1,1)$\\
\bottomrule
\end{tabular}
\caption{Singlets VEVs that correspond to the  $\delta W=\epsilon\,x_1^3x_2x_3$ deformation.  We also give the equivalent monomial  from which power the Fib label can be read of as we discuss in Section~\ref{sec:4D_rules}}
\label{tab:higgs_example}
\end{table}

As an example take the deformation
\begin{align}
W=W_{Fermat}+ \epsilon\,x_1^3x_2x_3
\end{align}
The three singlets that get a VEV are listed in Table~\ref{tab:higgs_example}. The VEVs are D-flat with proportionality $|\langle \mathbf 1_{d,j}\rangle|^2\propto d_j$, that goes like \ $3:1:1$ such that the D-terms indeed vanish as 
\begin{equation}
    D\propto 3\,Q(\mathbf 1_{41})+Q(\mathbf 1_{42})+Q(\mathbf 1_{43})=3\,(3,3,2,2)+(-7,-2,-3,-3)+(-2,-7,-3,-3)=0 ,
    \label{eq:higgs_Dflat}
\end{equation}
which holds for every monomial, since $\sum_jd_j\, Q(\mathbf 1_{d,j})=\sum_jd_j\big(Q(d)-5Q_j\big)=5Q(d)-5Q(d)=0$; equivalently, $\prod_j (\mathbf 1_{d,j})^{d_j}$ is gauge invariant.
 F-flatness is also checked as a term $X\, \mathbf 1^n$ that could give $F_X\neq0$ needs $Q^R_{30}(X)\equiv24$ mod $30$, but the singlets have R-charges $Q^R_{30}=0$ or $6$, while the $\mathbf{27} (\overline{\mathbf{27}})$'s have R-charges $28(8)$. The same quantum $\Z_{30}^R$ argument was used in~\cite{DistlerKachru1994b} to show that the untwisted singlets are flat directions and it reflects the fact that complex-structure deformations are exactly marginal~\cite{DixonKaplunovskyLouis1990}.
 
 It is easily checked that the $U(1)$ charges of the singlets 
 span only a two-dimensional space, since by~\eqref{eq:higgs_Dflat} only two of them are independent, so by~\eqref{eq:higgs_U1} $U(1)^4$ is broken to $U(1)^2$. As usual,  two of the three singlets are Goldstone modes and are eaten by the U(1)s and one may check, that no further singlet obtains a mass term of the form  $\langle  \mathbf 1\rangle XY$. 
 Thus 
the 4D theory predicts $U(1)^2$ with $330-2=328$ singlets, unchanged $101$ $\mathbf{27}$s and one $\overline{\mathbf{27}}$. This can of course readily be checked 
directly: the deformed LGO gives exactly this spectrum, together with an unbroken $\Z_{30}^R$ and a discrete remnant $\Z_5$ of the broken $U(1)$s. Similarly we can turn to the breaking of the Fibonacci lines: As the Higgs fields carry the labels $(1,\tau,\tau,1,1)$ of $x_1^3x_2x_3$, we can directly infer, that line $W_2$ and $W_3$ are broken, while $W_1,W_4,W_5$ survive which is similarly reflected in the 4D theory as well. 

A second type of  deformation will be important in Section~\ref{sec:mirror} with
\begin{align}
W=W_{Fermat}-5\psi\,x_1x_2x_3x_4x_5  \, .
\end{align}
This deformation is known as the Dwork family~\cite{Candelas1991}, the most general deformation that preserves $\Z_5^3$. Turning on this deformation also allows to match the change in the LGO spectrum to the 4D Higgs mechanism: 
 Here all five  singlets $\mathbf 1_{301},\dots,\mathbf 1_{305}$, the $\mathbf 1_{P,j}$ of $P=x_1x_2x_3x_4x_5$, get an equal VEVs, with charges $-5Q_j$. This configuration is  also D-flat because $\sum_jQ_j=0$ as well as F-flat by the same $\Z_{30}^R$ argument as before and they break $U(1)^4$ completely, down to the discrete remnant $\Z_5^3$. Four singlets are eaten, which leaves the $326=101+1+224$ singlets.

The upshot is that the two descriptions agree completely both from the worldsheet perspective and the 4D target space: 
 a non-Fermat term in the 2D superpotential is a D- and F-flat singlet VEV, and the states that the worldsheet computation removes are exactly the Goldstone multiplets of the 4D Higgs mechanism. We perform a similar models match with a heterotic orbifold phase, which allows us to obtain their 4d symmetries as remnant symmetries of their Fermat/Gepner point descriptions. 
Moreover, we saw that the topological lines break along with the $U(1)$s, and the obvious question is whether this breaking has a 4D avatar as well. For that we first have to understand what an unbroken line implies for 4D couplings at the Gepner point, which is the subject of the next section.

\section{TDLs as 4D Selection Rules}
\label{sec:4D_rules}

In this section we show how the worldsheet lines of Section~\ref{subsec:verlinde_review} turn into selection rules for the couplings of the 4D effective theory. The argument has two steps, and both are general. First, every 4D field inherits the label of the internal primary it is built from (Section~\ref{subsec:labels}). Second, a loop of a line on the sphere gives a selection rule for tree-level amplitudes, and the extra ingredients of string amplitudes, such as ghosts and picture-changing operators, do not change it (Section~\ref{subsec:lasso}). We then turn to the quintic to demonstrate these features. There the vanishing rule is already implied by $U(1)^4$ and special geometry up to four points, so the TDLs give new information only from five points onward (Section~\ref{subsec:quintic_5pt}). We check one such five-point zero with an independent computation (Appendix~\ref{app:altcomp}), and finally follow what happens to the rule when a deformation Higgses some of the lines (Section~\ref{subsec:fib_higgsing}).

\subsection{4D labels from 2D lines}
\label{subsec:labels}

A massless 4D field is described by a vertex operator of the form
\begin{equation}
    V=(\text{ghosts})\otimes V_{\text{st}}\otimes V_{\text{gauge}}\otimes V_{\text{int}},
    \label{eq:vertex_op}
\end{equation}
where $V_{\text{st}}$ carries the 4D momentum and spin, $V_{\text{gauge}}$ the left-moving $SO(10)\times E_8$ fermions and lattice, and $V_{\text{int}}$ is a primary of the internal $c=9$ theory. A line $L$ of the internal theory acts only on $V_{\text{int}}$. For the lines of interest, i.e.\ products of minimal-model lines that commute with the $\mathcal N=2$ algebra and have trivial monodromy with all simple currents (Section~\ref{subsec:verlinde_review}), this action is simple: $L$ acts on $V_{\text{int}}$ by a number that depends only on the $\mathfrak{su}(2)_{k_i}$ spins $l_i$ of the primary,
\begin{equation}
    L\cdot V=\lambda_L(l_1,\dots,l_r)\,V .
    \label{eq:label_action}
\end{equation}
This number is the label of the 4D field. It is the same for all components of a 4D multiplet, because these components are related by operators that the line does not see. The boson and the fermion of a chiral multiplet are related by the spacetime supercharge $Q_\alpha=\oint e^{-\phi/2}S_\alpha\bar\Sigma$, which contains the right-moving spectral flow $\bar\Sigma$ of the internal theory. The $\mathbf{16}$, $\mathbf{10}$ and $\mathbf 1$ of a $\mathbf{27}$ are related by the $E_6$ currents, which contain the left-moving spectral flow $\Sigma$, even when they sit in different twisted sectors. Both $\Sigma$ and $\bar\Sigma$ are simple currents with trivial monodromy, so the line commutes with them. The same applies to the gauge fields, whose internal part is built from $1$, $\Sigma$, $\bar\Sigma$, or the $\mathcal N=2$ $U(1)$ currents $J_i$, all of which are transparent to the line.

To find the label of a given 4D state, we only need its internal spins $l_i$. The fermionic component of every massless 4D multiplet has its right-movers in a Ramond ground state of the internal theory, where a spin-$l_i$ primary in a level-$k_i$ factor has charge $\bar q_i = \frac{l_i+1}{k_i+2} - \frac12 \in (-\frac12, \frac12)$. In the UV Landau--Ginzburg orbifold, each twisted-sector representative carries a per-factor right-moving $U(1)_R$ charge $q_+^i$. Because the right-moving supercharge shifts $q_+^i$ only by integers, $\bar q_i \equiv q_+^i \pmod 1$ is preserved in cohomology and along the RG flow, uniquely fixing
\begin{equation}
    l_i = (k_i+2)\left[\Big(q_+^i+\tfrac12\Big)\bmod 1\right] - 1 .
    \label{eq:general_li_formula}
\end{equation}
To make this concrete for the quintic, recall that at the Fermat point $W=\sum_{i=1}^5 x_i^5$ the five variables decouple, so the internal worldsheet CFT factorises into a tensor product of five identical $k=3$ minimal models (modulo the $J$ orbifold),
\begin{equation}
    \text{Quintic }(3)^5 \;=\; \Bigl(\bigotimes_{i=1}^5 (k=3)_i\Bigr)\Big/\Z_5 ,
\end{equation}
where we refer to the $i$-th minimal model (associated with $x_i^5$) as \emph{factor $i$}. The internal part of every 4D vertex operator~\eqref{eq:vertex_op} therefore factorises into one primary per minimal model,
\begin{equation}
    V_{\text{int}} \;=\; \Phi^{(1)}_{l_1}\otimes \Phi^{(2)}_{l_2}\otimes \Phi^{(3)}_{l_3}\otimes \Phi^{(4)}_{l_4}\otimes \Phi^{(5)}_{l_5} ,
    \label{eq:Vint_factorized}
\end{equation}
with $\mathfrak{su}(2)_3$ spins $l_i\in\{0,1,2,3\}$. Each factor $i$ carries its own Fibonacci line $W_i=L^{(i)}_{2,0}$, which acts only on $\Phi^{(i)}_{l_i}$ and ignores the other four factors: it assigns label $f_i=1$ (transparent, eigenvalue $+\varphi$) for $l_i\in\{0,3\}$ and $f_i=\tau$ (charged, eigenvalue $-1/\varphi$) for $l_i\in\{1,2\}$ (Table~\ref{tab:review_W_eigenvalues}). Every 4D multiplet thus carries a five-component Fibonacci label $f=(f_1,f_2,f_3,f_4,f_5)\in\{1,\tau\}^5$.

For an untwisted $\mathbf{27}_a$ represented by the degree-5 monomial $x^a=\prod_{i=1}^5 x_i^{a_i}$, Eq.~\eqref{eq:general_li_formula} simply gives $l_i=a_i$, so its label $f_i$ is read directly from the exponent of $x_i$ ($a_i\in\{0,3\}\mapsto 1$, $a_i\in\{1,2\}\mapsto\tau$). Similarly, each untwisted-type singlet $\mathbf 1_{d,j}\propto G^-_j\Phi_d\leftrightarrow\psi_j\phi^{d-e_j}|1\rangle$ is a supercurrent descendant of $\Phi_d$: although its 2D oscillator representative has one lower power of $\phi_j$ paired with $\psi_j$, the supercurrent $G^-_j$ acts only inside factor $j$ and commutes with every $W_i$, so $\mathbf 1_{d,j}$ carries the exact same spins $l_i=d_i$ and Fibonacci label $f(d)$ as $\mathbf{27}_d$. The labels of all $432$ massless multiplets of the quintic (evaluated across all twisted sectors via~\eqref{eq:general_li_formula} and~\cite{BlaszczykOehlmann2016}) are listed in Appendix~\ref{app:spectrum}, and those of the $E_6$-charged fields are summarised in Table~\ref{tab:spectrum}. In the appendix the fields carry a running number, $\mathbf{27}_1,\dots,\mathbf{27}_{101}$ for the monomials $x^a$ and $\mathbf 1_1,\dots,\mathbf 1_{305}$ for the singlets $\mathbf 1_{d,j}=\psi_j\,x^d/x_j$, and the label $f$ is the column $\mathrm{Fib}^5$. In general formulas we index the fields by their exponent vectors $a,b,c,d,\dots$, since charges and labels can be read off from them directly, and for concrete fields we use the running number, e.g.\ $\mathbf{27}_{21}$ for $x_1^3x_2x_3$ and $\mathbf 1_{41}$ for $\psi_1\,x_1^2x_2x_3$.

\subsection{Vertex operators on the sphere}
\label{subsec:lasso}

A tree-level coupling of $n$ fields is computed by the sphere amplitude
\begin{equation}
    \mathcal A_n=\int_{\mathcal M_{0,n}}\Big\langle V_1^{(-\frac12)}\,V_2^{(-\frac12)}\,V_3^{(-1)}\,V_4^{(0)}\cdots V_n^{(0)}\Big\rangle_{S^2},
    \label{eq:amplitude}
\end{equation}
where the superscripts denote the ghost picture numbers. Three insertion points are fixed, and the remaining $n-3$ are integrated over the sphere after applying picture-changing operators to raise them from picture $-1$ to picture $0$, so that the total picture number equals $-2$. None of these string-theory ingredients interfere with an internal topological line $L$: the ghosts, spacetime fields, and gauge fields do not couple to $L$ at all, while picture-changing operators and integrated vertex operators involve the internal theory only through the $\mathcal N=2$ supercurrents. Since our lines commute with the $\mathcal N=2$ algebra, every vertex operator carries the same factor-$i$ label $f_i(V)$ and eigenvalue $\lambda_L(V)$ in any picture (integrated or not), and picture-changing operators are completely transparent to $L$.

The 4D selection rule now follows directly from moving a loop of $L$ on the sphere (Figure~\ref{fig:sphere_lasso}). Place a small loop of $L$ around a single insertion $V_1$ and shrink it onto $V_1$; this multiplies the amplitude by $\lambda_L(V_1)$, giving $\lambda_L(V_1)\,\mathcal A_n$. On the sphere, the very same loop can instead be pulled around the back until it passes over all the remaining insertions $V_2,\dots,V_n$. Recall that a line $L$ can sweep smoothly past an operator $V_k$ without leaving anything behind precisely when $V_k$ is \emph{transparent}, meaning its eigenvalue equals the vacuum value of an empty loop, $\lambda_L(V_k)=\langle L\rangle$. If every other insertion $V_2,\dots,V_n$ is transparent, the loop passes right through them and shrinks in empty space to $\langle L\rangle\,\mathcal A_n$. Equating the two ways of shrinking the same loop gives
\begin{equation}
    \big(\lambda_L(V_1)-\langle L\rangle\big)\,\mathcal A_n=0 .
    \label{eq:general_lasso_zero}
\end{equation}
There are two immediate outcomes:
\begin{itemize}
    \item If $V_1$ is also transparent ($\lambda_L(V_1)=\langle L\rangle$), the prefactor vanishes, giving $0\cdot\mathcal A_n=0$; no restriction is imposed and $\mathcal A_n$ is allowed to be non-zero.
    \item If $V_1$ is \emph{not} transparent ($\lambda_L(V_1)\neq\langle L\rangle$), the prefactor is non-zero, which forces $\mathcal A_n=0$.
\end{itemize}
Since this argument works for any fixed positions of the vertex operators on the sphere, the integrand vanishes pointwise on $\mathcal M_{0,n}$, and hence the full integrated amplitude, including all boundary contact terms must vanish. Here we use flat coordinates, in which colliding insertions leave no extra contact terms that could mix fields with different labels. In algebraic coordinates such terms do appear, and the zero then arises as a cancellation, see Appendix~\ref{app:altcomp_quintic}.

What if \emph{two or more} insertions are not transparent, that is more Vertex operators have non-trivial TDL labels? In that case the line can no longer sweep cleanly past them. Instead, we fuse the insertions step by step using their operator product expansion (OPE): any channel that is not transparent is still killed by Eq.~\eqref{eq:general_lasso_zero}, so the amplitude can survive only if the fusion of all labels contains the transparent identity channel $1$:
\begin{equation}
    \mathcal A_n=0\qquad\text{unless}\qquad 1\in f_i(V_1)\otimes f_i(V_2)\otimes\cdots\otimes f_i(V_n)\quad\text{for every factor } i .
    \label{eq:fusion_rule_general}
\end{equation}
For the Fibonacci lines $W_i$, two charged insertions can fuse back to the identity ($\tau\otimes\tau=1\oplus\tau$), so the rule takes a particularly simple form: \emph{a coupling vanishes if, in some factor $i$, exactly one field carries $\tau_i$.} This constrains the 4D superpotential couplings $c_{k_1\dots k_n}\Phi_{k_1}\cdots\Phi_{k_n}$ at tree level.

While Eq.~\eqref{eq:fusion_rule_general} acts as a vanishing selection rule whenever the fusion product omits the identity, non-invertible lines can also impose non-trivial relations between non-zero couplings. In Section~\ref{sec:selfdual}, we will encounter an example of a non-Verlinde line that relates pairs of couplings rather than setting them to zero.

\begin{figure}[t]
\centering
\begin{tikzpicture}[scale=0.78]
    \begin{scope}[xshift=-5.6cm]
        \draw[thick, fill=gray!5] (0,0) circle (1.7cm);
        \draw[dashed, gray] (-1.7,0) arc (180:360:1.7 and 0.45);
        \draw[dotted, gray] (1.7,0) arc (0:180:1.7 and 0.45);
        \fill[red!80!black] (-0.95, 0.20) circle (2.2pt) node[below=2pt] {\scriptsize $V_1$ ($\tau_i$)};
        \fill[blue!75!black] (0.45, 0.78) circle (2pt) node[right=1pt] {\scriptsize $V_2$};
        \fill[blue!75!black] (0.88, 0.25) circle (2pt) node[right=1pt] {\scriptsize $V_3$};
        \fill[blue!75!black] (0.82, -0.35) circle (2pt) node[right=1pt] {\scriptsize $V_4$};
        \fill[blue!75!black] (0.40, -0.82) circle (2pt) node[right=1pt] {\scriptsize $V_5$};
        \draw[thick, red!80!black, ->] (-0.57, 0.20) arc (0:180:0.38cm);
        \draw[thick, red!80!black] (-1.33, 0.20) arc (180:360:0.38cm);
        \node[red!80!black] at (-1.15, 0.74) {\scriptsize $W_i$};
        \node[anchor=north, align=center, text width=3.9cm] at (0, -1.95) {\footnotesize (a) shrink around $V_1$:\\\footnotesize $\lambda_{W_i}(V_1)\,\mathcal A_5$};
    \end{scope}

    \node at (-2.8, 0) {\Large $=$};

    \begin{scope}[xshift=0cm]
        \draw[thick, fill=gray!5] (0,0) circle (1.7cm);
        \draw[dashed, gray] (-1.7,0) arc (180:360:1.7 and 0.45);
        \draw[dotted, gray] (1.7,0) arc (0:180:1.7 and 0.45);
        \fill[red!80!black] (-0.95, 0.20) circle (2.2pt) node[below=2pt] {\scriptsize $V_1$ ($\tau_i$)};
        \fill[blue!75!black] (0.45, 0.78) circle (2pt) node[right=1pt] {\scriptsize $V_2$};
        \fill[blue!75!black] (0.88, 0.25) circle (2pt) node[right=1pt] {\scriptsize $V_3$};
        \fill[blue!75!black] (0.82, -0.35) circle (2pt) node[right=1pt] {\scriptsize $V_4$};
        \fill[blue!75!black] (0.40, -0.82) circle (2pt) node[right=1pt] {\scriptsize $V_5$};
        \draw[thick, red!80!black, ->] (-0.26, 0.0) arc (180:0:0.78cm and 1.15cm);
        \draw[thick, red!80!black] (1.30, 0.0) arc (0:-180:0.78cm and 1.15cm);
        \node[red!80!black] at (0.52, 1.33) {\scriptsize $W_i$};
        \node[anchor=north, align=center, text width=3.9cm] at (0, -1.95) {\footnotesize (b) pull around sphere\\\footnotesize to enclose $V_2,\dots,V_5$};
    \end{scope}

    \node at (2.8, 0) {\Large $=$};

    \begin{scope}[xshift=5.6cm]
        \draw[thick, fill=gray!5] (0,0) circle (1.7cm);
        \draw[dashed, gray] (-1.7,0) arc (180:360:1.7 and 0.45);
        \draw[dotted, gray] (1.7,0) arc (0:180:1.7 and 0.45);
        \fill[red!80!black] (-0.95, 0.20) circle (2.2pt) node[below=2pt] {\scriptsize $V_1$ ($\tau_i$)};
        \fill[blue!75!black] (0.45, 0.78) circle (2pt) node[right=1pt] {\scriptsize $V_2$};
        \fill[blue!75!black] (0.88, 0.25) circle (2pt) node[right=1pt] {\scriptsize $V_3$};
        \fill[blue!75!black] (0.82, -0.35) circle (2pt) node[right=1pt] {\scriptsize $V_4$};
        \fill[blue!75!black] (0.40, -0.82) circle (2pt) node[right=1pt] {\scriptsize $V_5$};
        \draw[thick, red!80!black, ->] (0.16, 0.05) arc (180:0:0.26cm);
        \draw[thick, red!80!black] (0.68, 0.05) arc (0:-180:0.26cm);
        \node[red!80!black] at (0.42, 0.46) {\scriptsize $W_i$};
        \node[anchor=north, align=center, text width=3.9cm] at (0, -1.95) {\footnotesize (c) sweep past $V_2,\dots,V_5$:\\\footnotesize $\langle W_i\rangle\,\mathcal A_5$};
    \end{scope}
\end{tikzpicture}
\caption{A 5-point sphere correlator with $V_1$ carrying a non-trivial TDL label: (a) Shrinking the TDL loop of $W_i$ around $V_1$ gives its eigenvalue $\lambda_{W_i}(V_1)$. (b) Pulling the loop around the back of the sphere encloses the remaining insertions $V_2,\dots,V_5$. (c) If all enclosed insertions are transparent to $W_i$, the loop contracts to its quantum dimension $\langle W_i\rangle$ and the amplitude must vanish.}

\label{fig:sphere_lasso}
\end{figure}

One practical point is essential when comparing Eq.~\eqref{eq:fusion_rule_general} with explicit superpotential calculations. The sphere amplitude~\eqref{eq:amplitude} directly computes couplings in flat (K\"ahler normal) coordinates on the moduli space. In arbitrary coordinates, the physical coupling of three $\mathbf{27}$s to a modulus is given by the K\"ahler-covariant derivative~\cite{DVV1991,Strominger1990}
\begin{equation}
    V_{abcd} = D_d\mathcal W_{abc} = \partial_d\mathcal W_{abc} + 2K_d\mathcal W_{abc} - \Gamma_{da}^e\mathcal W_{ebc} - \Gamma_{db}^e\mathcal W_{aec} - \Gamma_{dc}^e\mathcal W_{abe},
    \label{eq:review_covariant_W}
\end{equation}
and analogously at higher order. From the worldsheet perspective, the connection terms $\Gamma$ capture the contact terms produced when integrated vertex operators collide~\cite{DVV1991}. A naive partial derivative $\partial_d \mathcal W_{abc}$ in algebraic coordinates drops these contact terms and mixes fields with different labels, which is why the selection rule~\eqref{eq:fusion_rule_general} holds for the covariant couplings $V_{abcd}$ rather than bare derivatives. The covariant couplings obey one more constraint, from special geometry~\cite{Strominger1990,CandelasdelaOssa1991}. On the $(2,2)$ locus the $\mathbf{27}$s are paired with the complex-structure moduli, and their covariant couplings $V_{abcd_1\dots d_m}=D_{d_1}\cdots D_{d_m}\mathcal W_{abc}$ are totally symmetric in all $3+m$ indices. In flat (K\"ahler normal) coordinates $t^a$ at the Fermat point, which coincide with the flat coordinates of the Landau--Ginzburg deformation (Frobenius) space~\cite{DVV1991,AleshkinBelavin2017,AleshkinBelavin2018}, the connection terms vanish and all couplings reduce to ordinary derivatives of a single holomorphic prepotential $\mathcal F$~\cite{DixonKaplunovskyLouis1990,Candelas1991},
\begin{equation}
    \mathcal W_{abc}=\partial_a\partial_b\partial_c\mathcal F ,\qquad
    V_{abcd_1\dots d_m}=\partial_{d_1}\cdots\partial_{d_m}\mathcal W_{abc} .
    \label{eq:special_geometry_symmetric}
\end{equation}
The reason is that $\mathbf{27}_a$ and the modulus $M_a$ descend from the same chiral primary $\Phi_a$, so we may freely choose which three of the fields appear as $\mathbf{27}$s and which ones as moduli. This holds at every point of the $(2,2)$ moduli space; in particular, at the Gepner point it follows directly from the left-moving $\mathcal N=2$ algebra~\cite{DixonKaplunovskyLouis1990} and does not require a geometric phase. Together with the $U(1)$ symmetries, this produces zeros that are not visible from the charges of the coupling alone: if a coupling is charged for one assignment of moduli, it vanishes for all of them. As an example, consider the quintic coupling $\mathbf{27}_{1}\,\mathbf{27}_{100}\,\mathbf{27}_{18}\,\mathbf 1_{40}$, built from the monomials $x_1^3x_2^2$, $x_2x_3x_4x_5^2$, $x_3^2x_5^3$, and $x_4^2x_5^3$. It is neutral under all $U(1)$s. If we instead take $x_1^3x_2^2$ as the modulus, its singlets $\mathbf 1_{1}$ and $\mathbf 1_{2}$ do not involve $x_5$ and cannot compensate the charge of the three remaining $\mathbf{27}$s. This second coupling is forbidden by $U(1)^4$, and by total symmetry the first one vanishes as well. We refer to such zeros as forced by $U(1)$ and special geometry.

\subsection{Example: Couplings in the quintic} 
\label{subsec:quintic_5pt}
We now apply the selection rule to the quintic, focusing on the superpotential couplings of the following form:
\begin{equation}
    \mathbf{27}_a\,\mathbf{27}_b\,\mathbf{27}_c\,\mathbf 1_{d_1,j_1}\cdots \mathbf 1_{d_m,j_m}
    \label{eq:quintic_general_coupling}
\end{equation}
of three $\mathbf{27}$s to $m$ untwisted-type singlets $\mathbf 1_{d_\alpha,j_\alpha}$. Recall from Sections~\ref{subsec:spacetime_prereq} and~\ref{subsec:labels} that every $\mathbf{27}_a$ is labelled by a degree-5 monomial $x^a$ ($a_i\in\{0,1,2,3\}$) with $U(1)^4$ charge $Q(a)=\sum_{i=1}^5 a_i Q_i$ and $Q^R_{30}=28$, while every singlet $\mathbf 1_{d,j}\propto\psi_j\phi^{d-e_j}|1\rangle$ has charge $Q(\mathbf 1_{d,j})=Q(d)-5Q_j$, $Q^R_{30}=0$, and the same Fibonacci label $f(d)$ as $\mathbf{27}_d$. Under $\Z_{30}^R$~\eqref{eq:QR}--\eqref{eq:QR_quintic}, any coupling of the form~\eqref{eq:quintic_general_coupling} is automatically allowed, since its total charge $3\times 28 + m\times 0 = 84 \equiv -6 \pmod{30}$ matches that of the superpotential.

To compare the Fibonacci rule against the ordinary $U(1)^4$ gauge symmetry, we simply impose $U(1)^4$ charge neutrality using the explicit charges of~\eqref{eq:quintic_U1}:
\begin{equation}
    Q(a)+Q(b)+Q(c)+\sum_{\alpha=1}^m\bigl(Q(d_\alpha)-5Q_{j_\alpha}\bigr)
    \;=\;\sum_{i=1}^5\Bigl(a_i+b_i+c_i+\sum_{\alpha=1}^m (d_\alpha)_i - 5n_i\Bigr)Q_i \;=\; 0,
\end{equation}
where $n_i$ counts how many of the $m$ singlets carry index $j_\alpha=i$ (so $\sum_{i=1}^5 n_i=m$). Since $Q_2,\dots,Q_5$ are linearly independent and $Q_1=-(Q_2+\dots+Q_5)$, this sum vanishes if and only if all five coefficients of $Q_i$ are equal. Since each of the $3+m$ monomials has degree $5$ and $\sum_{i=1}^5 n_i=m$, these five equal coefficients sum to $5(3+m)-5m=15$, so each must equal $3$. Rearranging gives the following condition
\begin{equation}
    a_i+b_i+c_i+\sum_{\alpha=1}^m (d_\alpha)_i \;=\; 3 + 5n_i \qquad (i=1,\dots,5).
    \label{eq:exponent_sum_rule}
\end{equation}

We call a factor with $n_i\ge 1$ \emph{special}. Since each singlet $\mathbf 1_{d,i}$ exists only when $d_i\ge 1$ and shifts the factor-$i$ exponent sum by $+5$, reaching $3+5n_i$ requires at least $n_i$ of the $m$ moduli insertions to have a non-zero $x_i$-exponent. By special geometry (Section~\ref{subsec:lasso}), the $(3+m)$-point coupling is totally symmetric in all $3+m$ monomials, so we may freely choose any fields with $x_i$-exponent $0$ to act as moduli; if $k_i$ fields have $x_i$-exponent $0$ and leave fewer than $n_i$ remaining moduli (i.e.\ $m - k_i < n_i$), the coupling is already forced to vanish by $U(1)^4$ and special geometry. More generally, the same holds for any subset $S$ of special factors: if $k_S$ fields carry exponent $0$ in every factor $i\in S$ with $m - k_S < \sum_{i\in S} n_i$, the remaining moduli cannot supply all $\sum_{i\in S} n_i$ singlets and the coupling vanishes.

The Fibonacci label of each field in factor $i$ is read directly from its $x_i$-exponent (i.e.\ its $\mathfrak{su}(2)_3$ spin $l_i\in\{0,1,2,3\}$ in Table~\ref{tab:review_W_eigenvalues}): exponents $0$ or $3$ carry label $1$, while exponents $1$ or $2$ carry label $\tau_i$. Consequently, a $U(1)^4$-allowed coupling~\eqref{eq:quintic_general_coupling} is forbidden by lines $W_i$ if and only if, among the $3+m$ exponents $(a_i,b_i,c_i,(d_1)_i,\dots,(d_m)_i)$ in factor $i$, \emph{exactly one} lies in $\{1,2\}$ (label $\tau_i$) and the remaining $2+m$ lie in $\{0,3\}$ (label $1$). Checking~\eqref{eq:exponent_sum_rule} order by order in $m$ immediately reveals where $W_i$ gives new zeros:

\begin{itemize}
    \item \emph{Three points ($m=0$, $\mathbf{27}_a\mathbf{27}_b\mathbf{27}_c$):} Here $n_i=0$ and the three $x_i$-exponents $(a_i,b_i,c_i)$ must sum to $3$ in every factor. One exponent in $\{1,2\}$ and two in $\{0,3\}$ can never add up to $3$, so the Fibonacci rule forbids nothing beyond $U(1)^4$. Indeed, all $566$ cubic couplings allowed by $U(1)^4$ are non-zero.

    \item \emph{Four points ($m=1$, $\mathbf{27}_a\mathbf{27}_b\mathbf{27}_c \mathbf 1_{d,j}$):} Here the single special factor $j$ has $n_j=1$, so the four $x_j$-exponents $(a_j,b_j,c_j,d_j)$ must sum to $8$. Getting a sum of $8$ with a single $\tau_j$ (one exponent in $\{1,2\}$ and three in $\{0,3\}$) has a unique solution: up to reordering the four fields, the four $x_j$-exponents must be $(0,2,3,3)$, carrying labels $(1,\tau,1,1)$. Of the $9{,}695$ quadruples allowed by all abelian symmetries, $3{,}180$ have this exponent tuple and are Fibonacci-forbidden. All $3{,}180$ vanish, yet none requires the line: the field with exponent $0$ does not involve $x_j$ at all, so by the $U(1)$ and special-geometry argument of Section~\ref{subsec:lasso} (viewing the coupling as the derivative of the $U(1)$-violating three-point function of the other three fields along this $x_j$-neutral direction), every four-point Fibonacci zero is already forced by $U(1)^4$ and special geometry. Conversely, all $6{,}515$ remaining quadruples are non-zero.

    \item \emph{Five points ($m=2$, $\mathbf{27}_a\mathbf{27}_b\mathbf{27}_c \mathbf 1_{d,j}\mathbf 1_{e,j'}$):} There are two cases. If $j\neq j'$, two factors have $n_j=n_{j'}=1$ (exponent sum $8$); a single $\tau_j$ forces the five $x_j$-exponents $(a_j,b_j,c_j,d_j,e_j)$ to be $(0,0,2,3,3)$ up to permutation. Since two insertions have exponent $0$ and decouple from factor $j$, these zeros are again forced by $U(1)$ and special geometry (Section~\ref{subsec:lasso}). This holds for the moduli $M_d$, i.e.\ for the sum over $j$ of the singlets $\mathbf 1_{d,j}$, and this is how the couplings are counted in Table~\ref{tab:npoint_summary}. For individual singlets, special geometry constrains only the sum of the two assignments $\mathbf 1_{d,j}\mathbf 1_{e,j'}$ and $\mathbf 1_{d,j'}\mathbf 1_{e,j}$ (if both exist), whereas the line sets each of them to zero. If instead $j=j'$, the single special factor $j$ has $n_j=2$ and exponent sum $13$. Getting $13$ from one exponent in $\{1,2\}$ and four in $\{0,3\}$ has the unique solution
    \begin{equation}
        (a_j,b_j,c_j,d_j,e_j) = (1,3,3,3,3) \quad \text{(up to permutation) in the special factor } j,
        \label{eq:five_point_pattern}
    \end{equation}
    carrying Fibonacci labels $(\tau,1,1,1,1)$. Here \emph{no} field has exponent $0$ in factor $j$, so no insertion decouples from factor $j$ and $U(1)$ plus special geometry does not force the coupling to vanish. Only the line $W_j$ forbids these couplings.
\end{itemize}

Table~\ref{tab:npoint_summary} summarizes the complete count. We computed all $169{,}435$ five-point couplings allowed by the abelian symmetries and found that a coupling vanishes if and only if it is Fibonacci-forbidden or forced by $U(1)$ and special geometry. The $1{,}345$ couplings in the last column are the genuine Fibonacci zeros at the Gepner point, and a lattice test confirms that no abelian charge assignment, continuous or discrete, forbids them without also forbidding a non-zero coupling.

Notably, even the zeros forced by $U(1)$ and special geometry are not explained by an ordinary 4D symmetry: the total symmetry of the couplings originates from the left-moving worldsheet $\mathcal N=2$ supersymmetry, which is not a symmetry of the 4D $\mathcal N=1$ theory. At four points the Fibonacci lines account for all $3{,}180$ of these zeros, whereas at five points $5{,}160$ of them are Fibonacci-allowed (arising when a single field decouples from two special factors simultaneously, i.e. has exponent $0$). It is an intriguing open question whether these left-moving $\mathcal N=2$ constraints can likewise be reformulated in a generalized-symmetry language on the worldsheet, going beyond the $\mathcal N=2$-commuting lines considered here to structures that act non-trivially on, or directly involve, the supercurrents themselves.

\begin{table}[t]
\centering\small
\begin{tabular}{@{}lrrrr@{}}
\toprule
coupling & allowed by abelian symmetries & Fib-forbidden & also $U(1)$ + spec.\ geom. & only Fib\\
\midrule
$\mathbf{27}^3$ & $566$ & $0$ & -- & $0$\\
$\mathbf{27}^3\,\mathbf 1$ & $9{,}695$ & $3{,}180$ & $3{,}180$ & $0$\\
$\mathbf{27}^3\,\mathbf 1^2$ & $169{,}435$ & $40{,}815$ & $39{,}470$ & $\mathbf{1{,}345}$\\
\bottomrule
\end{tabular}
\caption{
Couplings of the quintic at the Gepner point, counted as unordered tuples of monomials. Every Fibonacci-forbidden coupling vanishes. In addition, $5{,}160$ Fibonacci-allowed five-point couplings vanish, all of them forced by $U(1)$ and special geometry. Only at five points does the line forbid couplings that no other argument explains.}
\label{tab:npoint_summary}
\end{table}

As a concrete example of~\eqref{eq:five_point_pattern}, consider the coupling
\begin{equation}
    \mathcal W\supset V_{abcde}\,\mathbf{27}_{50}\,\mathbf{27}_{14}\,\mathbf{27}_{23}\,\mathbf 1_{40}\,\mathbf 1_{36},
    \label{eq:worked_fivept_term}
\end{equation}
whose five fields, 2D LGO states, parent monomials, and quantum numbers are listed in Table~\ref{tab:worked_example_fields}. The indices $a,\dots,e$ are the exponent vectors of these monomials, in the order of the table. The coupling is allowed by all ordinary group symmetries: $E_6$, $U(1)^4$, $\Z_{30}^R$, and $S_5$. It has factor-5 exponents $(3,3,1,3,3)$, so no insertion decouples from factor $5$. Reading Table~\ref{tab:worked_example_fields} column by column, each minimal-model factor acts as an independent gatekeeper: factors $1$ through $4$ have $\#\tau_i\in\{0,2\}$ and pass the $W_i$ check. In the fifth minimal-model factor ($x_5$), however, $\mathbf{27}_{23}$ is the only state carrying $\tau_5$. Shrinking a loop of $W_5$ around it gives $-1/\varphi$, while pulling it across the sphere through the four transparent insertions gives $\varphi$, so
\begin{equation}
    \Big(-\frac1\varphi-\varphi\Big)\mathcal A_5=-\sqrt5\,\mathcal A_5=0\qquad\Longrightarrow\qquad V_{abcde}=0 .
    \label{eq:worked_lasso}
\end{equation}

\begin{table}[ht!]
\centering 
\setlength{\tabcolsep}{3.5pt}
\begin{tabular}{@{}lllcc|ccccc@{}}
\toprule
& & & & & \multicolumn{5}{c}{Fibonacci label $f_i$} \\
\cmidrule(l){6-10}
4D field & 2D state & parent $x^d$ & $U(1)^4$ & $Q^R_{30}$ & $W_1$ & $W_2$ & $W_3$ & $W_4$ & $W_5$ \\
\midrule
$\mathbf{27}_{50}$ & $\phi_3\phi_4\phi_5^3|0\rangle$ & $x_3x_4x_5^3$ & $(0,1,1,3)$ & $28$ & $1$ & $1$ & $\tau$ & $\tau$ & $1$ \\
$\mathbf{27}_{14}$ & $\phi_2^2\phi_5^3|0\rangle$ & $x_2^2x_5^3$ & $(2,0,0,3)$ & $28$ & $1$ & $\tau$ & $1$ & $1$ & $1$ \\
$\mathbf{27}_{23}$ & $\phi_1^3\phi_2\phi_5|0\rangle$ & $x_1^3x_2x_5$ & $(-2,-3,-3,-2)$ & $28$ & $1$ & $\tau$ & $1$ & $1$ & $\boldsymbol{\tau}$ \\
$\mathbf 1_{40}$ & $\psi_5\phi_4^2\phi_5^2|1\rangle$ & $x_4^2x_5^3$ & $(0,0,2,-2)$ & $0$ & $1$ & $1$ & $1$ & $\tau$ & $1$ \\
$\mathbf 1_{36}$ & $\psi_5\phi_3^2\phi_5^2|1\rangle$ & $x_3^2x_5^3$ & $(0,2,0,-2)$ & $0$ & $1$ & $1$ & $\tau$ & $1$ & $1$ \\
\midrule
Sum / $\#\tau_i$ & & $(3,3,3,3,13)$ & $(0,0,0,0)$ & $84{\equiv}-6$ & $0$ & $2$ & $2$ & $2$ & $\mathbf{1}$ \\
Allowed? & & & $\checkmark$ & $\checkmark$ & $\checkmark$ & $\checkmark$ & $\checkmark$ & $\checkmark$ & $\boldsymbol{\times}$ \\
\bottomrule
\end{tabular}
\caption{The five fields of the coupling~\eqref{eq:worked_fivept_term}, showing their 2D LGO representatives, parent degree-5 monomials $x^d$, abelian charges, and per-factor Fibonacci labels under $W_1,\dots,W_5$. For each singlet, $\mathbf 1_{d,5}\propto G^-_5 x^d\propto\psi_5\phi^{d-e_5}|1\rangle$ (Eq.~\eqref{eq:higgs_vev}) is a supercurrent descendant of the same primary as $\mathbf{27}_d$ and carries the same labels. The bottom rows sum the exponents and abelian charges, count $\#\tau_i$ in each factor, and record whether each symmetry allows the coupling: $U(1)^4$, $\Z_{30}^R$, and $W_1,\dots,W_4$ all pass ($\checkmark$), while $W_5$ sees a single $\tau$ (bold) and forbids the coupling ($\times$).}
\label{tab:worked_example_fields}
\end{table}

For comparison, replacing $b,c$ by $b'=x_2^3x_5^2$ and $c'=x_1^3x_5^2$ ($\mathbf{27}_{11}$ and $\mathbf{27}_{4}$) keeps every abelian charge identical (since $b'+c'=b+c$), but changes the five factor-5 exponents to $(3,2,2,3,3)$. Now two fields carry $\tau_5$, the line allows the coupling, and indeed it is non-zero.

As an independent cross-check that does not use the topological lines, all $1{,}345$ Fibonacci-forbidden five-point couplings can be evaluated directly via flat-coordinate Landau--Ginzburg residues, oscillatory periods, and supersymmetric $S^2$ localization. All three methods confirm that every forbidden coupling vanishes through an exact cancellation of contact terms, while the Fibonacci-allowed comparison coupling above is non-zero (yielding $\frac{2}{25}$ in the factor-5 minimal-model correlator); we collect the details of this cross-check in Appendix~\ref{app:altcomp_quintic}.

\subsection{Higgsing the lines}
\label{subsec:fib_higgsing}
Finally, we return to the deformations of Section~\ref{subsec:higgsing}. In 4D, a deformation $\delta W=\epsilon\,x^d$ corresponds to a VEV for the singlets $\mathbf 1_{d,j}$ of~\eqref{eq:higgs_vev}, and in flat coordinates the effective Yukawa couplings in the deformed vacuum expand as
\begin{equation}
    \mathcal W_{\text{eff}}\supset\Big(\sum_{m\ge0}\frac1{m!}\,V_{abc\,\mathbf 1\cdots\mathbf 1}\,\langle \mathbf 1\rangle^m\Big)\,\mathbf{27}_a\mathbf{27}_b\mathbf{27}_c ,
    \label{eq:W_eff}
\end{equation}
where $\langle \mathbf 1\rangle$ denotes schematically the singlet VEVs. On the worldsheet, these VEVs are additional integrated insertions on the sphere. If the VEVs carry label $1$ in factor $i$, they are transparent to $W_i$, and the selection rule of factor $i$ holds for all effective couplings to every order in $\langle \mathbf 1\rangle$. If they carry $\tau_i$, the line is broken, both in 2D by~\eqref{eq:review_CR_criterion} and in 4D, since $\tau_i\otimes\tau_i\ni1$ allows couplings with a single $\tau_i$ among the $\mathbf{27}$s to appear in~\eqref{eq:W_eff}. This is the exact analogue of a $U(1)$ gauge symmetry, which is broken by a charged VEV and preserved by a neutral one.

Next we discuss a deformation that preserves a line and keeps protecting couplings even after breaking the $U(1)$s. Take $\delta W=\epsilon\,x_4^2x_5^3+\epsilon'\,x_3^2x_5^3$, the directions $d$ and $e$ of~\eqref{eq:worked_fivept_term}. By~\eqref{eq:higgs_U1}, this enforces $a_3=a_4=a_5$ and breaks $U(1)^4\to U(1)^2$ with no discrete remnant, while both monomials carry label $1$ in factor $5$ (as well as in factors $1$ and $2$) and preserve $W_5$. In this deformed vacuum, the effective Yukawa coupling $\mathbf{27}_{50}\,\mathbf{27}_{14}\,\mathbf{27}_{23}$ of~\eqref{eq:worked_fivept_term} is neutral under all remaining abelian symmetries, yet at order $\epsilon\epsilon'$ its coefficient is uniquely the coupling $V_{abcde}=0$ of~\eqref{eq:worked_lasso}. Of the $326$ Yukawa couplings that can appear at this order, $143$ are non-zero (all Fibonacci-allowed), $160$ vanish by $U(1)$ and special geometry, and $23$ vanish solely because of $W_5$.\footnote{In algebraic coordinates, beyond first order the deformation must be completed along the curved locus on which $W_5$ survives exactly---the multi-variable analogue of the Dickson family of Appendix~\ref{app:altcomp_quintic} with $s$ replaced by $\epsilon\,x_4^2+\epsilon'\,x_3^2$. In flat coordinates,~\eqref{eq:review_CR_criterion} guarantees that these zeros persist to all orders along this locus; we have checked them explicitly at order $\epsilon\epsilon'$.}

Conversely, consider a deformation that breaks a line and generates couplings it used to forbid. Take $\delta W=\epsilon\,x_1^3x_2x_3$ from Section~\ref{subsec:higgsing}. In 2D it breaks $W_2$ and $W_3$, since $x_1^3x_2x_3$ has $\lambda_{W_2}=\lambda_{W_3}=-1/\varphi\neq\varphi$, and preserves $W_1$, $W_4$ and $W_5$. In 4D the VEVs of $\mathbf 1_{41},\mathbf 1_{42},\mathbf 1_{43}$ carry the label $(1,\tau,\tau,1,1)$ (Table~\ref{tab:higgs_example}). Consider the triple $a=x_2^3x_4^2$, $b=x_2^3x_5^2$ and $c=x_2x_3^2x_4x_5$, i.e.\ $\mathbf{27}_{10}$, $\mathbf{27}_{11}$ and $\mathbf{27}_{98}$. In the deformed vacuum they acquire the Yukawa coupling
\begin{equation}
    Y_{abc}=\langle \mathbf 1_{42}\rangle\,V_{abc\,\mathbf 1_{42}}+\mathcal O(\epsilon^2)\neq0 ,
    \label{eq:Y_generated}
\end{equation}
with $\langle \mathbf 1_{42}\rangle\propto\epsilon$: the four-point coupling $\mathbf{27}_{10}\,\mathbf{27}_{11}\,\mathbf{27}_{98}\,\mathbf 1_{42}$ has factor-2 exponents $(3,3,1,1)$, is Fibonacci-allowed, and contains no decoupled entry, and all such four-point couplings are non-zero. On its own, however, the triple $abc$ carries a single $\tau_2$ and a single $\tau_3$, and it is generated only because the VEV supplies the second $\tau$ in both factors. Meanwhile, the selection rules of $W_1$, $W_4$ and $W_5$, whose labels the VEV does not carry, continue to hold for all effective couplings. In this example the generated coupling also relies on the broken $U(1)$s, so the breaking of the lines accompanies that of the $U(1)$s. Taken together with the previous example, this shows that the two mechanisms are nevertheless independent: lines can survive where the $U(1)$s are broken, protecting couplings that no remaining ordinary symmetry forbids.

This completes the picture at the Gepner point and along its complex-structure deformations. Following the K\"ahler direction, which leaves the Landau--Ginzburg phase, requires going to the mirror, to which we turn to next.

\section{Mirror symmetry and large volume}
\label{sec:mirror}
Using the Landau--Ginzburg construction, we have seen how we can track the presence or the absence of defect lines through different directions of the complex structure moduli space, and we noted that there are directions that preserve at least some of them. However, the construction leaves us at the Gepner point, that is, at a very special locus from the perspective of the target space geometry, deep inside the stringy regime.

We may thus ask whether some or all of the defect lines can be preserved at large volume as well, which necessarily brings us out of the LG description of the quintic. Instead, we can use mirror symmetry: in the mirror LGO the K\"ahler deformations of the quintic simply become the complex structure deformations, and we stay in a regime where we can compute. Before we can make use of this, we have to understand how mirror symmetry acts on the defect lines themselves.

This is what we do in this section. We first show, in general, that two mirror models always have equivalent categories of defect lines, and then check explicitly for the quintic that the target-space selection rules coincide state by state, including an independent computation that uses only data of the mirror. We then follow the K\"ahler modulus of the quintic. It breaks all Fibonacci lines, consistent with~\cite{CordovaRizi2023}, who find that the K\"ahler modulus of the quintic is preserved only by invertible lines. Somewhat surprisingly, however, this does \emph{not} remove all of their consequences: the zeros of the $\mathbf{27}$ superpotential couplings survive at any volume. We discuss two more examples in Section~\ref{sec:orbifolds}.

\subsection{The Greene--Plesser map and TDLs}
\label{sec:GP}

At the Fermat locus we can readily construct the mirror of a Landau--Ginzburg orbifold. Consider a Fermat superpotential
\begin{equation}
    W=\sum_{i=1}^{r}x_i^{\,k_i+2} ,
\end{equation}
with $U(1)$ charges $q_i=\frac{1}{k_i+2}$. This superpotential is invariant under the maximal diagonal phase group
\begin{equation}
    G_{\max}=\prod_{i=1}^{r}\mathbb Z_{k_i+2},
    \qquad
    g_n:\ x_i\mapsto e^{2\pi i\,n_i q_i}\,x_i ,
\end{equation}
and we label a subgroup by its charge vectors $n=(n_1,\dots,n_r)$. We may leave this group as a symmetry group, or gauge a subgroup $H\subseteq G_{\max}$ containing $J=(1,\dots,1)$; spacetime supersymmetry is preserved if $H\subseteq SL$, i.e.\ $\sum_i n_i q_i\in\mathbb Z$ for all $n\in H$. Each additional cyclic factor introduces a projection and a set of twisted sectors~\cite{Vafa1989LG,IntriligatorVafa1990} labelled by $(k_0,k_1,\ldots,k_N)$ as explained in Section~\ref{sec:review}, with the mode shifts~\eqref{eq:review_shifts}.

Mirror symmetry acts on this class of models by exchanging $H$ with its dual group~\cite{GreenePlesser1990,BerglundHubsch1993,BerglundHenningson1994,Krawitz2009}, which is the orthogonal complement of $H$ in $G_{\max}$. With the non-degenerate pairing $\langle n,m\rangle=\sum_i n_i m_i q_i \bmod 1$ on $G_{\max}$, we define
\begin{equation}
    H^{\vee}=\bigl\{\,m\in G_{\max}\ \big|\ \langle n,m\rangle\equiv0
    \ \ \forall\,n\in H\,\bigr\}.
\end{equation}
This is an involution, $(H^\vee)^\vee=H$, and since $\langle n,J\rangle=\sum_i n_iq_i$, we have $J\in H^\vee$ if and only if $H\subseteq SL$. The dual of a consistent model is therefore again consistent, and the classification of Ref.~\cite{BlaszczykOehlmann2016} is closed under $H\mapsto H^\vee$. On the CFT level, orbifolding by $H^\vee$ instead of $H$ is equivalent to flipping the sign of the left-moving $U(1)$ current $J_L$~\cite{GreenePlesser1990},
\begin{equation}
    \omega:\ (J_L,G_L^\pm,T_L)\longmapsto(-J_L,G_L^\mp,T_L),
    \qquad
    q_-\longmapsto-q_- ,
    \label{eq:omega}
\end{equation}
which in the heterotic $(2,2)$ theory exchanges $\mathbf{27}$ and $\overline{\mathbf{27}}$, i.e.\ $h^{2,1}\leftrightarrow h^{1,1}$.

We can see this concretely for the quintic at the Fermat point. For $W=\sum_{i=1}^5x_i^5$ we have $G_{\max}=\mathbb Z_5^5$, and the quintic corresponds to $H=\langle J\rangle\cong\mathbb Z_5$ with $J=(1,1,1,1,1)$. Its dual is the full $SL$ subgroup
\begin{equation}
    H^\vee=\Bigl\{\,m\in\mathbb Z_5^5\ \Big|\ \sum_i m_i\equiv0\bmod5\Bigr\}
    \cong\mathbb Z_5^4\supset\langle J\rangle ,
\end{equation}
so the mirror quintic is the same LGO further orbifolded by the Greene--Plesser group
\begin{equation}
    H_{GP}=H^\vee/\langle J\rangle\cong\mathbb Z_5^3,
    \qquad
    \text{e.g.\ generated by }(0,0,0,1,4),\ (0,0,1,0,4),\ (0,1,0,0,4).
\end{equation}
The 101 $\mathbf{27}$s of the quintic sit in the untwisted ($k_j=0$) sector as the degree-5 monomials $x^a$ of the chiral ring. On the mirror, only the $H_{GP}$-invariant monomial $P=x_1\cdots x_5$ survives untwisted and gives its single $\mathbf{27}$, while the 101 $\overline{\mathbf{27}}$s arise from the $H^\vee$-twisted sectors (one from the purely $J$-twisted sector and $100$ from the $H_{GP}$-twisted sectors). The orbifold carries a dual quantum symmetry $\widehat H_{GP}\cong\mathbb Z_5^3$~\cite{Vafa1989}, acting by phases on the twisted sectors; gauging it returns the quintic.

This duality is exact at the Fermat point and extends to families when deforming away from it. A complex structure deformation of the quintic away from the Fermat point corresponds to a K\"ahler (blow-up) deformation of the mirror quintic and thus leaves the mirror's LGO description. Conversely, in the mirror quintic the unique complex structure deformation $\psi\,x_1 x_2 x_3 x_4 x_5$ of the LG superpotential corresponds to the K\"ahler deformation of the quintic, reaching the large volume limit as $\psi\to\infty$. In this way, we can patch together the complex structure deformations of the quintic and of its mirror to probe the full moduli space of the theory.

\subsubsection*{Mirror symmetry on TDLs}

 Mirror symmetry is not just a map between two spectra but an isomorphism $\Phi$ between the two full conformal field theories~\cite{GreenePlesser1990}. It maps every correlator of the quintic to a correlator of the mirror and only relabels the left-moving $\mathcal N=2$ algebra by the automorphism $\omega$ of~\eqref{eq:omega}. A topological line is defined entirely in terms of such data, so conjugation by $\Phi$,
\begin{equation}
    L\ \longmapsto\ \Phi\, L\,\Phi^{-1},
\end{equation}
maps the lines of one CFT one-to-one onto the lines of the mirror, preserving their fusion, their quantum dimensions and their action on states. No assumption on the lines enters, so this holds for all of them, including those that are not classified.

What happens to a given line follows from $\omega$. E.g. on each minimal model $\omega$ is left charge conjugation, so Verlinde lines go to their conjugates and the self-conjugate Fibonacci lines go to themselves, $W_i\mapsto W_i$. Since $\omega$ exchanges $G_L^+$ and $G_L^-$, lines preserving the B-twist supercharge map to lines preserving the A-twist supercharge and vice versa, while lines that commute with the full $\mathcal N=2$ algebra, like the $W_i$, stay so. In spacetime $\omega$ acts as $E_6$ charge conjugation, $\mathbf{27}\leftrightarrow\overline{\mathbf{27}}$, and leaves the right-movers, and with them spacetime supersymmetry, untouched.

For the quintic we can also see this directly. The mirror differs from the quintic only by the Greene--Plesser orbifold, and all elements of $H^\vee$ are simple currents. By the monodromy argument of Section~\ref{subsec:verlinde_review}, $Q_g(W_i)=0$ for all $g\in H^\vee$, so the five lines $W_i$ commute with the Greene--Plesser projection and are present on both sides with the same fusion $W_i\times W_i=1+W_i$. For a single minimal model this was shown in Ref.~\cite{CordovaRizi2023}. In the next subsection we check state by state that the spectrum, including the line labels, agrees between the quintic and its mirror.

\subsection{Spectrum match on the Mirror}
\label{sec:statematch}
The general argument tells us that the lines act in the same way on both sides of the mirror and that we
expect both theories to have exactly the same symmetries, including their TDLs. 
Indeed, computing the spectrum explicitly gives the expected $E_6\times E_8\times U(1)^4$ with 432 massless multiplets, and the simple
map $(q_-,q^i)\to(-q_-,-q^i)$ on the left-moving charges identifies them one to one. Under this map the 101 untwisted $\mathbf{27}$s of the
quintic go to the 101 twisted $\overline{\mathbf{27}}$s of the mirror, while the single twisted $\overline{\mathbf{27}}$ of the quintic,
its K\"ahler direction, goes to the untwisted $\mathbf{27}$ of the mirror on $P=x_1\cdots x_5$. In every case the Fibonacci label is the 
same. Of course, the mirror labels can also be read off without knowing the quintic: the ground state of the $e^{2\pi ik/5}$-twisted sector of one
$x^5$ factor is the primary with $\mathfrak{su}(2)_3$ label $l=k-1$, so the $\mathbf{27}$ on $x^a$ is matched with the twisted sector
$g=a+(1,1,1,1,1)$, which carries exactly the same labels. Table~\ref{tab:statematch} shows one example from each orbit.

Note that  Mirror symmetry also acts on the 4D $R$-symmetry: This is clear as states with charges $Q^R_{3N}$ of~\eqref{eq:QR} contains the left-moving charge $q_-$, which flips sign under $\omega$. Hence $\Phi$ does not map the $\mathbb Z_{30}^R$ of the quintic onto the $\mathbb Z_{30}^R$ that~\eqref{eq:QR} assigns to the mirror, and the $R$-charges of mirror partners in Table~\ref{tab:statematch} indeed differ. This difference is not physical however but only a gauge transformation as for every pair $\varphi\mapsto\Phi(\varphi)$ we find
\begin{equation}
    Q^{R\vee}_{30}\bigl(\Phi(\varphi)\bigr)\ \equiv\ Q^R_{30}(\varphi)\ +\ 10\,t(\varphi)\ -\ \tfrac65\textstyle\sum_{k}U_k(\varphi)\quad \bmod 30 \, .
    \label{eq:R_mirror_simple}
\end{equation}
The transformation differs slightly, depending on their $E_6$ representation. To keep notation short, we introduced the index 
 $t=1,2,0$ for a $\mathbf{27}$, a $\overline{\mathbf{27}}$ and a singlet in Eqn~\eqref{eq:R_mirror_simple}. The second term is a rotation by the centre of $E_6$ and the third a $U(1)^4$ rotation, so the two $R$-symmetries agree up to gauge transformations, as expected. For example, the $\mathbf{27}$s with $Q^R_{30}=28$ map to $\overline{\mathbf{27}}$s with $Q^{R\vee}_{30}=20,20,14,14,8$, as listed in Table~\ref{tab:statematch}, and on the $H_{GP}$-invariant states, which have $U_k=0$, the map reduces to $Q^R_{30}\mapsto 6-Q^R_{30}$ for the $\mathbf{27}$ and $\overline{\mathbf{27}}$. The same happens in the other Gepner models of the next sections, with the shift given by the centre of $E_6$ and the extra $U(1)$s.

\begin{table}[ht]
\centering\small
\setlength{\tabcolsep}{4pt}
\begin{tabular}{@{}lrlcccll@{}}
\toprule
label & \# & $U(1)^4$ & $Q^R_{30}(\mathbf{27})$ & $Q^R_{30}(\overline{\mathbf{27}})$ & $\mathbb{Z}_5^3$ & mirror $g$ & \texttt{LGOR} sector\\
\midrule
$(1,\tau,1,1,1)$ & 20 & $(-1,-3,-3,-3)$ & $28$ & $20$ & $(2,2,4)$ & $(4,3,1,1,1)$ & $T(8;2,2,4)$\\
$(1,\tau,\tau,1,1)$ & 30 & $(-2,-2,-3,-3)$ & $28$ & $20$ & $(2,3,3)$ & $(4,2,2,1,1)$ & $T(8;2,3,3)$\\
$(\tau,\tau,\tau,1,1)$ & 30 & $(0,-1,-2,-2)$ & $28$ & $14$ & $(3,4,0)$ & $(3,3,2,1,1)$ & $T(6;3,4,0)$\\
$(\tau,\tau,\tau,\tau,1)$ & 20 & $(-1,-1,-1,-2)$ & $28$ & $14$ & $(4,4,4)$ & $(3,2,2,2,1)$ & $T(6;4,4,4)$\\
$(\tau,\tau,\tau,\tau,\tau)$ & 1 & $(0,0,0,0)$ & $28$ & $8$ & $(0,0,0)$ & $(2,2,2,2,2)$ & $T(4;0,0,0)$\\
\midrule  
\end{tabular}
\caption{Mirror partners of the quintic $\mathbf{27}$s. Charges are up to $S_5$ permutations which give \# inequivalent states, summing up to 101. 
The partner is a $\overline{\mathbf{27}}$ of the mirror with the same Fibonacci label and opposite $U(1)^4$ charges, in the twisted sector
$g=a+(1,\dots,1)$ of the mirror orbifold group, where $a$ is the exponent vector of the quintic monomial. The last column gives the 
sector label $T(k_0;k_1,k_2,k_3)$ of its $\overline{\mathbf{16}}$ component. We also give the $\mathbb{Z}_{30}^R$ symmetry charges $Q^R_{30}(\mathbf{27})$ and $Q^R_{30}(\overline{\mathbf{27}})$.}
\label{tab:statematch}
\end{table}
Notice that the discrete symmetry labels under $\mathbb{Z}^3_5$ are the twisted sector labels of which the original quintic had only one which appears like an obvious mismatch of symmetry. However, those discrete symmetries lie within the $U(1)^4$ gauge symmetries and therefore give no extra symmetry which is in fact expected from mirror symmetry. When moving away from the Fermat locus those $U(1)^4$ symmetries are generically broken, and the discrete symmetries may remain as a remnant. 

As a further consistency check, the tree-level couplings of these $101$ twisted-sector (blow-up) moduli can be computed independently on the mirror via Fan--Jarvis--Ruan--Witten (FJRW) invariants~\cite{FJR2013,Chiodo2008}. They reproduce all cubic, quartic, and five-point couplings of the quintic, including the $1{,}345$ genuine Fibonacci zeros of Section~\ref{subsec:quintic_5pt}, which arise on the mirror from a cancellation between Chern-character terms on $\overline{\mathcal M}_{0,5}$; we collect the details of this computation in Appendix~\ref{app:altcomp_mirror}.

\subsection{Large Volume Deformation}
\label{sec:largevol}
It is desirable to study the quintic at generic volume, which, however, removes us from its own LG description. This is precisely why we pass to the mirror quintic, where the quintic K\"ahler deformation becomes a complex-structure (non-Fermat) deformation while keeping us within an LG description.

In the mirror quintic, this deformation adds the unique symmetry-preserving term
\begin{equation}
    \delta W = a\, x_1 x_2 x_3 x_4 x_5
\end{equation}
to the Fermat superpotential. In the spectrum computation we see explicitly that this deformation breaks all four extra $U(1)$ gauge symmetries, and we can immediately anticipate that all non-invertible (Fibonacci) lines are broken as well. Recall that the non-invertible lines of the Fermat model are generated by the Fibonacci lines $W_i = L^{(i)}_{2,0}$, one for each $k=3$ factor: $W_i$ acts on $x_i^l$ by $\langle W_i\rangle=\varphi$ for $l\in\{0,3\}$ and $-\varphi^{-1}$ for $l\in\{1,2\}$, and survives a deformation $\delta S = a\int d^2z\,d^2\theta\,\Phi$ only if it is transparent to $\Phi$. Since $x_1x_2x_3x_4x_5$ has exponent $1$ in every variable, every $W_i$, and likewise every product of them (whose eigenvalue $(-\varphi^{-1})^k$ never equals its quantum dimension $\varphi^k$) is broken. Among the Verlinde lines, only the invertible ones remain, generating the discrete and $R$-symmetries visible in the spectrum. Upon this deformation, the 4D singlet spectrum drops from $330$ to $326$ fields; the four missing states are combinations of the five singlets of Table~\ref{tab:Si}, whose VEVs describe the deformation.

\begin{table}[ht]
\centering\small
\renewcommand{\arraystretch}{1.2}
\begin{tabular}{l c c c c}
\toprule
field & $U(1)^4$ & $\mathbb Z_5^3$ & $Q^R_{30}$ & $\text{Fib}^{\boxtimes5}$\\
\midrule
$S_1$ & $(+5,+5,+5,+5)$ & $(0,0,0)$ & $0$ & $(\tau,\tau,\tau,\tau,\tau)$\\
$S_2$ & $(-5,\phantom{+}0,\phantom{+}0,\phantom{+}0)$ & $(0,0,0)$ & $0$ & $(\tau,\tau,\tau,\tau,\tau)$\\
$S_3$ & $(\phantom{+}0,-5,\phantom{+}0,\phantom{+}0)$ & $(0,0,0)$ & $0$ & $(\tau,\tau,\tau,\tau,\tau)$\\
$S_4$ & $(\phantom{+}0,\phantom{+}0,-5,\phantom{+}0)$ & $(0,0,0)$ & $0$ & $(\tau,\tau,\tau,\tau,\tau)$\\
$S_5$ & $(\phantom{+}0,\phantom{+}0,\phantom{+}0,-5)$ & $(0,0,0)$ & $0$ & $(\tau,\tau,\tau,\tau,\tau)$\\
\bottomrule
\end{tabular}
\caption{The five singlet Higgs fields corresponding to the non-Fermat deformation $\delta W = a\,x_1x_2x_3x_4x_5$ of the mirror quintic. Giving all five equal VEVs breaks all four $U(1)$s and all five Fibonacci lines, while preserving $\mathbb Z_5^3$ and $\mathbb Z_{30}^R$. Their partners on the quintic are $\mathbf 1_{306},\dots,\mathbf 1_{310}$, with opposite $U(1)^4$ charges.}
\label{tab:Si}
\end{table}

These singlets are the 4D Higgs fields corresponding to the non-Fermat deformation: turning on $a$ assigns all five the same VEV, $\langle S_i\rangle = v$, which satisfies both $D$-flatness ($D_a\propto 5(|S_1|^2-|S_{a+1}|^2)=0$) and $F$-flatness. The four lost states are the Goldstone modes $G_a = S_1 - S_{a+1}$ eaten by the four $U(1)$ gauge bosons, leaving the symmetric combination $\sum_{i=1}^5 S_i$ as the single K\"ahler modulus. Note that this VEV leaves invariant the discrete non-$R$ symmetry $\mathbb{Z}_5^3$, the $\mathbb Z_{30}^R$ symmetry, and the $S_5$ permutation symmetry. These are all invertible symmetries that continue to constrain the 4D superpotential, whereas all Fibonacci lines are broken.

One might conclude from this that at large volume all selection rules of the previous sections disappear. This is not the case, because of the special structure of $(2,2)$ moduli spaces. The superpotential couplings of the $101$ $\mathbf{27}$s of the quintic, i.e.\ of its complex-structure moduli, and their covariant derivatives along complex-structure directions are holomorphic functions of the complex-structure moduli alone; the K\"ahler modulus $T$ enters only through the overall normalisation of the K\"ahler potential and the matter metric~\cite{DixonKaplunovskyLouis1990,DistlerGreene1988b}. Therefore, any holomorphic $\mathbf{27}$ coupling that vanishes at the Gepner value $T=T_{\rm G}$ vanishes at every volume. In particular, the $1{,}345$ genuine five-point zeros of Section~\ref{subsec:quintic_5pt} (as well as the four-point zeros already forced by $U(1)^4$ and special geometry) persist all the way to large volume, where they become exact zeros of the classical B-model couplings of the smooth Fermat quintic, with no ordinary symmetry of the smooth geometry to account for them.

It is illuminating to view this ``selection rule without a symmetry'' in two complementary ways:
\begin{itemize}
    \item \emph{Spurion perspective (in the spirit of Seiberg's non-renormalisation argument~\cite{Seiberg1993}).} Treat the K\"ahler modulus $T$ (parametrized locally near the Gepner point by $a$) as a background chiral superfield acting as a spurion for the breaking of $W_i$. Because $a$ carries $\tau$ in every factor, Fibonacci fusion alone would allow a single-$\tau_i$ coupling $V_{abcde}(t,T)$ to be generated at finite $a$ (or via worldsheet instantons $\propto e^{2\pi i T}$ at large volume). However, on the $(2,2)$ locus K\"ahler deformations are $Q_B$-exact in the topological B-model that computes the $\mathbf{27}$ superpotential~\cite{DixonKaplunovskyLouis1990}, so $T$ cannot enter $V_{abcde}$ at all:
    \begin{equation}
        V_{abcde}(t,T)\ =\ V_{abcde}(t,T_{\rm G})\ =\ 0 .
        \label{eq:spurion_argument}
    \end{equation}
    The symmetry-breaking spurion is turned on, but $(2,2)$ B-model decoupling prevents it from appearing in the holomorphic $\mathbf{27}$ sector.

    \item \emph{Topological B-model defect perspective.} Since $W_i$ commutes with the full $\mathcal N=2$ algebra of its factor, it is in particular a B-type defect, and B-type defects of Landau--Ginzburg models are represented by matrix factorisations~\cite{BrunnerRoggenkamp2007}. We have constructed the corresponding factorisation of $x^5-y^5$ explicitly: it has rank one, with factor $(x-\eta^{-1}y)(x-y)(x-\eta y)$ ($\eta=e^{2\pi i/5}$), acts on the chiral ring $\{1,x,x^2,x^3\}$ with the Fibonacci eigenvalues $(\varphi,-1/\varphi,-1/\varphi,\varphi)$, fuses as $W\circ W=1\oplus W$, and survives a deformation by $x^a$ precisely for $a\in\{0,3\}$, matching the first-order survival criterion of Section~\ref{subsec:fib_higgsing}. Because K\"ahler deformations are $Q_B$-exact in the B-model, $W_i$ is broken as a symmetry of the full physical CFT, yet survives as an exact topological symmetry of the B-model across the entire K\"ahler moduli space---which is all that the holomorphic $\mathbf{27}$ couplings see. At large volume it should correspond to a Fourier--Mukai kernel on the smooth quintic~\cite{Orlov2005,BFK2014}, which we have not constructed; non-invertible symmetries of the topological B-model that do not lift to the full CFT were recently discussed in~\cite{CaldararuPantevSharpeSungYu2025}.
\end{itemize}

It is equally important to be clear about what \emph{is} lost at finite volume. Away from the Gepner point, the Fibonacci rule protects only the $\mathbf{27}$ sector: couplings in the $\overline{\mathbf{27}}$ sector (which receive worldsheet instanton corrections $\propto e^{2\pi i T}$), couplings involving $(0,2)$ bundle moduli, and the metrics of these fields all depend non-trivially on $T$ and are no longer constrained by $W_i$. The metric of the $\mathbf{27}$s and of the complex-structure moduli, on the other hand, changes at most by an overall function of $T$~\cite{DixonKaplunovskyLouis1990}, so at tree level it stays block-diagonal in the line labels. By contrast, mixed couplings of the form $\mathbf{27}_a\mathbf{27}_b\mathbf{27}_c\,M_d\,T^n$ with a single $\tau_i$ among $a,b,c,d$ would be allowed by Fibonacci fusion (since $T$ supplies a second $\tau_i$), yet still vanish simply because the $\mathbf{27}$ superpotential is independent of $T$. In short, at the Gepner point the lines constrain all tree-level couplings, whereas at finite volume only the $\mathbf{27}$ sector remembers them; in both regimes, the superpotential zeros are protected against string loops by the heterotic non-renormalisation theorem (Section~\ref{subsec:verlinde_review}).

This also identifies the effects that can lift these zeros at large volume. First, turning on $(0,2)$ bundle-modulus VEVs moves the theory off the $(2,2)$ locus, where $T$ no longer decouples from the $\mathbf{27}$ couplings and worldsheet instantons can in principle enter~\eqref{eq:spurion_argument} and screen the single $\tau_i$ (though in $(0,2)$ linear sigma models such instanton contributions frequently cancel~\cite{SilversteinWitten1995}; whether they vanish for the $1{,}345$ couplings is not known). For the same reason, couplings involving bundle moduli rather than complex-structure moduli are not protected at finite volume, even though at the Gepner point $U(1)^4$ singles out the same $\mathbf 1_{d,j}\mathbf 1_{e,j}$ insertions and the zero holds for them as well. Second, spacetime non-perturbative effects, such as gaugino condensation or NS5-brane instantons, are unconstrained by worldsheet arguments and can generate the couplings. By contrast, perturbative $\alpha'$ corrections and worldsheet instantons cannot lift them on the $(2,2)$ locus, string loops cannot by the non-renormalisation theorem, and corrections to the K\"ahler potential only rescale the physical fields without lifting a holomorphic zero.

To summarize, mirror symmetry maps the TDLs of the quintic one-to-one onto those of its mirror; the K\"ahler modulus breaks every Fibonacci line in the full CFT, yet the holomorphic $\mathbf{27}$ superpotential retains all $1{,}345$ Fibonacci zeros all the way to large volume. While the quintic shows that one should not generically expect a smooth large-volume Calabi--Yau to retain Gepner-point non-invertible symmetries, multi-parameter models can admit partial large-volume, singular or hybrid phases along which some Gepner TDLs survive; we examine toroidal orbifold phases as one such class in the next section. In Section~\ref{sec:selfdual}, we explore a second mechanism, finding special loci in moduli space where new non-invertible duality defects emerge even at large volume.

\section{Orbifold Phases with TDLs}
\label{sec:orbifolds}
Toroidal Orbifolds have been one of the very first string construction on singular spaces, which is mainly due to their feature that they have an exact CFT description and well explored selection rules~\cite{DFMS,HV,FINQ1988,CasasGomezMunoz1991,KO}, which have been revisited and extended more recently~\cite{KPRZ,CaboBizet2013,CaboBizet2013b,KaidiTachikawaZhang2024}.
They should be viewed as special limits of the CY moduli space, which enjoy enhanced symmetries that can be explored in the CFT description and been used for model building. 

A great feature of them is further, that many of those geometries admit a Gepner point description, which allows us to use our machinery to explore those models as a broken phase away from the Fermat locus and possibly find the TDLs from here. 
Note that in this section the $\mathbf{27}$s count $h^{1,1}$, as is common for orbifolds, because we describe the K\"ahler deformations as polynomial deformations of the mirror LGO.
In this section we explore two simple examples:  We first check that in the simplest orbifold, $T^6/\mathbb Z_3$, the
Gepner model reproduces every known symmetry and contains no non-invertible line that does any work. We then turn to non-prime
orbifolds, where the fixed-point structure is richer and where non-invertible selection rules have recently been claimed~\cite{KNO,DJKNO,DKMNO,KobayashiOtsuka2024,OhkiUemura2026}. We use $T^6/\mathbb Z_6$-II as the concrete example as this is also a relevant class of models where a first mini-Landscape standard like models have been systematically found~\cite{BHLR2006,Lebedev,LebedevRoad2008}.
\subsection{Warm-up: \texorpdfstring{$T^6/\mathbb Z_3$}{T6/Z3}}
\label{sec:z3control}
The $T^6/\mathbb Z_3$ orbifold is a classic example where string theory on a singular space has first been studied~\cite{DHVW1985,DHVW1986}.
Recall that in the construction we take the tori to be factorized as 
\begin{align}
T^6=T^2_{(1)}\times T^2_{(2)}\times T^2_{(3)}
\end{align}
We fix each $T^2_\alpha$ basis as the shape of an $SU(3)$ root lattice, which admits a $\mathbb Z_3$ rotation symmetry, which we are modding diagonally, which will produce the orbifold action. The factorized structure allows a complexification of coordinates, that allow a convenient description of the orbifold action as $z^\alpha\mapsto\omega z^\alpha$ with $\omega=e^{2\pi i v_\alpha}$. In order to be a CY quotient the diagonal orbifold action must be an $SU(3)$ rotation, which is the case for the twist vector $v=(\tfrac13,\tfrac13,-\tfrac23)$, which satisfies $\sum v_\alpha=0$. This is a $(2,2)$ model with $\mathcal N=1$ supersymmetry in 4D. The surviving 4D gauge symmetry is $E_6\times SU(3)\times E_8$, given by the $\mathcal{N}=1$ supergravity multiplet, the dilaton and the $E_8\times E_8$ gauge multiplet in addition to several massless chiral multiplets bulk fields. On top come the twisted sectors of each of the $3^3=27$ fixed points in which twisted states reside (See Figure~\ref{fig:Z3Orbi}). The massless spectrum of the orbifold is well known and has been computed in the literature~\cite{DHVW1985,DHVW1986}. 
The spectrum only admits $\mathbf{27}$ representations of $E_6$ which characterize the K\"ahler moduli of the geometry and the blow-up modes of the singularities. Thus the respective geometry is rigid and has no complex structure moduli.
 
\begin{figure}[t!]
\begin{center}
\begin{tikzpicture}[scale=1.15]
\foreach \t/\x in {1/0,2/2.6,3/5.2}{
  \begin{scope}[xshift=\x cm]
  \draw[thick,fill=gray!8] (0,0) -- (1.5,0) -- (0.75,1.299) -- (-0.75,1.299) -- cycle;
  \draw[gray,thin] (1.5,0) -- (-0.75,1.299);
  \fill[red] (0,0) circle (0.06) node[below]{\scriptsize $k_\t{=}0$};
  \fill[red] (0.75,0.433) circle (0.06) node[right]{\scriptsize $1$};
  \fill[red] (0,0.866) circle (0.06) node[left]{\scriptsize $2$};
  \node at (0.4,-0.55) {\small $T^2_{(\t)}$};  
  \end{scope}}  
\end{tikzpicture}
\hfill
{\small
\begin{tabular}[b]{llc}
\toprule
sector & $E_6\times SU(3)$ & multi .\\
\midrule
untwisted   & $(\mathbf{27},\mathbf 3)$           & 3  \\
untwisted   & $(\mathbf{1},\mathbf 1)$           & 9 \\
twisted ($\theta$) & $(\mathbf{27},\mathbf 1)$           & 27 \\
twisted ($\theta$) & $(\mathbf 1,\overline{\mathbf 3})$ & 81 \\
\bottomrule
\end{tabular}}
\end{center}
\caption{\label{fig:Z3Orbi}Left: the $T^6/\mathbb Z_3$ orbifold is factorized into three $T^2$ tori, each of which has three fixed points under the $\mathbb Z_3$ action. The fixed points are labeled by $k_\alpha=0,1,2$. Right: the massless chiral spectrum with standard embedding; the 27 twisted $(\mathbf{27},\mathbf 1)$ sit one at each fixed point $(k_1,k_2,k_3)$.}
\end{figure}
The full symmetry group of the orbifold is well known and has been discussed in the literature~\cite{KPRZ,CaboBizet2013,CaboBizet2013b,KaidiTachikawaZhang2024}. It contains a discrete $R$-symmetry $\mathbb Z_{18}^R$ and a non-Abelian discrete symmetry $\Delta(54)$ for each torus, that originates from the fixed point space-group rule and permutation symmetry of the fixed points in each torus. Its subgroup $\Delta(27)$ commutes with supersymmetry, whereas the transpositions of two fixed points are the rotations $z^\alpha\to-z^\alpha$ of a single torus. These act on the 4D supercharge with a phase $\pm i$ and flip the sign of the superpotential, so $\Delta(54)$ is a non-Abelian discrete $R$-symmetry~\cite{ChenRatzTrautner2013,NRV2020b}. 

\paragraph{The Gepner model description:}
The $T^6/\mathbb Z_3$ orbifold with standard embedding has the $1^9$ model as its Gepner point~\cite{Gepner1988}; its LGO phase, field content and symmetries are discussed in detail in~\cite{Oehlmann2016thesis}.
In the description we group the nine $k=1$ minimal models into three triples. This is clear when constructing this models e.g. as the LGO phase of a GLSM when taking all FI parameters to be negative: Then each triple, together with two $\mathbb Z_3$ actions can be identified with a torus while $\mathbb Z_3^{(7)}$ acts as diagonal $\mathbb Z_3$ orbifold action.  
It is easily checked, that this model only admits a cubic Fermat type of superpotential, which is consistent with the fact that the smooth phase of the orbifold is rigid and has no complex structure moduli.
\begin{center}
\small
\begin{minipage}[t]{0.68\textwidth}\centering
$T^6/\Z_3$ LG Phase\\[3pt]
\begin{tabular}{c|c|ccc|ccc|c}
\toprule 
 & $q_R$ & $\Z_3^{(1)}$ & $\Z_3^{(2)}$ & $\Z_3^{(3)}$ & $\Z_3^{(4)}$ & $\Z_3^{(5)}$ & $\Z_3^{(6)}$ & $\Z_3^{(7)}$ \\
\midrule
$X_1$ & $\tfrac13$ & 1 & 0 & 0 & 0 & 0 & 0 & 1 \\
$Y_1$ & $\tfrac13$ & 1 & 0 & 0 & 1 & 0 & 0 & 0 \\
$Z_1$ & $\tfrac13$ & 1 & 0 & 0 & 2 & 0 & 0 & 0 \\
\midrule
$X_2$ & $\tfrac13$ & 0 & 1 & 0 & 0 & 0 & 0 & 1 \\
$Y_2$ & $\tfrac13$ & 0 & 1 & 0 & 0 & 1 & 0 & 0 \\
$Z_2$ & $\tfrac13$ & 0 & 1 & 0 & 0 & 2 & 0 & 0 \\
\midrule
$X_3$ & $\tfrac13$ & 0 & 0 & 1 & 0 & 0 & 0 & 1 \\
$Y_3$ & $\tfrac13$ & 0 & 0 & 1 & 0 & 0 & 1 & 0 \\
$Z_3$ & $\tfrac13$ & 0 & 0 & 1 & 0 & 0 & 2 & 0 \\
\bottomrule
\end{tabular}
\end{minipage}\hfill
\begin{minipage}[t]{0.28\textwidth}\centering
 Mirror LGO Model\\[3pt]
\begin{tabular}{c|cc}
\toprule 
 & $q_R$ & $\Z_3$ \\
\midrule
$X_1$ & $\tfrac13$ & $\phantom{-}1$ \\
$Y_1$ & $\tfrac13$ & $-1$ \\
$Z_1$ & $\tfrac13$ & $\phantom{-}0$ \\
\midrule
$X_2$ & $\tfrac13$ & $\phantom{-}1$ \\
$Y_2$ & $\tfrac13$ & $-1$ \\
$Z_2$ & $\tfrac13$ & $\phantom{-}0$ \\
\midrule
$X_3$ & $\tfrac13$ & $\phantom{-}1$ \\
$Y_3$ & $\tfrac13$ & $-1$ \\
$Z_3$ & $\tfrac13$ & $\phantom{-}0$ \\
\bottomrule
\end{tabular}
\end{minipage}
\end{center}
The mirror LGO is given on the right.  
It has $36$ $\mathbf{27}$s, matching $h^{1,1}=36$ of $T^6/\mathbb Z_3$. The deformations that bring the tori to finite size are the cubics in three fields of equal $\mathbb Z_3$ charge,
\begin{align}
W=W_{\text{fermat}}+a_1\,X_1X_2X_3+a_2\,Y_1Y_2Y_3+a_3\,Z_1Z_2Z_3 \, .
\end{align}
Together with the six twisted states they form the three $(\mathbf{27},\mathbf 3)$ of $E_6\times SU(3)$, and they leave the $SU(3)$ unbroken. The remaining $27$ cubics $X_aY_bZ_c$, one field from each charge class (including $X_\alpha Y_\alpha Z_\alpha$), are the $(\mathbf{27},\mathbf 1)$ of the $27$ fixed points; a deformation by one of them is a blow-up and breaks the $SU(3)$. The full massless spectrum is given in Table~\ref{tab:z3_full_spectrum}.

Turning to the symmetries of the model, we first note that we have an enhanced $E_6\times SU(3) \times U(1)^6$ gauge symmetry. The additional $U(1)^6$ are analogous to the $U(1)^4$ of the quintic and are broken by the $a_\alpha$ deformations.
Further we have a $\mathbb{Z}_{18}^R$ and a $\mathbb{Z}_3$ discrete symmetry. 

Moreover, since the origin of this model is a product of $A_1$ minimal model, there is no Verlinde line that is non-invertible. So for this model (as well as its deformations) we generically do not expect any non-invertible TDLs that give selection rules beyond the invertible ones. 

\begin{table}[ht]
\centering\small
\renewcommand{\arraystretch}{1.08}\setlength{\tabcolsep}{4pt}
\begin{tabular}{lc@{\hspace{8pt}}ccc@{\hspace{8pt}}cc@{\hspace{8pt}}ccc}
\toprule
$E_6\times SU(3)$ & $k$ & $Q^2_{T_1}$ & $Q^2_{T_2}$ & $Q^2_{T_3}$ & $Q_{\mathbb Z_3}$ & $Q^R_{\mathbb Z_{18}}$ & fixed pt. & \# & mode\\
\midrule 
$(\mathbf{27},\mathbf 3)_{U1}$ & $0$ & $0$ & $0$ & $0$ & $0$ & $12$ & bulk & 1 & ($T_{3}$) \\
$(\mathbf{27},\mathbf 3)_{U2}$ & $0$ & $0$ & $0$ & $0$ & $1$ & $0$ & bulk & 1 & ($T_{1}$) \\
$(\mathbf{27},\mathbf 3)_{U3}$ & $0$ & $0$ & $0$ & $0$ & $2$ & $0$ & bulk & 1 & ($T_{2}$) \\
$(\mathbf{27},\mathbf 1)_{T}$ & $1$ & $w_{i}$ & $w_{j}$ & $w_{k}$ & $0$ & $16$ & $(i,j,k)$ & 27 &  \\
\midrule 
$(\mathbf 1,\mathbf 1)_{A,1}$ & $0$ & $-3w_{i}$ & $0$ & $0$ & $0$ & $0$ & bulk & 3 & $T_{1}$ \\
$(\mathbf 1,\mathbf 1)_{A,2}$ & $0$ & $0$ & $-3w_{j}$ & $0$ & $0$ & $0$ & bulk & 3 & $T_{2}$ \\
$(\mathbf 1,\mathbf 1)_{A,3}$ & $0$ & $0$ & $0$ & $-3w_{k}$ & $0$ & $0$ & bulk & 3 & $T_{3}$ \\
\midrule 
$(\mathbf 1,\bar{\mathbf 3})_{B1}$ & $1$ & $w_{i}$ & $w_{j}$ & $-2w_{k}$ & $0$ & $4$ & $(i,j,k)$ & 27 & $B_{ijk}$ \\
$(\mathbf 1,\bar{\mathbf 3})_{B2}$ & $1$ & $w_{i}$ & $-2w_{j}$ & $w_{k}$ & $1$ & $16$ & $(i,j,k)$ & 27 & $B_{ijk}$ \\
$(\mathbf 1,\bar{\mathbf 3})_{B3}$ & $1$ & $-2w_{i}$ & $w_{j}$ & $w_{k}$ & $2$ & $16$ & $(i,j,k)$ & 27 & $B_{ijk}$ \\
\midrule 
$(\mathbf 1,\mathbf 1)_{B,1}$ & $0$ & $-3w_{i}$ & $0$ & $0$ & $1$ & $0$ & bulk & 3 & $m$ \\
$(\mathbf 1,\mathbf 1)_{B,2}$ & $0$ & $0$ & $-3w_{j}$ & $0$ & $1$ & $12$ & bulk & 3 & $m$ \\
$(\mathbf 1,\mathbf 1)_{B,3}$ & $0$ & $0$ & $0$ & $-3w_{k}$ & $1$ & $6$ & bulk & 3 & $m$ \\
$(\mathbf 1,\mathbf 1)_{C,1}$ & $0$ & $-3w_{i}$ & $0$ & $0$ & $2$ & $12$ & bulk & 3 & $m$ \\
$(\mathbf 1,\mathbf 1)_{C,2}$ & $0$ & $0$ & $-3w_{j}$ & $0$ & $2$ & $0$ & bulk & 3 & $m$ \\
$(\mathbf 1,\mathbf 1)_{C,3}$ & $0$ & $0$ & $0$ & $-3w_{k}$ & $2$ & $6$ & bulk & 3 & $m$ \\
\bottomrule
\end{tabular}
\caption{Massless spectrum of the $(1)^9$ Gepner model quotiented by an additional $\mathbb{Z}_3$. At the Fermat point, the model admits an $SU(3) \times U(1)^6 \times \mathbb{Z}_3 \times \mathbb{Z}_{18}^R$ symmetry.
The Abelian symmetries come in $U(1)^2_\alpha$ blocks with  
charges $w_1=(1,0)$, $w_2=(-1,1)$, $w_3=(0,-1)$. 
 On the right, respective torus and fixed point blow-up modes are highlighted.}
\label{tab:z3_full_spectrum}
\end{table}

Thus, we use this model as a warmup to show, how we can match all standard symmetries with those of the orbifold phase. Note that, similar as with the quintic, the spectrum above admits only the dilaton as a neutral uncharged fields, but the full theory has otherwise no modulus and the full symmetry is 
\begin{align}
G=E_6 \times SU(3) \times U(1)^6 \times \mathbb{Z}_3 \times \mathbb{Z}_{18}^R \,. 
\end{align} 
Using the mirror model, we can easily identify the singlets that attain a VEV under each $a_\alpha$ deformation~\cite{Oehlmann2016thesis}. 
I.e for $a_\alpha$, the singlets in question are $\mathbf 1_{A,\alpha,i}$, which are those that are $\mathbb{Z}_3 \times \mathbb{Z}_{18}^R$ symmetry neutral.
For a fixed $\alpha$ D- and F-flatness relates the three singlets with charges $i$ to attain the same VEV and thus, while 2 singlets are eaten to give mass to their respective $U(1)^2_\alpha$ one overall linear combination survives which is the torus modulus field, as expected (with the VEV parametrizing its size). As these singlets admit a non-minimal charge, e.g. the other twisted fields have only $\frac13$ charges, there is now a $\mathbb{Z}_3^2$ remnant of the overall symmetry, which together with the $S_3$ permutation symmetry yields the expected $\Delta(54)$ non-Abelian symmetry group.
The residual singlets become massive, upon taking the $S_3$ covariant Yukawa coupling, and inserting the VEV 
\begin{align}
W_{4D} &\supset \lambda \sum_{\alpha=1}^{3} \epsilon_{ijk}\,
   \mathbf 1_{A,\alpha}^{\,i}\, \mathbf 1_{B,\alpha}^{\,j}\, \mathbf 1_{C,\alpha}^{\,k}
\rightarrow  
 \lambda \sum_{\alpha=1}^{3} v_\alpha\,
  \begin{pmatrix} \mathbf 1_{B,\alpha}^1 & \mathbf 1_{B,\alpha}^2 & \mathbf 1_{B,\alpha}^3 \end{pmatrix}
  \begin{pmatrix} 0 & 1 & -1 \\ -1 & 0 & 1 \\ 1 & -1 & 0 \end{pmatrix}
  \begin{pmatrix} \mathbf 1_{C,\alpha}^1 \\ \mathbf 1_{C,\alpha}^2 \\ \mathbf 1_{C,\alpha}^3 \end{pmatrix} ,
\end{align}
which is a rank $2$ mass matrix and thus removes 2 combinations of $B$ and $C$ fields: two $B$ and two $C$ singlets become massive, so per torus one $A$, one $B$ and one $C$ singlet remain. Thus from the 27 $E_6 \times SU(3)$ neutral singlet fields, we are left with only 9 after all three $a_\alpha$ deformations, which matches our orbifold count perfectly.  
\subsection{Non-prime orbifolds and the \texorpdfstring{$\mathbb Z_6$}{Z6}-II example}
\label{sec:z6II}
Finally, we discuss an example which does have  non-trivial TDLs in its toroidal orbifold phase.  This may at first come as a surprise as we would expect non-trivial TDLs in cases of non-Abelian orbifolds \cite{Heckman,DKMNO,KaidiTachikawaZhang2024,KNO}, while we are discussing only a cyclic one here.

The key point however is, that $\mathbb Z_6$ is non-prime, so it admits
a $\mathbb{Z}_2$ action on $\mathbb{Z}_3$ torus,
as well as a $\mathbb{Z}_3$ action on $\mathbb{Z}_2$
which effectively acts as a permutation and thus non-Abelian in those sectors. These selection rule are usually called the space-group selection rule as e.g. discussed in \cite{KPRZ,RamosSanchezVaudrevange2019} but their non-invertible nature from the target space point of view was only recently been discussed in \cite{KNO}. As we show in the following, those selection rules indeed follow from non-invertible TDLs on the worldsheet. 

First, the toroidal orbifold as defined in the same way as above but with a torus action that identifies the three (complex) torus coordinates  with the shift vector $v=\frac16(1,3,2)$.
The orbifold admits three qualitatively different types of twisted sectors and the main difference to the $\Z_3$ orbifold, is the presence of fixed tori.
The fixed point structure is given in the Figure~\ref{fig:Z6Orbi}.

 \begin{figure}[t!]
\centering
\begin{minipage}[c]{0.70\textwidth}\centering
\resizebox{\linewidth}{!}{%
\begin{tikzpicture}[scale=1.0]
\node at (0.4,1.85) {\small $T^2_{(1)}$ };
\node at (3.85,1.85) {\small $T^2_{(2)}$ };
\node at (7.3,1.85) {\small $T^2_{(3)}$ };
\begin{scope}[yshift=0cm]
 \node[anchor=east] at (-1.2,0.65) {$\theta,\ \theta^5$};
 \begin{scope}[xshift=0cm]\hexcell{gray!8}\fp{(0,0)}\end{scope}
 \begin{scope}[xshift=3.2cm]\sqcell{gray!8}
   \fp{(0,0)}\fp{(0.65,0)}\fp{(0,0.65)}\fp{(0.65,0.65)}\end{scope}
 \begin{scope}[xshift=6.9cm]\hexcell{gray!8}
   \fp{(0,0)}\fp{(0.75,0.433)}\fp{(0,0.866)}\end{scope}
\end{scope}
\begin{scope}[yshift=-2.3cm]
 \node[anchor=east] at (-1.2,0.65) {$\theta^2,\ \theta^4$};
 \begin{scope}[xshift=0cm]\hexcell{gray!8}\fp{(0,0)}
   \fpo{(0.75,0.433)}\fpo{(0,0.866)}
   \draw[blue,<->,thin] (0.66,0.52) to[bend right=25] (0.09,0.84);\end{scope}
 \begin{scope}[xshift=3.2cm]\sqcell{red!25}
   \node at (0.65,0.65) {\scriptsize fixed};\end{scope}
 \begin{scope}[xshift=6.9cm]\hexcell{gray!8}
   \fp{(0,0)}\fp{(0.75,0.433)}\fp{(0,0.866)}\end{scope}
\end{scope}
\begin{scope}[yshift=-4.6cm]
 \node[anchor=east] at (-1.2,0.65) {$\theta^3$};
 \begin{scope}[xshift=0cm]\hexcell{gray!8}\fp{(0,0)}
   \fpo{(0.75,0)}\fpo{(0.375,0.65)}\fpo{(-0.375,0.65)}
   \draw[blue,<->,thin] (0.72,0.10) to[bend right=20] (0.43,0.57);
   \draw[blue,<->,thin] (0.28,0.65) -- (-0.28,0.65);\end{scope}
 \begin{scope}[xshift=3.2cm]\sqcell{gray!8}
   \fp{(0,0)}\fp{(0.65,0)}\fp{(0,0.65)}\fp{(0.65,0.65)}\end{scope}
 \begin{scope}[xshift=6.9cm]\hexcell{red!25}
   \node[fill=red!25,inner sep=1pt] at (0.375,0.65) {\scriptsize fixed};\end{scope}
\end{scope}
\end{tikzpicture}}
\end{minipage}\hfill
\begin{minipage}[c]{0.27\textwidth}\centering
\small
\begin{tabular}{l|ccc}
\toprule
sector & $\mathbf{27}$ & $\overline{\mathbf{27}}$ & $\mathbf 1$ \\
\midrule
untw.         & 3  & 1 & 7   \\
$\theta $     & 12 & 0 & 84  \\
$\theta^2 $   & 12 & 6 & 81  \\
$\theta^3$    & 8  & 4 & 52  \\
\midrule
total         & 35 & 11 & 224 \\
\bottomrule
\end{tabular}
\end{minipage}
\caption{\label{fig:Z6Orbi}Left: fixed-point structure of $T^6/\mathbb Z_6$-II on the $G_2\times SU(2)^2\times SU(3)$ lattice, one row per twisted sector. Filled dots are fixed points, open dots are fixed points that $\theta$ permutes (blue arrows), and shaded cells are fixed tori. In the $\theta^2$ sector two fixed points of $T^2_{(1)}$ are exchanged, and in the $\theta^3$ sector three are permuted. Right: the massless $E_6$ spectrum per sector with standard embedding.}
\end{figure}

A key feature which will be important for us is the fact that some fixed tori in the $\theta^2$ and $\theta^3$ twisted sectors is still further identified by freely acting elements of the full orbifold group, which is exactly at the core of the group-like fusion rule in this model as we will discuss momentarily. 
Note that the model admits both $\mathbf{27}$ and $\overline{\mathbf{27}}$-plets that are hosted in some sectors.

The orbifold breaks down the gauge symmetry to $E_6 \times  U(1)_A\times U(1)_B$. In addition, we have several discrete symmetry factors that are well explored in the literature \cite{KNPRR,CaboBizet2013}. Disentangling the R-symmetry from other discrete symmetries we have
\begin{align}
    G_{disc}=  \mathbb Z_{72}^R  \times D_4 \times \Delta(54) \, .
\end{align}
Note that the two non-Abelian symmetries are due to $SU(2)^2$ and $SU(3)$ torus, respectively. 
The interesting novel part however, are the states in the $\theta^2$ and $\theta^3$ sectors, associated to fixed tori that are not at the origin of the $T^2_{(1)}$ torus  \cite{KaidiTachikawaZhang2024,KNO}: 
E.g. in the $g=\theta^2$ sector, the $h=\theta^3$ element still acts as a permutation of two fixed points say $k=1$ and $k=2$. Thus the string states are given by the state $[P]=u_{1}+u_{2}$ and the labels $k=1,2$ which is an orbit or $[0]$ for $k=0$ that is the trivial class
. This can be viewed as a gauging of the $\mathbb{Z}_2$ that inverts $\mathbb{Z}_3$ as now $k=1$ and its inverse $k=-1$ are identified. Thus $[0]$ and $[P]$ are conjugacy classes of $S_3=\mathbb Z_3\rtimes\mathbb Z_2$, where $[P]$ has two elements. 

Couplings of these combinations no longer follow a group law. Before the
identification, the fixed points carry $\mathbb{Z}_3$ labels $k\in\{0,1,2\}$
and couplings conserve $k$ mod 3. After identifying $k\sim -k$, only the
classes $[0]$ and $[P]=\{1,2\}$ remain, and their products follow from adding
representatives:
\begin{equation}
  [P]\otimes[P]=2\,[0]\oplus[P].
\end{equation}
The last product is thus not a single class: a coupling of two $[P]$ states can
end on either the untwisted fixed point or on $[P]$ again. The classes are told apart by the characters of $S_3$, i.e.\ they are the labels of lines with the fusion ring of $\mathrm{Rep}(S_3)$, so the selection rule is non-invertible and is usually referred to as being \textit{group theoretical} 
fusion rules \cite{KNO,DJKNO,DKNNO}. 

The story is fairly similar for the $\theta^3$ sector: Here we have a permutation of three fixed points that interchange the 3 non-trivial charges of $\mathbb{Z}_2 \times \mathbb{Z}_2$.
Interchanging 3 fixed points is again, similar to a $\mathbb{Z}_3$ gauging and thus we have representations of $A_4=(\mathbb{Z}_2 \times \mathbb{Z}_2)\rtimes \mathbb{Z}_3$. 
Here the two classes are $[0]$ for the origin and $[P]$ for the three permuted fixed points, with the analogous rule  
\begin{align}
    [P] \otimes [P]=3\,[0]\oplus 2\,[P] \, .
\end{align} 
Thus the non-invertible symmetry is given by an $\mathrm{Rep}(S_3)$ and $\mathrm{Rep}(A_4)$ factor as  
\begin{align}\label{eq:CNI_orbifold}
  \mathcal{C}_{NI}=  \mathrm{Rep}(S_3\times A_4) \, .
\end{align} 

The above description of the non-invertible symmetry is derived from the target space perspective and it raises the question, if it is realized through the respective TDLs of the 2D worldsheet theory as well. 
In order to answer this question, we take the familiar route by first constructing the Gepner model of the above geometry, finding the 2d TDLs there and then see if some of them survive the deformation to the toroidal orbifold phase.

\paragraph{The Gepner model description}
Also this orbifold admits a Gepner model description in terms of a Landau-Ginzburg orbifold. 
In Gepner model language, this is an  $(4)(2)^2 (1)^4$ model
with LGO charges given in Table~\ref{tab:T6/Z6LGO}. 
That this is the right model can be seen by observing the block torus structure of the fields:
\begin{align}
    W_1=x_1^6+x_4^3+z^2\,\quad  W_2=x_2^4 + x_3^4+z^2\, \quad W_3=x_5^3+x_6^3+x_7^3
\end{align}
which correspond to elliptic curves with $SU(3),SO(4),SU(3)$ torus respectively where we  need to remove the $z^2$ terms as those get massive in the LGO description. Note that at this level, we cannot tell apart $SU(3)$ and $G_2$ lattice. However the $q_R$ orbifold action, now does. 
In LG language: $q_R$ acts with order six on the block $W_1$, but with order three on $W_3$. Note also that $W_1$ is a cubic in $X=x_1^2$, $W_1=X^3+x_4^3$, which we use below to construct lines beyond the Verlinde ones. 
The Fermat superpotential is then simply the sum of the three blocks and the diagonal orbifold action
\begin{equation}
W= W_1+W_2+W_3 \, .
\end{equation}  
With this information we can compute the worldsheet and 4D symmetries of the theory.
\begin{table}[t!] 
\begin{center}
\small
\begin{minipage}[t]{0.56\textwidth}\centering
$(4)(2)^2 (1)^4$ LG Model\\
\begin{tabular}{cc|cccc}
\toprule
 &  $q_R$ & $\Z_6^{\theta}$ & $\Z_3^{(a)}$ & $\Z_3^{(b)}$ \\
\midrule
$x_1$ & $\tfrac16$ & 1 & 0 & 0 \\
$x_4$  & $\tfrac13$ & 0 & 0 & 0 \\
\midrule
$x_2$  & $\tfrac14$ & 3 & 0 & 0 \\
$x_3$  & $\tfrac14$ & 0 & 0 & 0 \\
\midrule
$x_5$  & $\tfrac13$ & 2 & 0 & 1 \\
$x_6$  & $\tfrac13$ & 0 & 1 & 1 \\
$x_7$  & $\tfrac13$ & 0 & 2 & 1 \\
\bottomrule
\end{tabular}
\end{minipage}\hfill
\begin{minipage}[t]{0.40\textwidth}\centering
Mirror LG Model\\[3pt]
\begin{tabular}{ccc}
\toprule
 &   $q_R$ \\
\midrule
$x_1$  & $\tfrac16$ \\
$x_4$  & $\tfrac13$ \\
\midrule
$x_2$  & $\tfrac14$ \\
$x_3$  & $\tfrac14$ \\
\midrule
$x_5$  & $\tfrac13$ \\
$x_6$  & $\tfrac13$ \\
$x_7$  & $\tfrac13$ \\
\bottomrule
\end{tabular}
\end{minipage}
\end{center}
    \caption{World sheet fields and charges of the 
    $(4)(2)^2 (1)^4$ LG model and its mirror. Superfields are collected in rows according to their corresponding (geometric) torus.}
    \label{tab:T6/Z6LGO}
\end{table}
At the Fermat locus, the continuous symmetry is again enlarged by a couple of additional factors 
\begin{align}
    G_{cont}=E_6  \times U(1)_A\times U(1)_B \times E_8 \times  U(1)_{G_2} \times U(1)_2\times U(1)_2' \times U(1)_3^2 \, ,
\end{align}
where $U(1)_A\times U(1)_B$,  is the gauge group of the orbifold phase and the five extra factors belong to the $G_2$ torus ($Q_{G_2}$), the $SU(2)^2$ and the $SU(3)$ torus, respectively.
The extra $U(1)_2'$ differs from the other $U(1)$s in that it is not a phase rotation of the LG fields $x_i$. Its current is $J'=i\psi_2\psi_3$, built from the Ising fermions of the two $k=2$ factors $x_2,x_3$. It pairs up states that have identical phase charges but sit in different twisted sectors, that is $T_{k_0}$ and $T_{k_0+12}$. For such a pair $s,s'$ the states of definite charge are $s\pm s'$, with $Q_2'=\pm2$ or $\pm4$ when normalized like $Q_2$, while states without a partner are neutral (see Table~\ref{tab:Z6IIGepnerSpectrum}).

The defect lines are then read off from the power of the respective minimal model: each $x^{k+2}$ building block of the Gepner model contributes the $\mathfrak{su}(2)_k$ Verlinde lines $L_\ell$, $\ell=0,\dots,k$, and we keep those that are invariant under the orbifold, i.e.\ that can be dressed to commute with the worldsheet supercurrents, the spacetime supercharge and the orbifold currents of the heterotic Gepner model. For example, the Ising lines $\sigma_2,\sigma_3$ carry an odd $\mathfrak{su}(2)_2$ label. To commute with the worldsheet supercurrent such a line must be dressed by an invertible phase of its factor, and this dressing rotates the spacetime supercharge, i.e.\ the $\mathbf{16}$ of $SO(10)\subset E_6$, by a phase. For a single $\sigma_i$ this phase cannot be removed, while for $\sigma_2\sigma_3$ the phases of the two factors cancel, so only the combination is orbifold invariant. With \texttt{LGOR} we find that the allowed patterns of odd labels on $x_1,x_2,x_3$ are generated by $\{x_1\}$ and $\{x_2,x_3\}$, so $L_1$ survives on its own.
 
This is great, so we can readily obtain the respective lines, as given below together with their quantum dimension
\begin{align}
 \begin{array}{|l||c|c|c|c|c|c|c|}\hline
    \text{line} & L_1 & L_2 & L_3 & L_4 & \psi_2,\ \psi_3 &  \sigma_2\sigma_3 &  L_2\,\sigma_2\sigma_3 \\ \hline
    d & \sqrt{3} & 2 & \sqrt{3} & 1 & 1 & 2 & 4 \\ \hline
    \end{array}
    \end{align}
    The $\mathfrak{su}(2)_4$ lines have fusion rules given as 
\begin{equation}\label{eq:su2_4_fusion}
\begin{aligned}
L_1\otimes L_1&=1\oplus L_2\,, & L_1\otimes L_2&=L_1\oplus L_3\,, & L_2\otimes L_2&=1\oplus L_2\oplus L_4\,,\\
L_4\otimes L_4&=1\,, & L_4\otimes L_1&=L_3\,, & L_4\otimes L_2&=L_2\,.
\end{aligned}
\end{equation}
Note that the odd lines are genuine non-invertible, as they have non-integer quantum dimension and that the 
 even lines $\{1,L_2,L_4\}$ close among themselves. Indeed the even lines form the $\mathrm{Rep}(S_3)$ fusion ring with $L_4$ the sign and $L_2$ the two-dimensional representation. 
 The fields $x_2,x_3$ are $\mathfrak{su}(2)_2$ factors, i.e.\ Ising-type, with primaries $1,\sigma,\psi$.
 Their fusion is 
 $\sigma_i\otimes\sigma_i=1\oplus\psi_i$, so $(\sigma_2\sigma_3)\otimes(\sigma_2\sigma_3)=1\oplus\psi_2\oplus\psi_3\oplus\psi_2\psi_3$, the Tambara--Yamagami fusion for $\mathbb Z_2\times\mathbb Z_2$, up to the invertible dressing.
 
 Note that $\sigma_2\sigma_3$ is not one of the reflection-symmetric combinations $U+U^{-1}$ of a translation of the $SU(2)^2$ torus and its image under $z\to-z$, as they appear for $S^1/\mathbb Z_2$ in~\cite{KaidiTachikawaZhang2024}. Those annihilate all states in the odd twisted sectors, whereas $\sigma_2\sigma_3$ acts with modulus $2$ on the ones with label $(\mu|1,\psi)$.
 
We can next compute the action of the states on powers of the chiral primaries. The lines act on the chiral primaries $x_i^{\ell}$ of each factor by $S_{a\ell}/S_{0\ell}$, which defines the labels just as in the quintic case:  for $x_1$ we write $\ell_1=0,1,2,3,4$ as $1,\mu,\rho,\mu',1'$, and for $x_2,x_3$ we use the Ising primaries $1,\sigma,\psi$, see Table~\ref{tab:z6II_labels}.
\begin{table}[ht]
\centering
\renewcommand{\arraystretch}{1.2}
\begin{tabular}{@{}l ccccc@{}}
\toprule
 & $\ell=0$ & $1$ & $2$ & $3$ & $4$\\
\midrule
$x_1^\ell$ & $1$ & $\mu$ & $\rho$ & $\mu'$ & $1'$\\
$x_2^\ell,\ x_3^\ell$ & $1$ & $\sigma$ & $\psi$ & & \\
$x_4^\ell,\dots,x_7^\ell$ & $1$ & $1$ & & & \\
\bottomrule
\end{tabular}
\caption{\label{tab:z6II_labels} TDL labels of the powers $x_i^\ell$  of the coordinates. }
\end{table}
 As for the quintic, the label of a 4D state is read off from the right-moving charges of its vertex operator, and we write it as $(\ell_1|\ell_2,\ell_3)$, supplemented below by the $\mathrm{Rep}(A_4)$ label $a$, in Table~\ref{tab:Z6IIGepnerSpectrum} and Appendix~\ref{app:spectrum}.

As we are going to see, momentarily, the above lines break to the $\mathrm{Rep}(S_3)$ lines that we expect from the orbifold phase.
Before we discuss this breaking however we note, that we also expect a fusion line which at least contains the $\mathrm{Rep}(A_4)$. Recall however, that those lines should include 3 dimension, so we expect lines with quantum dimension three, which however is not the case for the above Verlinde lines. So if we want to also find the matching origin to those 4d selection rules, it cannot come from a Verlinde line. 
 
Instead we propose that the corresponding line is a matrix factorization line.  A line separating two copies of an LG model with superpotential $W$ is a matrix factorisation $Q^2=W(x)-W(x')$, where $x$ and $x'$ are the fields on the two sides of the line~\cite{KapustinLi2003,BrunnerRoggenkamp2007}. Fusion of two lines is the tensor product of their factorisations, and a line acts on a chiral field $\phi(x)$ by an explicit residue formula, so its action on the chiral ring, and with it on the couplings of chiral fields, can be computed directly~\cite{BrunnerGaberdiel2005,BrunnerRoggenkamp2007,AmbrosinoGaberdielNakayama2026}.\footnote{ More general lines exist: lines of LG orbifolds are equivariant matrix factorisations~\cite{BrunnerCarquevillePlencner2013,CarquevilleRunkel2012}, the A-type lines are the mirror images of B-type lines, and there are duality defects, such as the Greene--Plesser defect $D$ of Section~\ref{sec:selfdual}. We do not need them here.}

Unlike Verlinde lines and phases, MF lines can mix chiral fields with identical invertible charges. 

The MF lines live on the $G_2$ block $W_1=x_1^6+x_4^3$. With $X=x_1^2$ it becomes the Fermat cubic $X^3+x_4^3$, whose exchange $X\leftrightarrow x_4$ is not a symmetry of $W_1$ (since $X=x_1^2$ cannot be solved for $x_1$) but still defines a matrix factorisation $S_a$, $a^3=1$. Bound with the phases $g^2,g^3,g^4$ of $\mathbb Z_6\subset U(1)_{G_2}$ it gives a single simple line $\mathcal L^{A_4}_a$ of quantum dimension $3$, which acts diagonally on all states except the degenerate pair built on $x_1^3$ and $x_1x_4$, where it picks out one combination. The three choices of $a$ give three such lines, related by $x_4\to e^{2\pi i/3}x_4$. We discuss the details of this construction in Appendix~\ref{app:A4line}. We write the line as  $\mathcal L^{A_4}_a$, $a^3=1$, with the fusion 
\begin{equation}
  \mathcal L^{A_4}\otimes \mathcal L^{A_4}=1\oplus g^2\oplus g^4\oplus 2\,\mathcal L^{A_4}\,,\qquad g^{\pm2}\otimes\mathcal L^{A_4}=\mathcal L^{A_4}\,,
\end{equation}
where the two one-dimensional representations of $A_4$ are the invertible phases $g^{\pm2}$ ,and $g=e^{-2\pi i Q_{G_2}/6}$ is the $\mathbb Z_6$ subgroup of $U(1)_{G_2}$ . 
 
As for $\mathfrak{su}(2)_4$, the eigenvalues of these lines define labels. We find the labels $1,\nu,\kappa,\bar\kappa$, on which the lines act as the character table of $A_4$:
\begin{equation}\label{eq:A4labels}
\begin{array}{c|cccc}
 \text{label} & 1 & \nu & \kappa & \bar\kappa\\
 Q_{G_2}\ \mathrm{mod}\ 6 & 0,\ 3_+ & 3_- & 2,\ 5 & 1,\ 4\\ \hline
 1 & 1 & 1 & 1 & 1\\
 g^2 & 1 & 1 & \omega & \omega^2\\
 g^4 & 1 & 1 & \omega^2 & \omega\\
 \mathcal L^{A_4}_a & 3 & -1 & 0 & 0
\end{array} 
\end{equation}
with $\omega=e^{2\pi i/3}\,$.
The label $1$ is the trivial one, on which every line acts by its quantum dimension. The label $\nu$ is seen only by $\mathcal L^{A_4}_a$, while $\kappa$ and $\bar\kappa$ are already told apart by the invertible phases.  Summarizing, we find the following 4d non-invertible selection rule at the Gepner point. 
\begin{align}\label{eq:CNI_gepner}
  \mathcal C_{NI}=\mathrm{Rep}(S_3)\boxtimes\mathrm{TY}(\mathbb Z_2\times\mathbb Z_2)\boxtimes\mathrm{Rep}(A_4)\,,
\end{align} 
where we left out the odd lines $L_1,L_3$, which do not commute with $\mathcal L^{A_4}_a$ and break in the orbifold phase.
With the discussion of all those lines, we can finally compute all the TDL labels of all 4d states.  
 
The full list of fields and their charges is given in Table~\ref{tab:z6II_full_spectrum} of the appendix, but in the following we focus on the $E_6$
reps and all their symmetry charges as well as the singlets $\mathbf 1_{T_i}$ that blow up the three tori in the mirror dual description. 

\begin{table}[t!]
\centering\scriptsize
\renewcommand{\arraystretch}{1.1}\setlength{\tabcolsep}{2.2pt}
\begin{tabular}[t]{@{}l@{\hspace{5pt}}cc@{\hspace{5pt}}cccc@{\hspace{5pt}}c@{\hspace{5pt}}lc@{}}
\toprule
field & $Q_A$ & $Q_B$ & $Q_{G_2}$ & $Q_2$ & $Q_2'$ & $Q_3$ & $Q^R_{72}$ & TDL label & \# \\
\midrule
$\mathbf{27}_{U1}$ & $3$ & $0$ & $0$ & $0$ & $0$ & $0$ & $70$ & $(1'|1,1;\,1)$ & 1 \\
$\mathbf{27}_{U2}$ & $0$ & $6$ & $0$ & $0$ & $0$ & $0$ & $70$ & $(1|1,1;\,1)$ & 1 \\
$\mathbf{27}_{U3}$ & $-3$ & $-6$ & $0$ & $0$ & $0$ & $0$ & $70$ & $(1|\psi,\psi;\,1)$ & 1 \\
$\mathbf{27}_{1A}$ & $-1$ & $-1$ & $-1$ & $0$ & $\pm2$ & $w_a$ & $70$ & $(\mu|\sigma,\sigma;\,\kappa)$ & 3 \\
$\mathbf{27}_{1B^*}$ & $-1$ & $-1$ & $-1$ & $0$ & $\pm2$ & $w_a$ & $34$ & $(\mu|\sigma,\sigma;\,\kappa)$ & 3 \\
$\mathbf{27}_{1C}$ & $-1$ & $-1$ & $-1$ & $\pm2$ & $0$ & $w_a$ & $70$ & $(\mu|1,\psi;\,\kappa)$ & 6 \\
$\mathbf{27}_{2A}$ & $1$ & $4$ & $4$ & $0$ & $0$ & $-w_a$ & $70$ & $(1|1,1;\,\bar\kappa)$ & 3 \\
$\mathbf{27}_{2B}$ & $1$ & $4$ & $-2$ & $0$ & $0$ & $-w_a$ & $70$ & $(\rho|1,1;\,\bar\kappa)$ & 3 \\
$\mathbf{27}_{3A}$ & $0$ & $-3$ & $3$ & $0$ & $\pm2$ & $0$ & $70$ & $(\mu|\sigma,\sigma;\,1)^\dagger$ & 1 \\
$\mathbf{27}_{3B^*}$ & $0$ & $-3$ & $3$ & $0$ & $\pm2$ & $0$ & $34$ & $(\mu|\sigma,\sigma;\,1)^\dagger$ & 1 \\
$\mathbf{27}_{3C}$ & $0$ & $-3$ & $3$ & $\pm2$ & $0$ & $0$ & $70$ & $(\mu|1,\psi;\,1)^\dagger$ & 2 \\
$\mathbf{27}_{3D}$ & $0$ & $-3$ & $-3$ & $0$ & $\pm2$ & $0$ & $70$ & $(\mu'|\sigma,\sigma;\,\nu)^\dagger$ & 1 \\
$\mathbf{27}_{3E}$ & $0$ & $-3$ & $-3$ & $\pm2$ & $0$ & $0$ & $70$ & $(\mu'|1,\psi;\,\nu)^\dagger$ & 2 \\
$\mathbf{27}_{3F^*}$ & $0$ & $-3$ & $-3$ & $0$ & $\pm2$ & $0$ & $34$ & $(\mu'|\sigma,\sigma;\,\nu)^\dagger$ & 1 \\
\bottomrule
\end{tabular}\hfill
\begin{tabular}[t]{@{}l@{\hspace{5pt}}cc@{\hspace{5pt}}cccc@{\hspace{5pt}}c@{\hspace{5pt}}lc@{}}
\toprule
field & $Q_A$ & $Q_B$ & $Q_{G_2}$ & $Q_2$ & $Q_2'$ & $Q_3$ & $Q^R_{72}$ & TDL label & \# \\
\midrule
$\mathbf{27}_{4A}$ & $2$ & $2$ & $2$ & $0$ & $0$ & $w_a$ & $70$ & $(\rho|1,1;\,\kappa)$ & 3 \\
$\mathbf{27}_{4B}$ & $2$ & $2$ & $-4$ & $0$ & $0$ & $w_a$ & $70$ & $(1'|1,1;\,\kappa)$ & 3 \\
\midrule
$\overline{\mathbf{27}}_{U}$ & $3$ & $6$ & $0$ & $0$ & $0$ & $0$ & $38$ & $(1|\psi,\psi;\,1)$ & 1 \\
$\overline{\mathbf{27}}_{2A}$ & $-2$ & $-2$ & $-2$ & $0$ & $0$ & $-w_a$ & $50$ & $(\rho|1,1;\,\bar\kappa)$ & 3 \\
$\overline{\mathbf{27}}_{3A^*}$ & $0$ & $3$ & $3$ & $0$ & $\pm2$ & $0$ & $56$ & $(\mu'|\sigma,\sigma;\,\nu)$ & 1 \\
$\overline{\mathbf{27}}_{3B}$ & $0$ & $3$ & $3$ & $0$ & $\pm2$ & $0$ & $20$ & $(\mu'|\sigma,\sigma;\,\nu)$ & 1 \\
$\overline{\mathbf{27}}_{3C}$ & $0$ & $3$ & $3$ & $\pm2$ & $0$ & $0$ & $20$ & $(\mu'|1,\psi;\,\nu)$ & 2 \\
$\overline{\mathbf{27}}_{4A}$ & $-1$ & $-4$ & $2$ & $0$ & $0$ & $w_a$ & $50$ & $(\rho|1,1;\,\kappa)$ & 3 \\
\midrule
$\mathbf 1_{T_1}$ & $0$ & $0$ & $6$ & $0$ & $0$ & $0$ & $0$ & $(1^\prime|1,1;\,1)$ & $1$ \\
$\mathbf 1'_{T_1}$ & $0$ & $0$ & $-12$ & $0$ & $0$ & $0$ & $0$ & $(1^\prime|1,1;\,1)$ & $1$ \\
$\mathbf 1_{T_2}$ & $0$ & $0$ & $0$ & $\pm4$ & $\pm4$ & $0$ & $0$ & $(1|\psi,\psi;\,1)$ & $2$ \\
$\mathbf 1_{T_3}$ & $0$ & $0$ & $0$ & $0$ & $0$ & $-3w_a$ & $0$ & $(1|1,1;\,1)$ & $3$ \\
\bottomrule
\end{tabular}
\caption{\label{tab:Z6IIGepnerSpectrum}All symmetry labels of the $E_6$ representations and the torus blow-up singlets $\mathbf 1_{T_i}$ at the Fermat point. Notably are the 5 extra $U(1)'s$ and the TDL labels.  The TDL label $(\ell_1|\ell_2,\ell_3;\,a)$ lists the $\mathfrak{su}(2)_4$ and Ising and Rep$(A_4)$ label $a$ of eq.~\eqref{eq:A4labels}. ${}^\dagger$: $\mathcal L^{A_4}_a$ mixes the pairs $(3A,3D)$, $(3B^*,3F^*)$, $(3C,3E)$. A star marks the $U(1)_2'$ partner of the state with otherwise identical charges, whose $Q^R_{72}$ is shifted by $36$, and $w_a\in\{(1,0),(-1,1),(0,-1)\}$ are $SU(3)$ weights.}
\end{table}

The blow-up exactly corresponds to the non-Fermat deformations of the mirror, given by 
\begin{align}
  W=  W_{\text{Fermat}}+a_1  x_1^4 x_4  +a_2 x_2^2 x_3^2 +   a_3 x_5 x_6 x_7 \, .\label{eq:z6II_torus_def}
\end{align}
These deformations correspond precisely to the VEVs in the respective 4D singlets $\mathbf 1_{T_i}$, respectively.

Note that D- and F-flatness forces e.g. the VEV for $\mathbf 1_{T_1}$ and $\mathbf 1'_{T_1}$ be diagonally embedded such that we obtain one overall volume modulus and the Goldstone boson that gets eaten up by the $U(1)$. In a similar way the other VEVs break the respective $U(1)^2$ symmetries each. Note, that the respective VEVs also correspond to several mass terms for other singlets that get lost.  
 
As expected, upon getting VEV's these singlets leave several remnant symmetries: I.e. they do not break the R-symmetry and leave discrete subgroups from their $U(1)$s as they do not have minimal charges, given as 
\begin{align}
\begin{split}
U(1)_{G_2}    &\xrightarrow{\langle \mathbf 1_{T_1} \rangle}  \mathbb{Z}_6 \,, \\
U(1)_2\times U(1)_2'    &\xrightarrow{\langle \mathbf 1_{T_2} \rangle}  \mathbb Z_2\times\mathbb Z_4\ \supset\ \mathbb Z_2
\,,\\
U(1)_3^2    &\xrightarrow{ \langle \mathbf 1_{T_3} \rangle}   \mathbb Z_3\times\mathbb Z_3\ \supset\ \mathbb Z_3
\end{split}
\end{align}
 Here $\mathbb Z_6$, $\mathbb Z_2\times\mathbb Z_4$ and $\mathbb Z_3\times\mathbb Z_3$ are the subgroups of the broken $U(1)$s that the VEVs leave unbroken. Most of their elements coincide with transformations of the surviving gauge group or with the $R$-symmetry so they are not new symmetries.
 Together with the permutation symmetries of the field those combine to the expected discrete symmetry group of the orbifold. 
\begin{align}
 G_{disc}=\mathbb{Z}_{72}^R \times D_4\times\Delta(54)
\end{align} 

The number of singlets when moving from the Fermat to the orbifold point thus changes from 231  to 224. The removal of the 7 singlets is due to the 5 Goldstone modes whereas 2 attain a mass and 3 singlets become the moduli, that parametrize the sizes of the three tori. 
 
\paragraph{Breaking the TDLs }
 We now simply have to check which TDL does not have a trivial TDL label (i.e. coinciding with its quantum dimension). 
  From Table~\ref{tab:Z6IIGepnerSpectrum} we first note that 
the $\mathbf 1_{T_3}$ singlets have all trivial TDL labels, so their VEVs will not break anything, which is expected from the corresponding $SU(3)$ torus having trivial TDLs already to begin with. 
 
The $\mathbf 1_{T_1}$ singlets however, admits a $1'$ label under the $\mathfrak{su}(2)_4$ TDL, which flips sign under $odd$ powers of it and thus breaks it.

\begin{table}[t]
\centering
\renewcommand{\arraystretch}{1.15}
\begin{tabular}{lc|cc|cc}
\hline
 & & \multicolumn{2}{c|}{$\mathbf 1_{T_1} $\ \ $(1'|1,1)$} & \multicolumn{2}{c}{$\mathbf 1_{T_2}$\ \ $(1|\psi,\psi)$}\\
line & $d$ & eigenvalue & VEV & eigenvalue & VEV\\
\hline
$L_4=(-1)^{l_1}$      & $1$       & $+1$       & \checkmark & $+1$       & \checkmark\\
$L_2$                 & $2$       & $+2$       & \checkmark & $+2$       & \checkmark\\
$L_1$                 & $\sqrt3$  & $-\sqrt3$  & $\times$   &  $-\sqrt3$  &  $\times$\\
$L_3=L_1\otimes L_4$  & $\sqrt3$  & $-\sqrt3$  & $\times$   &  $-\sqrt3$  &  $\times$\\
$\psi_2,\ \psi_3$     & $1$       & $+1$       & \checkmark & $+1$       & \checkmark\\
$\sigma_2\sigma_3$    & $2$       & $+2$       & \checkmark & $+2$       & \checkmark\\
$L_2\sigma_2\sigma_3$ & $4$       & $+4$       & \checkmark & $+4$       & \checkmark\\
$L_1\sigma_2\sigma_3$ & $2\sqrt3$ & $-2\sqrt3$ & $\times$   &  $-2\sqrt3$ & $\times$ \\
 $\mathcal L^{A_4}_a$ &  $3$ & $+3$ &  \checkmark & $+3$ &  \checkmark  \\
\hline
\end{tabular}
\caption{Eigenvalues of the torus blow-up modes that have non-trivial TDL labels. A VEV preserves a line, if its Eigenvalue coincides with the quantum dimension $d$. }
\label{tab:toruslines}
\end{table}
So we find, that both $L_1, L_3$ and either product with them and other lines are broken by  the $\mathbf 1_{T_1}$ VEV. The $\mathbf 1_{T_2}$ VEV breaks them as well: the phases that dress an odd line act on $x_2$ and $x_3$ with an odd total power of $i$, which gives $x_2^2x_3^2$ an extra sign. Thus, only lines with integer quantum dimensions are left. These are $\sigma_2\sigma_3$, the $\mathrm{Rep}(A_4)$ line discussed below, and the even Verlinde lines, discussed above that 
have the fusion of the Rep$(S_3)$, all of which are group-theoretical.
The eigenvalues of $L_2$, namely $(2,0,-1)$, are exactly the values of the character of the two-dimensional irrep of $S_3$ on the identity, on the transpositions and on the 3-cycles. So the label of a state tells to which conjugacy class of $S_3$ it belongs: $1,1'$ to the identity, $\mu,\mu'$ to the transpositions, and $\rho$ to the 3-cycles. On the orbifold side these are the states at the origin of the $G_2$ torus, the states of the odd twisted sectors $\theta,\theta^3,\theta^5$, and the $\theta^2,\theta^4$ states at the two fixed points that are exchanged by $\theta$. This is exactly the Rep$(S_3)$ selection rule of the heterotic orbifold \cite{KaidiTachikawaZhang2024,KNO}.
The $\psi$ label is $S_3$ neutral and belongs to the two Ising CFT factors. 

 Importantly, here Rep$(A_4)$ lines of the $(x_1,x_4)$ block also survive: all torus blow-up singlets $\mathbf 1_{T_i}$ have $Q_{G_2}\equiv0$ mod 6 and carry the trivial label $1$, i.e.\ eigenvalue $3=d$ (Table~\ref{tab:Z6IIGepnerSpectrum}). The copies on $(x_1,x_j)$, $j=5,6,7$, are broken by $\langle \mathbf 1_{T_3}\rangle$, since $x_5x_6x_7$ has eigenvalue $0\neq3$ in those blocks. So exactly one Rep$(S_3)\times$Rep$(A_4)$ survives, the one of the $(x_1,x_4)$ block. Summing up the states with $Q_{G_2}\equiv3$ mod 6, we find $4$ $\mathbf{27}$s with label $1$ and $4$ with label $\nu$, $0$ and $4$ $\overline{\mathbf{27}}$s, and $12$ and $40$ singlets. Note also that at the Fermat point the states with labels $1$ and $\nu$ are not $U(1)_{G_2}$ eigenstates, since they combine $Q_{G_2}=+3$ and $-3$. After $\langle \mathbf 1_{T_1}\rangle$ breaks $U(1)_{G_2}\to\mathbb Z_6$, the charges $\pm3$ agree mod 6, and only the Rep$(A_4)$ line distinguishes the labels $1$ and $\nu$. This matches the orbifold, where Rep$(A_4)$ separates the $\theta^3$ states at the origin of the $G_2$ torus from those at the other three fixed points, with exactly these multiplicities.

Summarizing, the non-invertible selection rules of the orbifold are reproduced, state by state, by lines of the Gepner point that survive the deformation to the toroidal orbifold. In particular we saw, that the 4d $\mathrm{Rep}(S_3)$ and $\mathrm{Rep}(A_4)$ symmetries survive in that phase and thus, that those are enforced through the surviving defect lines of the worldsheet theory giving a genuine 2D description of the analysis of \cite{KaidiTachikawaZhang2024,KNO}. In addition $\sigma_2\sigma_3$ survives, which has no counterpart in~\eqref{eq:CNI_orbifold}. In contrast to the quintic, however, we have not found a coupling that only these lines forbid: all zeros of $\mathrm{Rep}(S_3)$ that we checked also follow from the $U(1)$s of the Gepner point together with special geometry.

However we also saw again, that moving to finite size, has broken the lines that are not group-theoretical, such as $L_1$ with $d=\sqrt3$. What survives is still non-invertible but only group-theoretical. Of course it may well be that there are additional TDLs that we have not considered in our construction that could enforce more 4d selection rules. 

We may also analyze the structure of the respective worldsheet deformations that capture the blow-up of the respective orbifold fixed points and match that to the singlet VEVs of the respective 4d theory. 

Similar as in the quintic we note, that all such singlets, the modes $B_X$ in Table~\ref{tab:z6II_full_spectrum}, typically have TDL labels and thus break the respective non-invertible line. An invertible remnant is left if the Higgs field have labels $\rho$ and $\nu$ of $Rep(S_3)$ and $Rep(A_4)$ which leaves the  $\mathbb{Z}_2$ and $\mathbb{Z}_3$ subgroups invariant, respectively. However for 
labels
$\mu,\mu'$ and $\kappa,\bar \kappa$ the full  symmetry is broken. Which is indeed the case for a full blow-up.  
\section{Half-Space Gauging of Mirror Symmetry}
\label{sec:selfdual}
A key lesson from the constructions before, is that 
the non-invertible lines of the Gepner point may only persist at special singular subloci in the K\"ahler moduli space, but at a generic smooth phase are fully lost. 

However finally we want to introduce a method to construct a class of theories that do admit non-trivial TDLs in the smooth phase, but only for very specific choices of the complex structure.  It is, however, a different kind of line as the Verlinde lines discussed earlier as it does not forbid new couplings, 
but it \emph{relates} couplings that no ordinary symmetry can relate.
For that we return to the quintic for simplicity.

\subsection{Self-Duality defects at the Gepner point}
The initial construction of the duality defects goes back to the Kramers--Wannier duality of the Ising model. The idea here is, that a 2D theory $\mathcal T$ is isomorphic to its own orbifold by a finite
abelian group $G$. Then we can gauge $G$ on one half  of the worldsheet and join the two theories along an interface $D$. At the self-dual point, the theories on both sides become identical and we can  identify them, which turns the interface into a duality defect. The duality defect is non-invertible as we sum over all elements of the symmetry $G$ we gauged by in the fusion with rules given by Tambara and Yamagami~\cite{TambaraYamagami1998,ThorngrenWang2021,Chang2018}  as 
\begin{equation}
    D\times\overline D=\sum_{a\in G}\eta_a,\qquad \langle D\rangle=\sqrt{|G|},
\end{equation}
where the $\eta_a$ are the invertible lines generating $G$. A classical example is the Ising CFT, with $G$ being the spin flip, generated by $\eta$. Then $D^2=1+\eta$ and $\langle D\rangle = \sqrt{2}$ and thus non-invertible.

\newcommand{\wallsquare}{%
  \fill[blue!10]   (-1.6,-1.6) rectangle (0,1.6);
  \fill[orange!15] (0,-1.6)   rectangle (1.6,1.6);
  \draw[thick] (-1.6,-1.6) rectangle (1.6,1.6);
  \draw[very thick,red!70!black,
    postaction={decorate,decoration={markings,mark=at position .5 with {\arrow{>}}}}]
    (0,-1.6)--(0,1.6);
  \node[red!70!black,above] at (0,1.6) {$D$};
  \node at (-.8,-1.95) {$\mathcal T/G$};
  \node at (.8,-1.95)  {$\mathcal T$};
}

\begin{figure}[t]
\centering
\begin{subfigure}[b]{0.32\textwidth}
\centering
\begin{tikzpicture}[>=Stealth, thick, scale=1.5]
  \wallsquare
  \foreach \y in {-1,-.33,.33,1} \draw[blue!50,thin] (-1.6,\y)--(0,\y);
  \foreach \x in {-1.2,-.8,-.4} \draw[blue!50,thin] (\x,-1.6)--(\x,1.6);
  \draw[->,green!50!black] (-.3,-1.2) to[bend right=30] node[below,font=\scriptsize]{$\varphi$} (.4,-1.2);
\end{tikzpicture}
\end{subfigure}
\hfill
\begin{subfigure}[b]{0.32\textwidth}
\centering
\begin{tikzpicture}[>=Stealth, thick, scale=1.5]
  \wallsquare
  \fill (-1.1,.6) circle (2pt) node[above,font=\small]{$\Phi$};
  \draw[->,dashed] (-1,.6)--(-.1,.6);
  \fill (1.0,.6) circle (2pt) node[above,font=\scriptsize]{$\sqrt{|G|}\sigma(\Phi)$};
  \fill (-1.1,-.6) circle (2pt) node[above,font=\small]{$\Phi_q$};
  \draw[->,dashed] (-1,-.6)--(-.1,-.6);
  \node[red!70!black] at (.6,-.6) {$0$};
\end{tikzpicture}
\end{subfigure}
\hfill
\begin{subfigure}[b]{0.32\textwidth}
\centering
\begin{tikzpicture}[>=Stealth, thick, scale=1.5]
  \wallsquare
  \fill[green!50!black] (-1.1,.7) circle (2.2pt)
       node[above,font=\scriptsize]{$\mathcal O_+{=}\mathcal O_\psi{+}\mathcal O_t$};
  \draw[->,dashed,green!50!black] (-1,.7)--(-.1,.7);
  \fill[green!50!black] (1.0,.7) circle (2.2pt) node[above,font=\scriptsize]{$\mathcal O_+$};
  \node[green!50!black,font=\scriptsize] at (.8,.25) {invariant};
  \fill[red!70!black] (-1.1,-.6) circle (2.2pt)
       node[above,font=\scriptsize]{$\mathcal O_{t/\psi}$};
  \draw[->,dashed,red!70!black] (-1,-.6)--(-.1,-.6);
  \fill[red!70!black] (1.0,-.6) circle (2.2pt) node[above,font=\scriptsize]{$\mathcal O_{\psi/t}$};
\end{tikzpicture}
\end{subfigure}
\caption{\label{fig:halfgauge}The duality defect $D$: construction (a), action on operators (b), and the invariant marginal combination $\mathcal O_+$ that stays on the self-mirror curve (c).}
\end{figure}
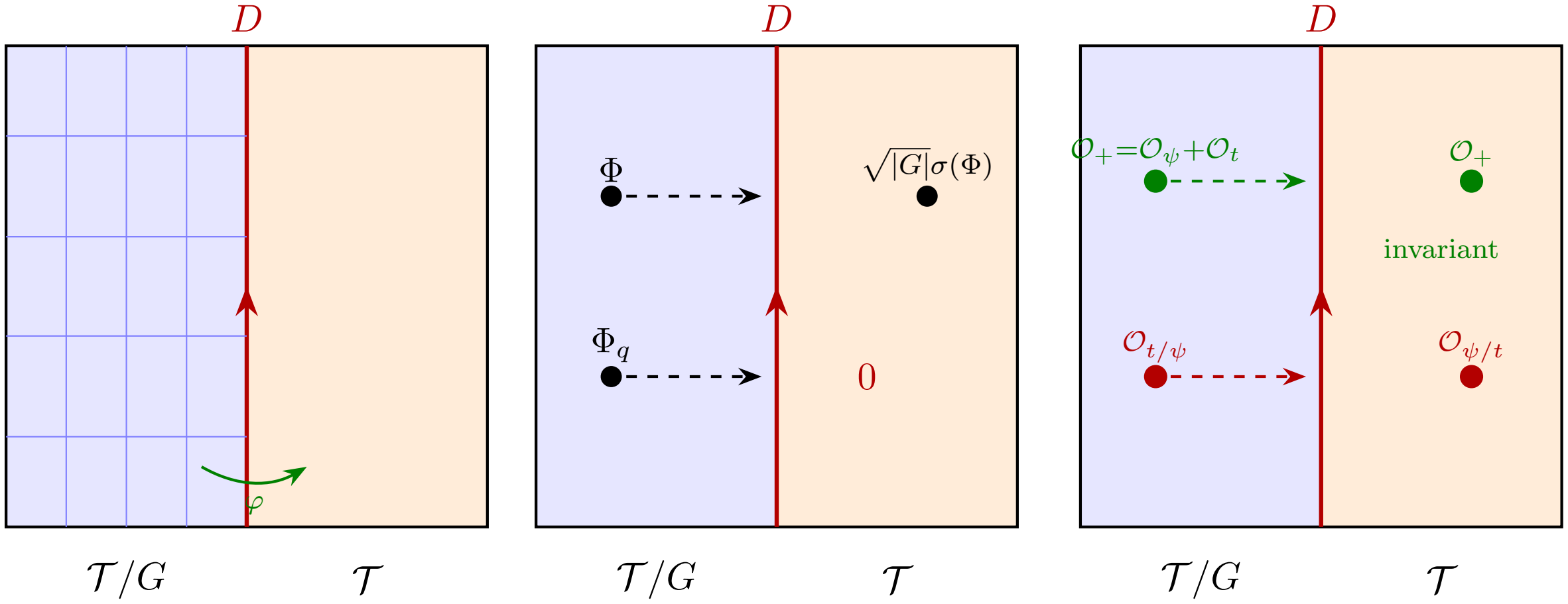

Throughout the whole paper we made plenty of use of a unique isomorphism of a CFT: Mirror symmetry, concretely implemented in the Fermat LGO cases via the Greene-Plesser map!
 
In cases, where we have an explicit Gepner point description, such as in the quintic or the orbifold models in Section~\ref{sec:orbifolds}, we can write down $H_{GP}$ very explicitly. I.e. for the quintic it is $H_{GP}=\mathbb Z_5^3$ and it gives back the same
CFT when including the flip in the left moving $U(1)$ charge of the world sheet. We implement the left moving flip by $\omega$ acting on the currents
\begin{align}
    \omega: (J, G_\pm) \rightarrow  (- J, G_\mp) \, ,
\end{align} 
The half-space gauging therefore defines a line $D$ of the quintic with
\begin{equation}
    D\times\overline D=\sum_{h\in H_{GP}}\eta_h, 
\end{equation}
from which we can obtain the quantum dimension as 
\begin{align}
    \langle D\times\overline D \rangle = \langle D\rangle ^2 = \sum_h \langle h\rangle =5^3=125
\end{align}
as there are 125 invertible lines that implement the phase rotations of $H_{GP}=\mathbb Z_5^3$. Consequently, $|H_{GP}|=125$ is not a perfect square, and thus 
\begin{align}
    \langle D \rangle = \sqrt{125}
\end{align}
$D$ must be intrinsically non-invertible.  

So lets discuss the action of $D$ on operators on the worldsheet and 4D selection rules: 
Being a half-space gauging, $D$ annihilates each operator that is non-trivially charged under $H_{GP}$. So there is only a non-trivial action in cases that states are $H_{GP}$ neutral. This affects only few states in the quintic but for them the following two things can happen:
\begin{enumerate}
    \item D acts on $H_{GP}$ invariant operators as $\sqrt{125} \sigma $ with $\sigma$ being the permutation under the mirror map, thus exchanging certain invariant states. Thus, when computing non-vanishing correlators involving those states, $D$ will map those correlators into each other and thus relating the respective 4D couplings. 
    \item D survives a deformation if it commutes with the deforming operator. This means, that we can switch on certain $D$ invariant combinations of deformation operators that keep $D$ invariant. 
\end{enumerate} 
Thus $D$ relates couplings to each other and second, we can keep $D$ unbroken upon switching on only very specific invariant combinations of deformations. 

When checking the list of such invariant states we find that, at the Fermat point, they are  exactly the states whose $U(1)^4$ charges vanish mod 5. 
Due to its action on $q_-$ and the twisted sector, $D$ flips also states with different $R$-symmetry charges. 
In the quintic this flips is
\begin{align}
    R \rightarrow 6-R \text{ mod } 30 \, 
\end{align}
The respective invariant states and their images under $D$ are summarized in Table~\ref{tab:invarstates}.

Note that indeed  $D$ exchanges the $\mathbf{27}$ on $P$ ($\mathbf{27}_P=\mathbf{27}_{101}$), the complex structure modulus of the one-parameter family below, with $\overline{\mathbf{27}}_T$, the K\"ahler modulus of the quintic. On the mirror the roles are reversed: $P$ is the unique non-Fermat deformation of the mirror quintic and describes the volume of the quintic.

Note also, that we have identified the singlets states, as those that implement that large volume deformation on the one hand, but their $D$ image implement a Fermat type of complex structure deformation on the other!  
 
\begin{table}[h]\centering\renewcommand{\arraystretch}{1.3}
\begin{tabular}{@{}lccc@{}}\toprule
field & $E_6$ & $U(1)^4$ & $Q^R_{30}$\\\midrule
$\mathbf{27}_{101}$ & $\mathbf{27}$ & $(0,0,0,0)$ & 28\\
$\mathbf 1_{301}$ & $\mathbf 1$ & $(5,5,5,5)$ & 0\\
$\mathbf 1_{302}$ & $\mathbf 1$ & $(-5,0,0,0)$ & 0\\
$\mathbf 1_{303}$ & $\mathbf 1$ & $(0,-5,0,0)$ & 0\\
$\mathbf 1_{304}$ & $\mathbf 1$ & $(0,0,-5,0)$ & 0\\
$\mathbf 1_{305}$ & $\mathbf 1$ & $(0,0,0,-5)$ & 0\\\bottomrule
\end{tabular}
\quad\raisebox{-1.2em}{$\overset{D}{\longleftrightarrow}$}\quad
\begin{tabular}{@{}lccc@{}}\toprule
field & $E_6$ & $U(1)^4$ & $Q^R_{30}$\\\midrule
$\overline{\mathbf{27}}$ & $\overline{\mathbf{27}}$ & $(0,0,0,0)$ & 8\\
$\mathbf 1_{306}$ & $\mathbf 1$ & $(-5,-5,-5,-5)$ & 6\\
$\mathbf 1_{307}$ & $\mathbf 1$ & $(5,0,0,0)$ & 6\\
$\mathbf 1_{308}$ & $\mathbf 1$ & $(0,5,0,0)$ & 6\\
$\mathbf 1_{309}$ & $\mathbf 1$ & $(0,0,5,0)$ & 6\\
$\mathbf 1_{310}$ & $\mathbf 1$ & $(0,0,0,5)$ & 6\\\bottomrule
\end{tabular}
\caption{\label{tab:invarstates}$\mathbb Z_5^3$-invariant chiral multiplets of the quintic at the Gepner point. $D$ maps each row of the left table
to the same row of the right table, acting as $U(1)^4\to-U(1)^4$, $R\to6-R$. The sum of singlets on left and right correspond to the CS and K\"ahler deformations. }
\end{table} 
Thus, from the direction of the singlets we already see, which deformation may indeed keep the line $D$ invariant: 
It is the complex structure deformation that corresponds to the exact non-Fermat deformation $P=x_1\cdots x_5$, which moves us along the familiar one-parameter family
\begin{equation}
    X_\psi=\Big\{\sum_{i}x_i^5-5\psi\,x_1x_2x_3x_4x_5=0\Big\},
\end{equation}
and the K\"ahler parameter $t$ which is implemented by the same type of deformation in the mirror.

So consider the two-parameter slice on which only these two $H_{GP}$-invariant deformations, $\psi$ and $t$, are switched on.

\begin{figure}[ht]
\centering
\includegraphics[scale=0.8]{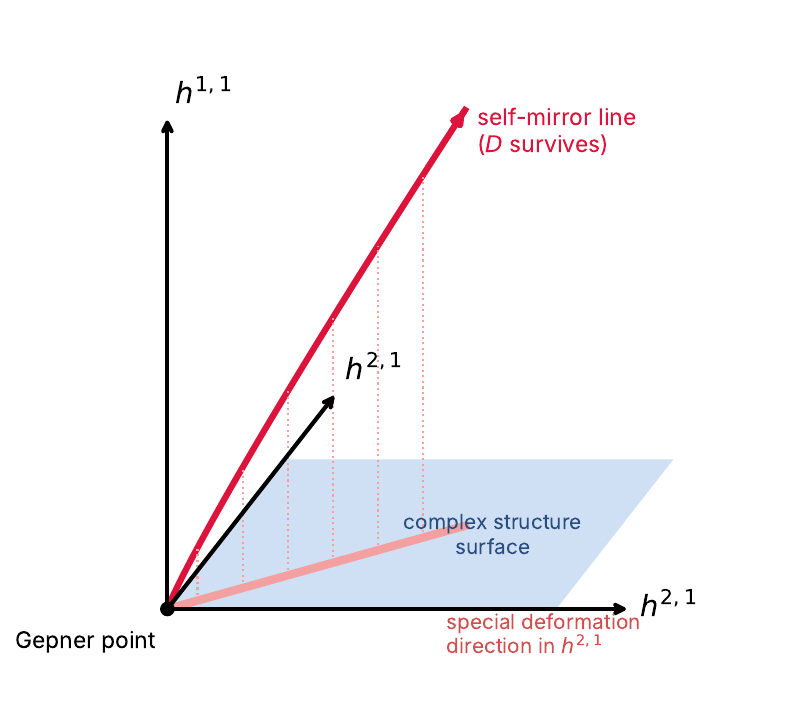}
\caption{The self-mirror curve $t=t(\psi)$ in the $(\psi,t)$ slice, along which the self-duality defect $D$ is preserved.}
\label{fig:selfmirror}
\end{figure}

On this slice $H_{GP}$ remains a symmetry everywhere; in four dimensions it is a discrete gauge symmetry, a
remnant of the Higgsed $U(1)^4$. Gauging it gives the mirror quintic at the same values $(\psi,t)$, which by mirror symmetry is the quintic at the
\emph{exchanged} values $(\psi(t),t(\psi))$, with $t(\psi)$  the mirror map. So everywhere on the slice $D$ becomes an
interface between two different theories, and it is a line of a single theory precisely where the two agree, i.e.\ on the self-mirror curve as illustrated in Figure~\ref{fig:selfmirror}.

The point is that this line can be continued to generic values of the volume $t$ as long as we change the complex structure appropriately, see 
Figure~\ref{fig:selfmirror}. Starting at the Gepner point, it passes around the conifold point
$\psi=1$, where the CFT is singular, continues through smooth quintics at finite volume and approaches the
corner where large complex structure meets large volume. So $D$ is a genuinely non-invertible symmetry of heterotic strings on a smooth,
geometric Calabi--Yau at finite volume. Away from the Gepner point this relies on mirror symmetry along the curve. Like all worldsheet lines, $D$ is a symmetry at string tree level, and the relations it imposes on superpotential couplings are protected by non-renormalisation up to spacetime non-perturbative effects.

\subsection{Relating couplings via duality defect}
Finally we consider the action of $D$ on 4D couplings. We already discussed that $D$ flips $\mathbf{27}_P$ and $\overline{\mathbf{27}}_T$. 
However, it also yields a new type of 4D selection rule: 

\begin{itemize}
\item \emph{Couplings with non-zero $H_{GP}$ charge vanish.} This is nothing but the $\mathbb Z_5^3$ selection rule, so it has a classical
explanation. $D$ does not forbid anything new beyond the usual selection rules.
\item \emph{Couplings of $H_{GP}$ invariant fields are related to their mirror images.}  
\end{itemize}
The latter part indeed involves the Yukawa couplings of the respective $H$ invariant states and higher:
I.e. the coupling of the 4D superpotential 
\begin{align}
    \kappa_{PPP}(\psi)  \mathbf{27}_P^3  \leftrightarrow \kappa_{TTT}(t)  \overline{\mathbf{27}}_T^3 
\end{align}
Note that the coupling is a classical
B-model coupling $\kappa_{PPP}(\psi)$, computed from the periods of $X_\psi$ and free of any $\alpha'$ corrections. The second is the
A-model Yukawa coupling 
whose large-volume value is the triple intersection number 5 and which is corrected at finite volume by worldsheet instantons. Mirror symmetry
alone relates the B-model coupling of one theory to the A-model coupling of its mirror~\cite{Candelas1991}. What $D$ adds is that on the
self-mirror curve both are couplings of the same four-dimensional vacuum, and they are equal once both fields are normalised in the same way, i.e.\ up to the Jacobian of the mirror map,
\begin{equation}
    \kappa_{PPP}(\psi)=\kappa_{TTT}\bigl(t(\psi)\bigr).
\end{equation}
It is therefore tempting to suggest that along the self-mirror curve, the triple intersection
number, dressed by its instanton corrections, is protected by a non-invertible symmetry. The relation itself also follows from mirror symmetry on the curve. The defect turns it into a symmetry statement about a single 4D vacuum, on which $D$ acts together with $E_6$ charge conjugation.

Note that the above self-mirror deformation subspace is bounded by $n_D\le\min(h^{1,1},h^{2,1})$, which is just one for the quintic. Here $n_D$ is the number of pairs of $H_{GP}$-invariant $\mathbf{27}$ and $\overline{\mathbf{27}}$ fields. However, this bound is not always saturated, as we find pairs of states that carry  $H_{GP}$ charge and are  thus annihilated by $D$. So clearly, for rigid cases like the $1^9$ model the duality defect exists only at the Gepner point and gives no relations, but in many other cases with larger $h^{1,1}$ and $h^{2,1}$ deformations we may find such a self-mirror locus. Note that we are required to check that the respective singlets states also must exist as $H_{GP}$ neutral states. 

E.g. for the $\mathbb Z_6$-II example, we have $\min(35,11)=11$ but only three of those pairs are not annihilated by the defect line $D$. Hence there is only a three-dimensional self-mirror locus inside the six-dimensional slice of $H_{GP}$-invariant moduli along which the duality defect line $D$ is preserved. In Appendix~\ref{app:toroidal} we have also added a list of Gepner models with toroidal orbifold phase, and list the dimension of the duality defect preserving subspace using \texttt{LGOR}.

\section{Conclusions and Outlook}  
\label{sec:conclusions}

The goal of this paper is to explicitly connect the non-invertible TDLs of $(2,2)$ 2D worldsheet theories of the heterotic string to 4D target-space selection rules. We have shown explicitly that such selection rules can force certain couplings to vanish while relating the coefficients of others. Note that, as proposed in~\cite{Heckman}, such symmetries hold only at tree level in string perturbation theory; 4D $\mathcal N=1$ heterotic constructions therefore provide an ideal testing ground, since the non-renormalization theorem~\cite{DineSeiberg1986} protects tree-level superpotential zeros against all perturbative string loop corrections.

Focusing on a handful of explicit examples, we always start at the Gepner point, deep in the non-geometric regime of the moduli space, where numerous Verlinde and matrix-factorization lines exist and their action on the primaries can be explicitly constructed.

This method allows us to extract TDL labels for 4D massless fields, which determine the respective selection rules, as well as their breakdown when the respective states acquire a VEV. We show a perfect match between 2D worldsheet deformations, given as non-Fermat deformations of the Landau--Ginzburg superpotential, and the respective 4D theory. To follow K\"ahler deformations out of the Landau--Ginzburg phase and test whether any TDLs survive in geometric regimes, we exploit mirror symmetry. We show first that all TDLs are preserved as expected and map them to superpotential deformations of the mirror and work out flows to singular and smooth large-volume phases.

Based on this analysis, we also find singular phases where some of the TDLs are preserved, while the generic large-volume deformation usually breaks them all. We discuss some of the singular phases in great detail, as they have a description in terms of toroidal orbifold compactifications such as $T^6/\mathbb Z_6$-II. In those cases, we match the non-invertible selection rules of the LGO and orbifold descriptions and show that indeed some of the non-invertible lines survive and are group-theoretical.

Finally, we construct a new type of defect line that can also persist at finite volume: the defect line construction goes back to Kramers and Wannier and uses the fact that mirror symmetry is an isomorphism of the worldsheet SCFT. This isomorphism can then be used to perform a half-space gauging at the self-mirror point, which turns an interface into a duality defect line. This construction can be made very explicit due to the fact that we have an exact mirror map at the Fermat point, provided by the Greene--Plesser map. The duality defect line then relates couplings that are mirror dual and is in fact also preserved along special self-dual directions in the K\"ahler and complex-structure moduli space.

This work can be understood as a first step toward classifying non-invertible symmetries of 2D theories and the respective 4D selection rules. While in this work we have focused mainly on Verlinde lines, we have already shown that matrix-factorization lines are required to reproduce the $\mathrm{Rep}(A_4)$ selection rule of heterotic $\mathbb Z_6$-II orbifold theories. It would thus be very interesting to extend our discussion to other types of non-invertible lines and run a similar program for all Gepner models and their potential phases along which at least some of them could be preserved.
This is also motivated by the fact, that our selection rule starts to only become non-trivial for five-point couplings.

Similarly, the $(2,2)$ theories are just a starting point toward the much richer $(0,2)$ models, which in particular may also exhibit new types of non-invertible symmetries that were not present in the $(2,2)$ cases. It would indeed be fascinating to get back to the original motivation of this work, namely the 4D selection rules in $(0,2)$ models, and see if the TDLs there can account for the zeros found in~\cite{AndersonGray2021,Gray2024,Gray2025}.

An important lesson of the quintic is also that on the $(2,2)$ locus selection rules can outlive the line that enforces them. While at large volume none of the Fibonacci lines survives, the genuine Fibonacci zeros of the $\mathbf{27}$ superpotential persist, because the spurion $T$ that breaks the lines cannot enter the holomorphic $\mathbf{27}$ couplings (Section~\ref{sec:largevol}). This protection is lost under $(0,2)$ bundle deformations and spacetime non-perturbative effects, and it would be interesting to investigate how good the quality of the selection rules is in such cases.

Furthermore, we expect our analysis to also be relevant for Type II string theories, which are built on the same internal $(2,2)$ CFTs. There the lines act on the vector multiplets, and the zeros we found constrain the derivatives of the prepotential at the Gepner point. Since the type IIB vector multiplet prepotential receives neither $\alpha'$ nor string loop corrections~\cite{Strominger1990,Candelas1991}, these constraints are exact rather than tree-level statements. Non-invertible symmetries of the topological B-model, which computes these couplings, were also recently studied in~\cite{CaldararuPantevSharpeSungYu2025}. The lines also act on D-branes~\cite{BrunnerRoggenkamp2007}, and hence on the lattice of D-brane charges and on the BPS spectrum, where they relate the central charges of BPS states. For K3 sigma models this action has been used to constrain and classify topological defects~\cite{AngiusGiaccariVolpato2024,AngiusGiaccari2025}, including Fibonacci and $\mathrm{Rep}(S_3)$ defects of K3 Gepner models~\cite{AngiusGiaccariHarrisonVolpato2025a,AngiusGiaccariHarrisonVolpato2025b}, and in~\cite{AngiusVolpato2026} the existence of such defects was related to Hodge loci and complex multiplication of Calabi--Yau sigma models. 

 \paragraph{Acknowledgements}
The authors thank the organizers of String Phenomenology 2025 at Northeastern University where this work was initiated. 
P.O. thanks Donald Marolf for useful comments. \textbf{AI Usage:} The authors acknowledge the usage of Anthropic Claude Opus 5.5 and 5.6 mostly through  ``Claude Code", for coding the python version of \texttt{LGOR}, and drafting and editing the text. The authors reviewed all code, outputs and text, and take full responsibility for the content.
The authors used Google Gemini 4 Neon as independent confirmations of our computations. 

\newpage
\appendix 

\section{Independent cross-checks of the five-point couplings}
\label{app:altcomp}

In this appendix we verify the $1{,}345$ genuine Fibonacci-forbidden five-point zeros of Section~\ref{subsec:quintic_5pt} together with the Fibonacci-allowed control coupling without invoking the topological defect lines. Additionally, since the Fermat quintic and its Greene--Plesser mirror are isomorphic as CFTs yet realize the same $101$ deformations in completely different sectors, we perform two complementary cross-checks: first directly on the quintic using flat-coordinate Landau--Ginzburg residues, oscillatory periods, and supersymmetric $S^2$ localization (Appendix~\ref{app:altcomp_quintic}), and then on the mirror via genus-zero Fan--Jarvis--Ruan--Witten (FJRW) invariants (Appendix~\ref{app:altcomp_mirror}).

\subsection{Quintic couplings: flat-coordinate residues and \texorpdfstring{$S^2$}{S2} localization}
\label{app:altcomp_quintic}

We begin on the quintic side, checking the zero~\eqref{eq:worked_lasso} directly in the untwisted Landau--Ginzburg description. At genus zero, because the Fermat superpotential $W=\sum_i x_i^5$ is a sum of decoupled $A_4$ minimal models, the topological correlators factorize factor by factor across the five minimal models of Table~\ref{tab:worked_example_fields}~\cite{Gepner1987,Vafa1991}:
\begin{equation}
    V_{abcde}\ \propto\
    \underbrace{\big\langle 1\!\cdot\!1\!\cdot\!x_1^3\!\cdot\!1\!\cdot\!1\big\rangle}_{\text{factor }1\ (\neq 0)}
    \times
    \underbrace{\big\langle 1\!\cdot\!x_2^2\!\cdot\!x_2\!\cdot\!1\!\cdot\!1\big\rangle}_{\text{factor }2\ (\neq 0)}
    \times
    \underbrace{\big\langle x_3\!\cdot\!1\!\cdot\!1\!\cdot\!1\!\cdot\!x_3^2\big\rangle}_{\text{factor }3\ (\neq 0)}
    \times
    \underbrace{\big\langle x_4\!\cdot\!1\!\cdot\!1\!\cdot\!x_4^2\!\cdot\!1\big\rangle}_{\text{factor }4\ (\neq 0)}
    \times
    \underbrace{\big\langle x_5^3\!\cdot\!x_5^3\!\cdot\!x_5\!\cdot\!x_5^3\!\cdot\!x_5^3\big\rangle}_{\text{factor }5}.
    \label{eq:worked_TS_factor}
\end{equation}
Factors $1$ to $4$ have exponent sum $3$ and contribute non-zero three-point constants, so the coupling is proportional to a single number of the $k=3$ minimal model, $\langle x\,x^3x^3x^3x^3\rangle_{x^5}$, coming from factor $5$. All $1{,}345$ genuine zeros reduce to this same number.

To evaluate it we use that the 4D coupling is a sphere correlator of chiral primaries, so it can be computed in the topologically twisted Landau--Ginzburg model. There the path integral localizes onto the critical points of $W$, and the three-point functions on the sphere become a finite-dimensional Grothendieck residue (equivalently, a sum over critical points $\sum_{W'(x_*)=0}\phi_i\phi_j\phi_k/W''(x_*)$)~\cite{Vafa1991},
\begin{equation}
    \langle\phi_i\phi_j\phi_k\rangle\ \propto\ \operatorname{Res}_x\frac{\phi_i\phi_j\phi_k}{W'(x)} .
    \label{eq:LG_residue}
\end{equation}
Higher-point functions do not localize this simply. The additional operators enter as integrated insertions, and where two of them collide they produce contact terms. The standard way to include these is to deform the superpotential, $W\to W+\sum_a t_a\phi_a$, and to differentiate the three-point functions of the deformed theory with respect to the couplings $t_a$. This is correct only in flat (Saito) coordinates, in which the topological metric $\eta_{ij}=\langle 1\,\phi_i\phi_j\rangle$ does not depend on $t$ and the deformed chiral-ring basis is given by $\phi_j=\partial_{t_j}W$~\cite{Saito1983,DVV1991,BlokVarchenko1992}. In such coordinates both the deformed superpotential and the basis of chiral primaries receive corrections of higher order in $t$, and these corrections are the contact terms. A five-point function is then the second derivative of a three-point function along the flat coordinate $s$ dual to $x^3$, so we deform $x^5$ in this direction. Imposing $\partial_s\eta_{ij}(s)=0$ fixes the deformed superpotential and the basis of chiral primaries in flat coordinates to be~\cite{DVV1991}
\begin{equation}
    W_s(x)=x^5+s\,x^3+\frac{s^2}{5}\,x,\qquad\phi_1=x,\qquad\phi_2=x^2+\frac s5,\qquad\phi_3=x^3+\frac{2s}{5}\,x ,
    \label{eq:A4_flat_basis}
\end{equation}
and the deformed three-point functions $\kappa_{ijk}(s)\equiv\langle\phi_i\phi_j\phi_k\rangle_s$ are given by the residue
\begin{equation}
    \kappa_{ijk}(s)=5\operatorname{Res}_x\frac{\phi_i\phi_j\phi_k}{W_s'(x)} ,
    \label{eq:kappa_def}
\end{equation}
normalized so that $\kappa_{003}(0)=1$. Since $W_s'(x)=5x^4+3sx^2+\frac{s^2}{5}$ has leading term $5x^4$, writing $\phi_i\phi_j\phi_k=Q(x)W_s'(x)+R(x)$ with $\deg R\le 3$ drops the polynomial quotient $Q(x)$ from the residue and leaves $\frac{R(x)}{W_s'(x)}=\frac{r_3}{5x}+\mathcal O(x^{-2})$ at large $x$; hence $\kappa_{ijk}(s)$ is simply the coefficient $r_3$ of $x^3$ in the remainder $R(x)$. Each derivative $\partial_s$ brings down an integrated insertion of $x^3$, so the five-point function is $\langle\phi_i\phi_j\phi_k\,x^3x^3\rangle=\partial_s^2\kappa_{ijk}|_{s=0}$. The terms of order $s$ and $s^2$ in~\eqref{eq:A4_flat_basis} are the contact terms. Dividing by $W_s'(x)$ gives
\begin{equation}
    \phi_1\phi_3^2=\Big(\frac{x^3}{5}+\frac{sx}{25}\Big)W_s'(x)-\frac{s^3}{125}\,x
    \quad\Longrightarrow\quad\kappa_{133}(s)\equiv0 ,
    \label{eq:worked_zero_div}
\end{equation}
so $\langle x\,x^3x^3x^3x^3\rangle=\partial_s^2\kappa_{133}|_{s=0}=0$. For the comparison coupling, on the other hand,
\begin{equation}
\begin{aligned}
    \phi_2^2\phi_3
    &= \Big(\frac{x^3}{5}+\frac{sx}{25}\Big)W_s'(x)+\frac{s^2}{25}\,x^3+\frac{s^3}{125}\,x \\
    &\Longrightarrow\quad \kappa_{223}(s)=\frac{s^2}{25}
    \quad\Longrightarrow\quad \big\langle x^2x^2x^3x^3x^3\big\rangle=\partial_s^2\kappa_{223}\Big|_{s=0}=\frac{2}{25} .
\end{aligned}
\label{eq:worked_control_eval}
\end{equation}

In this language the zero is a cancellation. Without the contact terms, i.e.\ with $W=x^5+sx^3$ and the bare monomials, both correlators would equal $\frac{18}{25}$. The contact terms contribute $-\frac{18}{25}$ to the forbidden one and $-\frac{16}{25}$ to the allowed one.

The line explains why the cancellation is exact. As previewed in Section~\ref{subsec:higgsing}, the flat family~\eqref{eq:A4_flat_basis} is the degree-$5$ Dickson (Chebyshev) polynomial $W_s=D_5(x,-\tfrac s5)$ with $D_5(y+\tfrac\alpha y,\alpha)=y^5+\tfrac{\alpha^5}{y^5}$, corresponding to the standard integrable $A_4$ perturbation along the highest relevant primary $x^3$~\cite{DVV1991,FendleyIntriligator1992}. In flat coordinates the coupling $t_1$ dual to $x$ vanishes identically along this family (the $\frac{s^2}{5}x$ term in $W_s$ is purely the UV contact-term correction keeping the IR perturbation along $t_3=s$). Because the deformation direction $x^3$ has label $1$, the Fibonacci line survives along the whole family by~\eqref{eq:review_CR_criterion}. The three-point function $\kappa_{133}(s)$ has a single $\tau$ and must therefore vanish for every $s$, which is what~\eqref{eq:worked_zero_div} shows.

The same result follows independently from supersymmetric $S^2$ localization. The two-sphere partition function computes the K\"ahler potential, $Z_{S^2}=e^{-K}$~\cite{BeniniCremonesi2012,Doroud2012,Jockers2014,GomisLee2012,GGK2014}. Differentiating the special-geometry curvature identity $R_{a\bar bc\bar d}=g_{a\bar b}g_{c\bar d}+g_{a\bar d}g_{c\bar b}-e^{2K}C_{ace}g^{e\bar e}\bar C_{\bar e\bar b\bar d}$~\cite{Strominger1990,DixonKaplunovskyLouis1990,CandelasdelaOssa1991} (in the convention $R_{a\bar bc\bar d}=-\partial_a\partial_{\bar b}g_{c\bar d}+g^{e\bar f}\partial_ag_{c\bar f}\partial_{\bar b}g_{e\bar d}$) yields the covariant four-point couplings,
\begin{equation}
    \nabla_fR_{a\bar bc\bar d}=-e^{2K}\,(D_fC_{ace})\,g^{e\bar e}\,\bar C_{\bar e\bar b\bar d} ,
    \label{eq:review_special_geom}
\end{equation}
where $C_{ace}=\mathcal W_{ace}$, $\nabla_f$ is the Levi-Civita covariant derivative, and $D_f=\nabla_f+2K_f$ is the K\"ahler-covariant derivative of~\eqref{eq:review_covariant_W}; iterating this gives the five-point couplings. We evaluated all $1{,}345$ Fibonacci-forbidden five-point couplings in three ways: with the flat-coordinate residues above, with oscillatory Landau--Ginzburg periods~\cite{AleshkinBelavin2017,AleshkinBelavin2018} (which directly determine $e^{-K}$ and the special-geometry couplings around the Gepner point), and via $S^2$ localization using~\eqref{eq:review_special_geom}. All three methods confirm that every one of the $1{,}345$ Fibonacci-forbidden couplings indeed vanishes, whereas as a control check the Fibonacci-allowed comparison coupling $\langle x^2x^2x^3x^3x^3\rangle$ (which carries the same abelian charges) is non-zero and equals $\frac{2}{25}$ in all three computations. Note that the periods and $S^2$ localization evaluate the same function $e^{-K}$, so the residues are the independent check.

\subsection{Mirror couplings: FJRW invariants}
\label{app:altcomp_mirror}

Whereas the methods of Appendix~\ref{app:altcomp_quintic} operate directly on the untwisted complex-structure sector of the quintic, mirror symmetry maps the exact same couplings into the twisted sector of the Greene--Plesser mirror (Section~\ref{sec:mirror}), where the computation is completely different and provides an independent A-model cross-check. Here the $101$ relevant fields are twisted-sector (blow-up) moduli, and at the Gepner point their couplings are the Fan--Jarvis--Ruan--Witten (FJRW) invariants of the mirror Landau--Ginzburg orbifold~\cite{FJR2013,Chiodo2008}. They reproduce all $566$ cubic and $9{,}695$ quartic couplings of the quintic in absolute normalization, including the $3{,}180$ quartic zeros, which are already forced by $U(1)^4$ and special geometry (Section~\ref{subsec:quintic_5pt}).

The same holds for the $1{,}345$ genuine five-point zeros of Section~\ref{subsec:quintic_5pt}. By Thom--Sebastiani, each reduces to a single genus-zero five-point FJRW invariant of one $5$-spin factor, with twists $\Theta=(\tfrac25,\tfrac45,\tfrac45,\tfrac45,\tfrac45)$ dual to $(x,x^3,x^3,x^3,x^3)$. Here the FJRW twist is the phase by which a mirror field's twisted sector acts on the LG field: the sector $g=a+(1,\dots,1)$ dual to $x^a$ multiplies $x_i$ by $e^{2\pi i\Theta_i}$ with $\Theta_i=(a_i+1)/5$, so $x_i^0,x_i,x_i^2,x_i^3$ correspond to $\Theta_i=\tfrac15,\tfrac25,\tfrac35,\tfrac45$. By~\eqref{eq:general_li_formula}, the twisted ground state then has $\mathfrak{su}(2)_3$ spin $l_i=5\Theta_i-1=a_i$, so its Fibonacci label is $f_i=\tau$ exactly when $\Theta_i\in\{\tfrac25,\tfrac35\}$. A five-point invariant with a single $\Theta_i=\tfrac25$ among $\tfrac45$s is therefore precisely a mirror coupling with a single $\tau$ in factor $i$.

For the worked example~\eqref{eq:worked_fivept_term}, the mirror coupling is $\overline{\mathbf{27}}_a\overline{\mathbf{27}}_b\overline{\mathbf{27}}_c\,\mathbf 1^\vee_{d}\,\mathbf 1^\vee_{e}$ of the five mirror fields listed in Table~\ref{tab:mirror_fivept}. The three $\overline{\mathbf{27}}$s sit in the twisted sectors $g=a+(1,\dots,1)$ etc., i.e.\ they are blow-up moduli of the mirror, and the two singlets are twisted-sector singlets. All their abelian charges add up correctly: $U(1)^4$ and $\mathbb Z_5^3$ to zero and $Q^{R\vee}_{30}$, computed from~\eqref{eq:R_mirror_simple}, to $24$. Factor $5$ contains a single $\tau$, with the FJRW twists $\Theta=(\tfrac25,\tfrac45,\tfrac45,\tfrac45,\tfrac45)$ given above. The line bundle $\mathcal L$ then has degree $-3$, so $R^1\pi_*\mathcal L$ is a rank-two bundle on $\overline{\mathcal M}_{0,5}$ and the invariant is the integral of its top Chern class. In terms of the Chern character $\mathrm{ch}_k\equiv\mathrm{ch}_k(R^\bullet\pi_*\mathcal L)=-\mathrm{ch}_k(R^1\pi_*\mathcal L)$ of the derived pushforward, Chiodo's formula~\cite{Chiodo2008} gives
\begin{align}
    \int_{\overline{\mathcal M}_{0,5}}c_2\bigl(R^1\pi_*\mathcal L\bigr)\ &=\ \frac12\int\mathrm{ch}_1^2+\int\mathrm{ch}_2\ =\ -\frac3{50}+\frac3{50}\ =\ 0 , \label{eq:fjrw5_zero}
\end{align}
while the comparison coupling, with $\Theta=(\tfrac35,\tfrac35,\tfrac45,\tfrac45,\tfrac45)$, gives $-\frac1{50}+\frac1{10}=\frac2{25}$, matching the value found on the quintic in Appendix~\ref{app:altcomp_quintic}. Thus the five-point couplings also vanish on the mirror, arising there as a cancellation between the two Chern-character terms on the moduli space of $5$-spin curves. We checked the formula against the WDVV equations for the $4$- and $5$-spin theories.

\begin{table}[t]
\centering\small
\begin{tabular}{@{}llccccc@{}}
\toprule
mirror field & quintic partner & LGO sector & $U(1)^4$ & $\mathbb Z_5^3$ & $Q^{R\vee}_{30}$ & $\mathrm{Fib}^5$\\
\midrule
$\overline{\mathbf{27}}_a$ & $\mathbf{27}_{50}$ & $T(2;1,1,0)$ & $(0,-1,-1,-3)$ & $(1,1,0)$ & $2$ & $(1,1,\tau,\tau,1)$\\
$\overline{\mathbf{27}}_b$ & $\mathbf{27}_{14}$ & $T(2;0,0,2)$ & $(-2,0,0,-3)$ & $(0,0,2)$ & $2$ & $(1,\tau,1,1,1)$\\
$\overline{\mathbf{27}}_c$ & $\mathbf{27}_{23}$ & $T(8;2,2,3)$ & $(2,3,3,2)$ & $(2,2,3)$ & $20$ & $(1,\tau,1,1,\boldsymbol\tau)$\\
$\mathbf 1^\vee_{d}$ & $\mathbf 1_{40}$ & $T(1;2,0,0)$ & $(0,0,-2,2)$ & $(2,0,0)$ & $0$ & $(1,1,1,\tau,1)$\\
$\mathbf 1^\vee_{e}$ & $\mathbf 1_{36}$ & $T(1;0,2,0)$ & $(0,-2,0,2)$ & $(0,2,0)$ & $0$ & $(1,1,\tau,1,1)$\\
\midrule
total & & & $(0,0,0,0)$ & $(0,0,0)$ & $24$ & $\#\tau=(0,2,2,2,\mathbf 1)$\\
\bottomrule
\end{tabular}
\caption{The five mirror fields of the coupling~\eqref{eq:worked_fivept_term} from the \texttt{LGOR} spectrum of the mirror quintic, mapped from Table~\ref{tab:worked_example_fields} with opposite $U(1)^4$ charges, $\mathbb Z_5^3$ quantum-symmetry charges, $Q^{R\vee}_{30}$ from~\eqref{eq:R_mirror_simple}, and identical $\mathrm{Fib}^5$ labels. All abelian charges vanish or sum to $24$, while factor $5$ carries a single $\tau$ (bold), forbidden by $W_5$.}
\label{tab:mirror_fivept}
\end{table}

\section{$\mathrm{Rep}(A_4)$ from matrix factorisation lines}
\label{app:A4line}

In this appendix we construct the non-Verlinde $\mathrm{Rep}(A_4)$ topological defect lines $\mathcal{L}^{A_4}_a$ of Section~\ref{sec:z6II} directly at the Gepner point of the $(4)(2)^2(1)^4$ model. These lines act non-trivially only on the decoupled $c=3$ block $W_1=x_1^6+x_4^3$, and by their quantum dimension $d=3$ on all remaining factors; due to this, the construction can be carried out entirely within this two-variable Landau--Ginzburg theory via B-type matrix factorisations. Then we can lift the full Gepner CFT and identify the lines with the half-period translation defects of the hexagonal $G_2$ torus.

\subsection*{The $(4)(1)$ block and its chiral ring}

Relabelling $x\equiv x_1$ and $y\equiv x_4$, the decoupled $(4)(1)$ block has superpotential
\begin{equation}
  W_1=x^6+y^3\,.
\end{equation}
Its chiral ring is ten-dimensional, spanned by the monomials $x^ay^b$ with $0\le a\le 4$ and $0\le b\le 1$. The block phase symmetry
\begin{equation}
  g:\ (x,y)\mapsto(\zeta x,\zeta^2y)\,,\qquad \zeta=e^{2\pi i/6}\,,\qquad g\,(x^ay^b)=\zeta^{k}\,x^ay^b\,,\quad k=a+2b\,,
\end{equation}
realises the $\mathbb{Z}_6$ subgroup of $U(1)_{G_2}$: on every state of the Gepner model $g=e^{-2\pi iQ_{G_2}/6}$, so that $k\equiv -Q_{G_2}\pmod 6$. Sorted by $Q_{G_2}\bmod 6$, the chiral ring decomposes as
\begin{equation}\label{eq:blockring}
\begin{array}{c|cccccc}
 Q_{G_2}\ \mathrm{mod}\ 6 & 0 & 5 & 4 & 3 & 2 & 1\\ \hline
 \text{states} & 1,\ x^4y & x & x^2,\ y & x^3,\ xy & x^4,\ x^2y & x^3y
\end{array}
\end{equation}
Four charge sectors are two-dimensional. Every Verlinde line and phase symmetry of $(4)(1)$ acts diagonally in the monomial basis and therefore cannot mix degenerate pairs; by contrast, the $\mathrm{Rep}(A_4)$ lines must mix the $Q_{G_2}\equiv 3$ pair $(x^3,xy)$ into non-trivial linear combinations.

\subsection*{Matrix factorisation construction and bulk action}

Setting $X=x^2$ rewrites the block as the Fermat cubic $W_1=X^3+y^3$, which admits the three involutive exchange maps
\begin{equation}
  \sigma_a:\ (X,y)\mapsto(a\,y,\,a^{-1}X)\,,\qquad a\in\{1,\omega,\omega^2\}\,,\quad \omega=e^{2\pi i/3}\,.
\end{equation}
Because $X=x^2$ cannot be inverted for $x$, $\sigma_a$ is not an ordinary symmetry of $W_1$, but its graph defines a B-type topological defect, which means a matrix factorisation of $W_1(x,y)-W_1(x',y')$ separates $(x,y)$ from $(x',y')$~\cite{KapustinLi2003,BrunnerRoggenkamp2007}. Factoring $W_1-W_1'=f_1g_1+f_2g_2$ along the graph of $\sigma_a$,
\begin{equation}
  \begin{aligned}
  f_1&=x^2-a\,y'\,, & g_1&=x^4+a\,x^2y'+a^2y'^2\,,\\
  f_2&=y-a^{-1}x'^2\,, & g_2&=y^2+a^{-1}y\,x'^2+a^{-2}x'^4\,,
  \end{aligned}
\end{equation}
gives the Koszul matrix factorisation $S_a$,
\begin{equation}
  Q_{S_a}=f_1\eta_1+g_1\bar\eta_1+f_2\eta_2+g_2\bar\eta_2\,,\qquad \{\eta_i,\bar\eta_j\}=\delta_{ij}\,,\qquad Q_{S_a}^2=W_1-W_1'\,.
\end{equation}
The invertible phase defects $g^m$ are realised analogously as Koszul factorisations for the ideals $(x-\zeta^mx',\,y-\zeta^{2m}y')$.

A defect $D$ with factorisation $Q$ acts on a bulk chiral primary $\phi$ via the residue formula~\cite{BrunnerRoggenkamp2007}
\begin{equation}
  D(\phi)(x',y')=\mathrm{Res}\left[\frac{\phi(x,y)\,\mathrm{str}\big(\partial_xQ\,\partial_yQ\big)\,dx\,dy}{\partial_xW_1\,\partial_yW_1}\right]\,,
\end{equation}
normalised so that the identity defect acts as $1$. For the phase defects this reproduces $g^m(x^ay^b)=\zeta^{mk}x^ay^b$ up to the Jacobian sign $\det(\partial x'/\partial x)$, which equals $-1$ for both $g^3$ and $S_a$. Adopting the normalisation in which every phase defect acts by its eigenvalue $\zeta^{mk}$, the swap defect acts as
\begin{equation}\label{eq:Shat}
  \widehat{S}_a=
  \begin{cases}
    +2 & \text{on } x\ \text{and } x^3y\,,\\
    +2 & \text{on } 3_+\equiv xy+a^{-1}x^3\,,\\
    -2 & \text{on } 3_-\equiv xy-a^{-1}x^3\,,\\
    \ \ 0 & \text{on all monomials with even powers of } x\,.
  \end{cases}
\end{equation}
In particular $\widehat{S}_a(1)=0$, so $S_a$ does not define a simple line on its own. Instead, forming the bound state
\begin{equation}
  \mathcal{L}^{A_4}_a \;\equiv\; \mathrm{Cone}\Big(g^3\oplus S_a\xrightarrow{\ \phi\ } g^2\oplus g^4\Big)
\end{equation}
with a generic degree-zero tachyon morphism $\phi$ results in an indecomposable matrix factorisation whose degree-zero endomorphism space is one-dimensional, hence is a single simple defect line. On the bulk chiral ring, the cone acts as the linear combination
\begin{equation}\label{eq:LA4def}
  \mathcal{L}^{A_4}_a = g^2+g^4+g^3+\widehat{S}_a\,.
\end{equation}

\subsection*{Eigenvalues, $\mathrm{Rep}(A_4)$ fusion, and line multiplicities}

Combining~\eqref{eq:Shat} with $g^m=\zeta^{mk}$ gives the action of $\mathcal{L}^{A_4}_a$ across the entire ten-dimensional chiral ring:
\begin{equation}\label{eq:A4eigenapp}
\begin{array}{c|ccccccc}
 Q_{G_2}\ \mathrm{mod}\ 6 & 0 & 5 & 2 & 4 & 1 & 3_+ & 3_-\\ \hline
 g^2+g^4 & 2 & -1 & -1 & -1 & -1 & 2 & 2\\
 g^3 & 1 & -1 & 1 & 1 & -1 & -1 & -1\\
 \widehat{S}_a & 0 & 2 & 0 & 0 & 2 & 2 & -2\\ \hline
 \mathcal{L}^{A_4}_a & 3 & 0 & 0 & 0 & 0 & 3 & -1\\
 \text{label} & 1 & \kappa & \kappa & \bar\kappa & \bar\kappa & 1 & \nu
\end{array}
\end{equation}
For example, at $Q_{G_2}\equiv 5$ (the state $x$) one obtains $\zeta^2+\zeta^4-1+2=0$, and at $Q_{G_2}\equiv 2$ (the states $x^4,x^2y$) one obtains $\zeta^8+\zeta^{16}+1+0=0$. On the vacuum (label $1$), the eigenvalue gives the quantum dimension $d=1+1+1+0=3$. Together with the invertible lines $1,g^2,g^4$, Table~\eqref{eq:A4eigenapp} reproduces the $A_4$ character table of~\eqref{eq:A4labels}.

Checking eigenvalue by eigenvalue, and directly as an exact matrix identity on the ten-dimensional chiral ring, the four lines $\{1,g^2,g^4,\mathcal{L}^{A_4}_a\}$ close under the $\mathrm{Rep}(A_4)$ fusion ring,
\begin{equation}\label{eq:A4fusionapp}
  \mathcal{L}^{A_4}_a\otimes\mathcal{L}^{A_4}_a = 1\oplus g^2\oplus g^4\oplus 2\,\mathcal{L}^{A_4}_a\,,\qquad g^{\pm 2}\otimes\mathcal{L}^{A_4}_a = \mathcal{L}^{A_4}_a\,,
\end{equation}
with $\mathbf{3}\leftrightarrow\mathcal{L}^{A_4}_a$ and $\mathbf{1}',\mathbf{1}''\leftrightarrow g^{\pm 2}$ (for instance, $(-1)^2=1+1+1+2(-1)$ on $\nu$ and $0=1+\omega+\omega^2$ on $\kappa$). Only involutive exchanges satisfy~\eqref{eq:A4fusionapp}: deforming the ideal to $(x^2-a\,y',\,y-b\,x'^2)$ with $ab\neq 1$ produces an action that fails to close under the fusion rule.

Each choice of $a\in\{1,\omega,\omega^2\}$ then gives a distinct $\mathrm{Rep}(A_4)$ subcategory $\{1,g^2,g^4,\mathcal{L}^{A_4}_a\}$. The three lines are related by the phase symmetry $y\to e^{2\pi i/3}y$ and differ only in which linear combination $3_-=xy-a^{-1}x^3$ carries the label $\nu$. They do not assemble into a single commutative category: for $a\neq a'$, the product $\mathcal{L}^{A_4}_a\otimes\mathcal{L}^{A_4}_{a'}$ contains, beyond $\mathcal{L}^{A_4}_{a''}$, additional $d=3$ lines that do not commute with $\mathcal{L}^{A_4}_a$. At the Fermat point, the same construction applies identically to each of the four pairs $(x_1,x_j)$ with $j=4,\dots,7$, since $x_4,\dots,x_7$ all appear cubically.

\subsection*{Spectrum labels, blow-up survival, and the $G_2$ torus}

Labels obtained by applying~\eqref{eq:A4eigenapp} to the massless spectrum of the $(4)(2)^2(1)^4$ Gepner model are summarised in Table~\ref{tab:Z6IIGepnerSpectrum} and listed in full in Table~\ref{tab:z6II_full_spectrum}. Within the $Q_{G_2}\equiv 3$ sector, the $(1/\nu)$ split is $4/4$ for the $\mathbf{27}$s, $0/4$ for the $\overline{\mathbf{27}}$s, and $12/40$ for the singlets; the four $\overline{\mathbf{27}}$s with $Q_{G_2}\equiv 3$ have no partner to mix with and all carry $\nu$.

A marginal deformation preserves a line of quantum dimension $d$ if and only if it carries a label with eigenvalue $d$. For the lines of the $(x_1,x_4)$ block, the blow-up mode $x_1^4x_4=x^4y$ has label $1$ (eigenvalue $3$), while the remaining two blow-up modes $x_2^2x_3^2$ and $x_5x_6x_7$ lie outside the block; hence all three blow-up modes preserve $\mathcal{L}^{A_4}_a$ in the $(x_1,x_4)$ block. By contrast, for the copies built on $(x_1,x_j)$ with $j\in\{5,6,7\}$, the blow-up mode $x_5x_6x_7$ carries label $\bar\kappa$ (eigenvalue $0$), so those copies are broken upon blow-up.

Although the matrix factorisation above only probes the chiral ring of the block, the line exists in the full Gepner CFT and survives away from the Fermat point. The $(4)(1)$ block quotiented by its $\mathbb{Z}_6$ phase symmetry is the $c=3$ hexagonal $G_2$ torus, with states of charge $Q_{G_2}\equiv -k\pmod 6$ sitting in the $k$-th twisted sector. Gauging the $\mathbb{Z}_6$ rotation of this torus turns the orbit of its three half-period translations into a non-invertible line of quantum dimension $d=3$~\cite{BhardwajTachikawa2017}. This orbifold line acts as $3$ on the untwisted sector ($k=0$), as $0$ on all $k\neq 0,3$ twisted sectors, and as $3$ or $-1$ on the $k=3$ fixed-point states---matching~\eqref{eq:A4eigenapp} entry by entry, with the $(1/\nu)$ multiplicities reproducing the $\theta^3$ states localised at the origin of the $G_2$ torus versus the three remaining fixed points. In this geometric description the fusion rules~\eqref{eq:A4fusionapp} hold as exact operator identities in the full CFT, and the line persists for any size of the $G_2$ torus.

\newpage
\section{Complete massless spectra}
\label{app:spectrum} 

In this appendix we list the complete massless spectra at the Fermat point of the quintic and of the $T^6/\mathbb Z_6$-II Gepner model of Section~\ref{sec:z6II}, as computed with \texttt{LGOR}.

\paragraph{The Quintic:} The gauge group is $E_6\times E_8\times U(1)^4$, with $101$ $\mathbf{27}$s, one $\overline{\mathbf{27}}$ and $330$ singlets. Table~\ref{tab:spec_full27} lists the $\mathbf{27}$s and Table~\ref{tab:spec_singlets} the singlets. Each field is named by its $E_6$ representation and a running number and given by a monomial, its $U(1)^4$ charge, its $\mathbb Z_{30}^R$ charge $Q^R_{30}$~\eqref{eq:QR_quintic} and its $\mathrm{Fib}^5$ label, i.e.\ the label $1$ or $\tau$ under each Fibonacci line $W_i$ (written as a word, $1\tau\tau11$, in Table~\ref{tab:spec_singlets}). A $\mathbf{27}$ is a marginal monomial $x^d$ with all $d_i\le3$. It has charge $Q(d)=\sum_id_iQ_i$, with $Q_1=(-1,-1,-1,-1)$ and $Q_{k+1}=e_k$, and label $\tau$ in factor $i$ iff $d_i\in\{1,2\}$. The singlets $\mathbf 1_1,\dots,\mathbf 1_{305}$ of the sector $T(1)$ are the same monomials with one $x_j$ replaced by its left-moving fermion $\psi_j$, written $\psi_j\,x^d/x_j$. They have charge $Q(d)-5Q_j$, $Q^R_{30}=0$ and the label of $\mathbf{27}_d$, and they are listed in the order of the $\mathbf{27}$s; these are the singlets that get a VEV when $W$ is deformed by $x^d$ (Section~\ref{subsec:higgsing}). The singlets $\mathbf 1_{306},\dots,\mathbf 1_{330}$ come from the twisted sector $T(3)$ and have $Q^R_{30}=6$. We write their states $\phi_i\bar\psi_j|3\rangle$ as $\bar\psi_j\,x_i$; the five diagonal ones, $K_i=\bar\psi_ix_i$, combine into the K\"ahler modulus $T\sim K_1\cdots K_5$. The $\overline{\mathbf{27}}$ is the vacuum of $T(4)$, neutral, with $Q^R_{30}=8$ and label $\tau\tau\tau\tau\tau$.

\paragraph{$\mathbf{(4)(2)^2(1)^4}$ Gepner Model:} Table~\ref{tab:z6II_full_spectrum} lists the $35$ $\mathbf{27}$s, $11$ $\overline{\mathbf{27}}$s and $231$ singlets of the $(4)(2)^2(1)^4$ model, with gauge group $E_6\times E_8\times U(1)^7$. Rows are orbits under $x_2\leftrightarrow x_3$ and the permutations of $x_5,x_6,x_7$, and \# counts the states in an orbit. 
\\
The charges  $(Q_A,Q_B;\,Q_{G_2},Q_2,Q_2',Q_3\,|\,Q^R_{72})$ are those of Table~\ref{tab:Z6IIGepnerSpectrum}, where $Q_3$ is one of the $SU(3)$ weights $w_a\in\{(1,0),(-1,1),(0,-1)\}$. The line label $(\ell_1|\ell_2,\ell_3;\,a)$ gives the $\mathfrak{su}(2)_4$ label of $x_1$ ($1,\mu,\rho,\mu',1'$), the Ising labels ($1,\sigma,\psi$) of $x_2,x_3$ and the $\mathrm{Rep}(A_4)$ label $a$ of~\eqref{eq:A4labels}; ${}^\dagger$ is as in Table~\ref{tab:Z6IIGepnerSpectrum}, and a star marks the $U(1)_2'$ partner of the state with otherwise identical charges, whose $Q^R_{72}$ is shifted by $36$. The last column gives the role of a singlet on the orbifold: $T_i$ marks the seven torus blow-up modes, of which one combination per torus is the modulus and the other four are eaten by broken $U(1)$s. $G$ marks a pair of which one combination is the fifth Goldstone mode, while the other stays massless. $B_X$ marks the blow-up modes of the fixed point of $\mathbf{27}_X$, and $m$ the two singlets that become massive. In total $5+2=7$ of the $231$ singlets are lost, which leaves the $224$ of the orbifold.

 \begin{table}[p]
\centering
{\scriptsize
\setlength{\tabcolsep}{2pt}
\renewcommand{\arraystretch}{1.0}
{
\begin{tabular}[t]{@{}l@{\hspace{4pt}}l@{\hspace{4pt}}c@{\hspace{4pt}}c@{\hspace{4pt}}c@{}}
\toprule
field & monomial & $U(1)^4$ & $Q^R_{30}$ & $\mathrm{Fib}^5$\\
\midrule
$\mathbf{27}_{1}$ & $x_1^3x_2^2$ & $(\text{-}1,\text{-}3,\text{-}3,\text{-}3)$ & 28 & $(1,\tau,1,1,1)$\\
$\mathbf{27}_{2}$ & $x_1^3x_3^2$ & $(\text{-}3,\text{-}1,\text{-}3,\text{-}3)$ & 28 & $(1,1,\tau,1,1)$\\
$\mathbf{27}_{3}$ & $x_1^3x_4^2$ & $(\text{-}3,\text{-}3,\text{-}1,\text{-}3)$ & 28 & $(1,1,1,\tau,1)$\\
$\mathbf{27}_{4}$ & $x_1^3x_5^2$ & $(\text{-}3,\text{-}3,\text{-}3,\text{-}1)$ & 28 & $(1,1,1,1,\tau)$\\
$\mathbf{27}_{5}$ & $x_1^2x_2^3$ & $(1,\text{-}2,\text{-}2,\text{-}2)$ & 28 & $(\tau,1,1,1,1)$\\
$\mathbf{27}_{6}$ & $x_1^2x_3^3$ & $(\text{-}2,1,\text{-}2,\text{-}2)$ & 28 & $(\tau,1,1,1,1)$\\
$\mathbf{27}_{7}$ & $x_1^2x_4^3$ & $(\text{-}2,\text{-}2,1,\text{-}2)$ & 28 & $(\tau,1,1,1,1)$\\
\bottomrule
\end{tabular}
\hspace{1.5em}
\begin{tabular}[t]{@{}l@{\hspace{4pt}}l@{\hspace{4pt}}c@{\hspace{4pt}}c@{\hspace{4pt}}c@{}}
\toprule
field & monomial & $U(1)^4$ & $Q^R_{30}$ & $\mathrm{Fib}^5$\\
\midrule
$\mathbf{27}_{52}$ & $x_1^2x_2^2x_4$ & $(0,\text{-}2,\text{-}1,\text{-}2)$ & 28 & $(\tau,\tau,1,\tau,1)$\\
$\mathbf{27}_{53}$ & $x_1^2x_2^2x_5$ & $(0,\text{-}2,\text{-}2,\text{-}1)$ & 28 & $(\tau,\tau,1,1,\tau)$\\
$\mathbf{27}_{54}$ & $x_1^2x_2x_3^2$ & $(\text{-}1,0,\text{-}2,\text{-}2)$ & 28 & $(\tau,\tau,\tau,1,1)$\\
$\mathbf{27}_{55}$ & $x_1^2x_2x_4^2$ & $(\text{-}1,\text{-}2,0,\text{-}2)$ & 28 & $(\tau,\tau,1,\tau,1)$\\
$\mathbf{27}_{56}$ & $x_1^2x_2x_5^2$ & $(\text{-}1,\text{-}2,\text{-}2,0)$ & 28 & $(\tau,\tau,1,1,\tau)$\\
$\mathbf{27}_{57}$ & $x_1^2x_3^2x_4$ & $(\text{-}2,0,\text{-}1,\text{-}2)$ & 28 & $(\tau,1,\tau,\tau,1)$\\
$\mathbf{27}_{58}$ & $x_1^2x_3^2x_5$ & $(\text{-}2,0,\text{-}2,\text{-}1)$ & 28 & $(\tau,1,\tau,1,\tau)$\\
\bottomrule
\end{tabular}
}}
\caption{The $101$ $\mathbf{27}$s and the $\overline{\mathbf{27}}$ states and their charges.}
\label{tab:spec_full27}
\end{table}

\begin{table}[p!]
\centering
{\tiny
\setlength{\tabcolsep}{2pt}
\renewcommand{\arraystretch}{1.1}
\resizebox{\textwidth}{!}{%
\begin{tabular}[t]{@{}l@{\hspace{4pt}}l@{\hspace{4pt}}c@{\hspace{4pt}}c@{\hspace{4pt}}c@{}}
\toprule
field & monomial & $U(1)^4$ & $Q^R_{30}$ & $\mathrm{Fib}^5$\\
\midrule
$\mathbf 1_{1}$ & $\psi_{1}\,x_1^2x_2^2$ & $(4,2,2,2)$ & 0 & $1\tau111$\\
$\mathbf 1_{2}$ & $\psi_{2}\,x_1^3x_2$ & $(\text{-}6,\text{-}3,\text{-}3,\text{-}3)$ & 0 & $1\tau111$\\
$\mathbf 1_{3}$ & $\psi_{1}\,x_1^2x_3^2$ & $(2,4,2,2)$ & 0 & $11\tau11$\\
$\mathbf 1_{4}$ & $\psi_{3}\,x_1^3x_3$ & $(\text{-}3,\text{-}6,\text{-}3,\text{-}3)$ & 0 & $11\tau11$\\
$\mathbf 1_{5}$ & $\psi_{1}\,x_1^2x_4^2$ & $(2,2,4,2)$ & 0 & $111\tau1$\\
$\mathbf 1_{6}$ & $\psi_{4}\,x_1^3x_4$ & $(\text{-}3,\text{-}3,\text{-}6,\text{-}3)$ & 0 & $111\tau1$\\
$\mathbf 1_{7}$ & $\psi_{1}\,x_1^2x_5^2$ & $(2,2,2,4)$ & 0 & $1111\tau$\\
\bottomrule
\end{tabular}
\hspace{1.5em}
\begin{tabular}[t]{@{}l@{\hspace{4pt}}l@{\hspace{4pt}}c@{\hspace{4pt}}c@{\hspace{4pt}}c@{}}
\toprule
field & monomial & $U(1)^4$ & $Q^R_{30}$ & $\mathrm{Fib}^5$\\
\midrule
$\mathbf 1_{57}$ & $\psi_{4}\,x_1^3x_5$ & $(\text{-}3,\text{-}3,\text{-}7,\text{-}2)$ & 0 & $111\tau\tau$\\
$\mathbf 1_{58}$ & $\psi_{5}\,x_1^3x_4$ & $(\text{-}3,\text{-}3,\text{-}2,\text{-}7)$ & 0 & $111\tau\tau$\\
$\mathbf 1_{59}$ & $\psi_{1}\,x_2^3x_3$ & $(7,5,4,4)$ & 0 & $\tau1\tau11$\\
$\mathbf 1_{60}$ & $\psi_{2}\,x_1x_2^2x_3$ & $(\text{-}3,0,\text{-}1,\text{-}1)$ & 0 & $\tau1\tau11$\\
$\mathbf 1_{61}$ & $\psi_{3}\,x_1x_2^3$ & $(2,\text{-}5,\text{-}1,\text{-}1)$ & 0 & $\tau1\tau11$\\
$\mathbf 1_{62}$ & $\psi_{1}\,x_2^3x_4$ & $(7,4,5,4)$ & 0 & $\tau11\tau1$\\
$\mathbf 1_{63}$ & $\psi_{2}\,x_1x_2^2x_4$ & $(\text{-}3,\text{-}1,0,\text{-}1)$ & 0 & $\tau11\tau1$\\
\bottomrule
\end{tabular}
\hspace{1.5em}
\begin{tabular}[t]{@{}l@{\hspace{4pt}}l@{\hspace{4pt}}c@{\hspace{4pt}}c@{\hspace{4pt}}c@{}}
\toprule
field & monomial & $U(1)^4$ & $Q^R_{30}$ & $\mathrm{Fib}^5$\\
\midrule
$\mathbf 1_{113}$ & $\psi_{2}\,x_3x_5^3$ & $(\text{-}4,1,0,3)$ & 0 & $1\tau\tau11$\\
$\mathbf 1_{114}$ & $\psi_{3}\,x_2x_5^3$ & $(1,\text{-}4,0,3)$ & 0 & $1\tau\tau11$\\
$\mathbf 1_{115}$ & $\psi_{5}\,x_2x_3x_5^2$ & $(1,1,0,\text{-}2)$ & 0 & $1\tau\tau11$\\
$\mathbf 1_{116}$ & $\psi_{2}\,x_4^3x_5$ & $(\text{-}4,0,3,1)$ & 0 & $1\tau11\tau$\\
$\mathbf 1_{117}$ & $\psi_{4}\,x_2x_4^2x_5$ & $(1,0,\text{-}2,1)$ & 0 & $1\tau11\tau$\\
$\mathbf 1_{118}$ & $\psi_{5}\,x_2x_4^3$ & $(1,0,3,\text{-}4)$ & 0 & $1\tau11\tau$\\
$\mathbf 1_{119}$ & $\psi_{2}\,x_4x_5^3$ & $(\text{-}4,0,1,3)$ & 0 & $1\tau1\tau1$\\
\bottomrule
\end{tabular}
}}
\caption{The $330$ singlets states and their charges}
\label{tab:spec_singlets}
\end{table}

\begin{table}[p!]
\centering
{\tiny
\setlength{\tabcolsep}{2pt}
\renewcommand{\arraystretch}{1.1}
\resizebox{\textwidth}{!}{%
\begin{tabular}[t]{@{}l@{\hspace{4pt}}l@{\hspace{4pt}}c@{\hspace{4pt}}c@{\hspace{4pt}}c@{}}
\toprule
field & monomial & $U(1)^4$ & $Q^R_{30}$ & $\mathrm{Fib}^5$\\
\midrule
$\mathbf 1_{169}$ & $\psi_{3}\,x_1x_2^2x_3$ & $(1,\text{-}4,\text{-}1,\text{-}1)$ & 0 & $\tau\tau\tau11$\\
$\mathbf 1_{170}$ & $\psi_{1}\,x_2^2x_4^2$ & $(6,4,6,4)$ & 0 & $\tau\tau1\tau1$\\
$\mathbf 1_{171}$ & $\psi_{2}\,x_1x_2x_4^2$ & $(\text{-}4,\text{-}1,1,\text{-}1)$ & 0 & $\tau\tau1\tau1$\\
$\mathbf 1_{172}$ & $\psi_{4}\,x_1x_2^2x_4$ & $(1,\text{-}1,\text{-}4,\text{-}1)$ & 0 & $\tau\tau1\tau1$\\
$\mathbf 1_{173}$ & $\psi_{1}\,x_2^2x_5^2$ & $(6,4,4,6)$ & 0 & $\tau\tau11\tau$\\
$\mathbf 1_{174}$ & $\psi_{2}\,x_1x_2x_5^2$ & $(\text{-}4,\text{-}1,\text{-}1,1)$ & 0 & $\tau\tau11\tau$\\
$\mathbf 1_{175}$ & $\psi_{5}\,x_1x_2^2x_5$ & $(1,\text{-}1,\text{-}1,\text{-}4)$ & 0 & $\tau\tau11\tau$\\
\bottomrule
\end{tabular}
\hspace{1.5em}
\begin{tabular}[t]{@{}l@{\hspace{4pt}}l@{\hspace{4pt}}c@{\hspace{4pt}}c@{\hspace{4pt}}c@{}}
\toprule
field & monomial & $U(1)^4$ & $Q^R_{30}$ & $\mathrm{Fib}^5$\\
\midrule
$\mathbf 1_{223}$ & $\psi_{3}\,x_1^2x_2x_4$ & $(\text{-}1,\text{-}6,\text{-}1,\text{-}2)$ & 0 & $\tau\tau\tau\tau1$\\
$\mathbf 1_{224}$ & $\psi_{4}\,x_1^2x_2x_3$ & $(\text{-}1,\text{-}1,\text{-}6,\text{-}2)$ & 0 & $\tau\tau\tau\tau1$\\
$\mathbf 1_{225}$ & $\psi_{1}\,x_1x_2x_3x_5$ & $(4,4,3,4)$ & 0 & $\tau\tau\tau1\tau$\\
$\mathbf 1_{226}$ & $\psi_{2}\,x_1^2x_3x_5$ & $(\text{-}6,\text{-}1,\text{-}2,\text{-}1)$ & 0 & $\tau\tau\tau1\tau$\\
$\mathbf 1_{227}$ & $\psi_{3}\,x_1^2x_2x_5$ & $(\text{-}1,\text{-}6,\text{-}2,\text{-}1)$ & 0 & $\tau\tau\tau1\tau$\\
$\mathbf 1_{228}$ & $\psi_{5}\,x_1^2x_2x_3$ & $(\text{-}1,\text{-}1,\text{-}2,\text{-}6)$ & 0 & $\tau\tau\tau1\tau$\\
$\mathbf 1_{229}$ & $\psi_{1}\,x_1x_2x_4x_5$ & $(4,3,4,4)$ & 0 & $\tau\tau1\tau\tau$\\
\bottomrule
\end{tabular}
\hspace{1.5em}
\begin{tabular}[t]{@{}l@{\hspace{4pt}}l@{\hspace{4pt}}c@{\hspace{4pt}}c@{\hspace{4pt}}c@{}}
\toprule
field & monomial & $U(1)^4$ & $Q^R_{30}$ & $\mathrm{Fib}^5$\\
\midrule
$\mathbf 1_{277}$ & $\psi_{1}\,x_3x_4^2x_5$ & $(4,5,6,5)$ & 0 & $\tau1\tau\tau\tau$\\
$\mathbf 1_{278}$ & $\psi_{3}\,x_1x_4^2x_5$ & $(\text{-}1,\text{-}5,1,0)$ & 0 & $\tau1\tau\tau\tau$\\
$\mathbf 1_{279}$ & $\psi_{4}\,x_1x_3x_4x_5$ & $(\text{-}1,0,\text{-}4,0)$ & 0 & $\tau1\tau\tau\tau$\\
$\mathbf 1_{280}$ & $\psi_{5}\,x_1x_3x_4^2$ & $(\text{-}1,0,1,\text{-}5)$ & 0 & $\tau1\tau\tau\tau$\\
$\mathbf 1_{281}$ & $\psi_{1}\,x_3x_4x_5^2$ & $(4,5,5,6)$ & 0 & $\tau1\tau\tau\tau$\\
$\mathbf 1_{282}$ & $\psi_{3}\,x_1x_4x_5^2$ & $(\text{-}1,\text{-}5,0,1)$ & 0 & $\tau1\tau\tau\tau$\\
$\mathbf 1_{283}$ & $\psi_{4}\,x_1x_3x_5^2$ & $(\text{-}1,0,\text{-}5,1)$ & 0 & $\tau1\tau\tau\tau$\\
\bottomrule
\end{tabular}
}}
\addtocounter{table}{-1}
\caption{ The $330$ singlets (continued).}
\end{table}

 \newpage
\begin{table}[p!]
\centering
{\scriptsize
\setlength{\tabcolsep}{2.5pt}\renewcommand{\arraystretch}{0.97}
\resizebox{\textwidth}{!}{%
\begin{tabular}[t]{@{}lccrl@{}}
\toprule
field & $(Q_A,Q_B;\,Q_{G_2},Q_2,Q_2',Q_3\,|\,Q^R_{72})$ & $(\ell_1|\ell_2,\ell_3;\,a)$ & \# & mode\\
\midrule
\multicolumn{5}{@{}l}{\textit{$\mathbf{27}$ (35)}}\\
$\mathbf{27}_{U1}$ & $(3,0;\,0,0,0,0\,|\,70)$ & $(1'\,|\,1,1;\,1)$ & 1 &  \\
$\mathbf{27}_{U2}$ & $(0,6;\,0,0,0,0\,|\,70)$ & $(1\,|\,1,1;\,1)$ & 1 &  \\
$\mathbf{27}_{U3}$ & $(-3,-6;\,0,0,0,0\,|\,70)$ & $(1\,|\,\psi,\psi;\,1)$ & 1 &  \\
$\mathbf{27}_{1A}$ & $(-1,-1;\,-1,0,\pm2,w_a\,|\,70)$ & $(\mu\,|\,\sigma,\sigma;\,\kappa)$ & 3 &  \\
$\mathbf{27}_{1B^*}$ & $(-1,-1;\,-1,0,\pm2,w_a\,|\,34)$ & $(\mu\,|\,\sigma,\sigma;\,\kappa)$ & 3 &  \\
$\mathbf{27}_{1C}$ & $(-1,-1;\,-1,\pm2,0,w_a\,|\,70)$ & $(\mu\,|\,1,\psi;\,\kappa)$ & 6 &  \\
\bottomrule
\end{tabular}
\hspace{1.5em}
\begin{tabular}[t]{@{}lccrl@{}}
\toprule
field & $(Q_A,Q_B;\,Q_{G_2},Q_2,Q_2',Q_3\,|\,Q^R_{72})$ & $(\ell_1|\ell_2,\ell_3;\,a)$ & \# & mode\\
\midrule
\multicolumn{5}{@{}l}{\textit{fixed-point blow-up modes (99 states) (cont.)}}\\
$\mathbf 1$ & $(-3,-3;\,3,\pm2,0,0\,|\,0)$ & $(\mu'\,|\,1,\psi;\,\nu)^\dagger$ & 2 & $B_{3E}$ \\
$\mathbf 1$ & $(3,3;\,-3,\pm4,\pm2,0\,|\,36)$ & $(\mu'\,|\,\sigma,\sigma;\,\nu)^\dagger$ & 2 & $B_{3F^*}$ \\
$\mathbf 1$ & $(-3,-3;\,3,0,\pm2,0\,|\,36)$ & $(\mu'\,|\,\sigma,\sigma;\,\nu)^\dagger$ & 1 & $B_{3F^*}$ \\
$\mathbf 1$ & $(-1,2;\,-10,0,0,w_a\,|\,0)$ & $(\rho\,|\,1,1;\,\kappa)$ & 3 & $B_{4A}$ \\
$\mathbf 1$ & $(2,-4;\,2,0,0,-2w_a\,|\,0)$ & $(\rho\,|\,1,1;\,\kappa)$ & 3 & $B_{4A}$ \\
$\mathbf 1$ & $(-1,2;\,8,0,0,w_a\,|\,0)$ & $(\rho\,|\,1,1;\,\kappa)$ & 3 & $B_{4A}$ \\
\bottomrule
\end{tabular}
}}
\caption{Massless spectrum of the $(4)(2)^2(1)^4$ Gepner model. Rows are orbits under monomial exchange $x_2\leftrightarrow x_3$ and $S_3(x_5,x_6,x_7)$, \# counts states. The last column highlights torus and fixed point modes. We give $U(1)^7$ and R-symmetry charges. Note that $Q_3$ is a 2D charge vector $w_a$ being $(1,0),(-1,1),(0,-1)$.}
\label{tab:z6II_full_spectrum}
\end{table}

\clearpage

\section{Lines of Gepner models with orbifold phase}
\label{app:toroidal}
Table~\ref{tab:toroidal-lines} lists the non-invertible lines of all Gepner models with a toroidal orbifold phase, which lines survive in that phase, and the dimension of the locus that preserves the Greene--Plesser self-duality defect of Section~\ref{sec:selfdual}. In the table, models are listed by the amount of SUSY they preserve.
In the table, 
``same'' denotes if lines are unbroken away from the Gepner model. 
$I_n$: lines of the $n$ Ising ($k=2$) factors, i.e.\ all products of $1,\sigma_i,\psi_i$ with an even number of $\sigma$'s; $I_2=\mathrm{TY}(\mathbb{Z}_2\times\mathbb{Z}_2)$, abbreviated as $\mathrm{TY}_4$, and e.g.\ $I_4$ contains $16$ invertible lines, $24$ lines $\sigma_i\sigma_j\psi^{e}$ with $d=2$ and $\sigma_1\sigma_2\sigma_3\sigma_4$ with $d=4$. $\to\mathrm{Rep}(S_3)$ means that every $\mathfrak{su}(2)_4$ factor breaks to its even lines, while all other lines survive. Rows that agree in all columns differ in which of the three torus blocks form the $T^4$.

The superscripts $(a)$ and $(b)$ mark lines that measure the fixed-point class of twisted states. $\mathrm{Rep}(A_4)^{(a)}$ appears for each torus $x^6+y^3$ rotated by the full $\mathbb Z_6$, which permutes three of the four $\mathbb Z_2$ fixed points, as in Section~\ref{sec:z6II} and Appendix~\ref{app:A4line}. $\mathcal D^{(b)}$ are the analogous $d=2$ lines for each torus $x^4+y^4$ rotated by the full $\mathbb Z_4$, which exchanges two of the four $\mathbb Z_2$ fixed points. Both are computed for $T^6/\mathbb Z_4$, $T^6/\mathbb Z_6$-I and $T^6/\mathbb Z_6$-II and inferred for the other models. For $(c)$, $H_{GP}$ is trivial and $D$ is invertible.

\begingroup\footnotesize
\setlength{\tabcolsep}{3.5pt}
\renewcommand{\arraystretch}{0.97}
\begin{longtable}{@{}l|lllcc@{}}
\caption{Non-invertible TDLs of the Gepner models with a toroidal orbifold phase. Column 2: lines at the
(orbifolded) Gepner point; column 4: change of the lines in the toroidal phase (unbroken by the three torus size moduli) ordered by SUSY.
 The last column is the dimension of the locus preserving the Greene--Plesser self-duality defect.}
\label{tab:toroidal-lines}\\
\toprule
Gepner model & Gepner TDLs & toroidal phase & unbroken TDLs & $(h^{1,1},h^{2,1})$ & $\dim$ SD \\
\midrule\endfirsthead
\toprule
Gepner model & Gepner TDLs & toroidal phase & unbroken TDLs & $(h^{1,1},h^{2,1})$ & $\dim$ SD \\
\midrule\endhead
\bottomrule\endfoot
\multicolumn{6}{@{}l}{\textbf{$\mathcal N=4$}}\\[2pt]
$(1)^{9}$ & $\text{--}$ & $T^6$ & same & $(9,9)$ & 9 \\
\rule{0pt}{2.3ex}$(2)^{6}$ & $I_{6}$ & $T^6$ & same & $(9,9)$ & 9 \\
\rule{0pt}{2.3ex}$(4)^{3}(1)^{3}$ & $\mathfrak{su}(2)_4^{\boxtimes 3}$ & $T^6$ & $\to\!\mathrm{Rep}(S_3)$ & $(9,9)$ & $-^{(c)}$ \\
\rule{0pt}{2.3ex}$(4)(1)^{7}$ & $\mathrm{Rep}(S_3)$ & $T^6$ & same & $(9,9)$ & 9 \\
\rule{0pt}{2.3ex}$(4)^{2}(1)^{5}$ & $\mathfrak{su}(2)_4^{\boxtimes 2}$ & $T^6$ & $\to\!\mathrm{Rep}(S_3)$ & $(9,9)$ & 9 \\
\rule{0pt}{2.3ex}$(4)^{2}(2)^{2}(1)^{2}$ & $\mathfrak{su}(2)_4^{\boxtimes 2} \boxtimes \mathrm{TY}_4$ & $T^6$ & $\to\!\mathrm{Rep}(S_3)$ & $(9,9)$ & 9 \\
\rule{0pt}{2.3ex}$(4)(2)^{4}(1)$ & $\mathfrak{su}(2)_4 \boxtimes I_{4}$ & $T^6$ & $\to\!\mathrm{Rep}(S_3)$ & $(9,9)$ & 9 \\
\rule{0pt}{2.3ex}$(4)(2)^{2}(1)^{4}$ & $\mathfrak{su}(2)_4 \boxtimes \mathrm{TY}_4$ & $T^6$ & $\to\!\mathrm{Rep}(S_3)$ & $(9,9)$ & 9 \\
\rule{0pt}{2.3ex}$(2)^{4}(1)^{3}$ & $I_{4}$ & $T^6$ & same & $(9,9)$ & 9 \\
\rule{0pt}{2.3ex}$(2)^{2}(1)^{6}$ & $\mathrm{TY}_4$ & $T^6$ & same & $(9,9)$ & 9 \\
\midrule
\multicolumn{6}{@{}l}{\textbf{$\mathcal N=2$}}\\[2pt]
$(1)^{9}$ & $\text{--}$ & $(T^4/\mathbb{Z}_{3})\times T^2$ & same & $(21,21)$ & 1 \\
\rule{0pt}{2.3ex}$(2)^{6}$ & $I_{6}$ & $(T^4/\mathbb{Z}_{2})\times T^2$ & same & $(21,21)$ & 9 \\
 & $I_{6} \boxtimes \mathcal{D}^{(b)\boxtimes 2}$ & $(T^4/\mathbb{Z}_{4})\times T^2$ & same & $(21,21)$ & 3 \\
\rule{0pt}{2.3ex}$(4)^{3}(1)^{3}$ & $\mathfrak{su}(2)_4^{\boxtimes 3}$ & $(T^4/\mathbb{Z}_{2})\times T^2$ & $\to\!\mathrm{Rep}(S_3)$ & $(21,21)$ & $-^{(c)}$ \\
 & $\mathfrak{su}(2)_4^{\boxtimes 3}$ & $(T^4/\mathbb{Z}_{3})\times T^2$ & $\to\!\mathrm{Rep}(S_3)$ & $(21,21)$ & 1 \\
 & $\mathfrak{su}(2)_4^{\boxtimes 3} \boxtimes \mathrm{Rep}(A_4)^{(a)\boxtimes 2}$ & $(T^4/\mathbb{Z}_{6})\times T^2$ & $\to\!\mathrm{Rep}(S_3)$ & $(21,21)$ & 5 \\
\rule{0pt}{2.3ex}$(4)(1)^{7}$ & $\mathrm{Rep}(S_3)$ & $(T^4/\mathbb{Z}_{3})\times T^2$ & same & $(21,21)$ & 1 \\
 & $\mathrm{Rep}(S_3)$ & $(T^4/\mathbb{Z}_{3})\times T^2$ & same & $(21,21)$ & 1 \\
\rule{0pt}{2.3ex}$(4)^{2}(1)^{5}$ & $\mathfrak{su}(2)_4^{\boxtimes 2}$ & $(T^4/\mathbb{Z}_{2})\times T^2$ & $\to\!\mathrm{Rep}(S_3)$ & $(21,21)$ & 21 \\
 & $\mathfrak{su}(2)_4^{\boxtimes 2}$ & $(T^4/\mathbb{Z}_{3})\times T^2$ & $\to\!\mathrm{Rep}(S_3)$ & $(21,21)$ & 1 \\
 & $\mathfrak{su}(2)_4^{\boxtimes 2}$ & $(T^4/\mathbb{Z}_{3})\times T^2$ & $\to\!\mathrm{Rep}(S_3)$ & $(21,21)$ & 1 \\
 & $\mathfrak{su}(2)_4^{\boxtimes 2} \boxtimes \mathrm{Rep}(A_4)^{(a)\boxtimes 2}$ & $(T^4/\mathbb{Z}_{6})\times T^2$ & $\to\!\mathrm{Rep}(S_3)$ & $(21,21)$ & 5 \\
\rule{0pt}{2.3ex}$(4)^{2}(2)^{2}(1)^{2}$ & $\mathfrak{su}(2)_4^{\boxtimes 2} \boxtimes \mathrm{TY}_4$ & $(T^4/\mathbb{Z}_{2})\times T^2$ & $\to\!\mathrm{Rep}(S_3)$ & $(21,21)$ & 13 \\
 & $\mathfrak{su}(2)_4^{\boxtimes 2} \boxtimes \mathrm{TY}_4$ & $(T^4/\mathbb{Z}_{2})\times T^2$ & $\to\!\mathrm{Rep}(S_3)$ & $(21,21)$ & 21 \\
 & $\mathfrak{su}(2)_4^{\boxtimes 2} \boxtimes \mathrm{TY}_4$ & $(T^4/\mathbb{Z}_{3})\times T^2$ & $\to\!\mathrm{Rep}(S_3)$ & $(21,21)$ & 1 \\
 & $\mathfrak{su}(2)_4^{\boxtimes 2} \boxtimes \mathrm{TY}_4 \boxtimes \mathrm{Rep}(A_4)^{(a)\boxtimes 2}$ & $(T^4/\mathbb{Z}_{6})\times T^2$ & $\to\!\mathrm{Rep}(S_3)$ & $(21,21)$ & 5 \\
\rule{0pt}{2.3ex}$(4)(2)^{4}(1)$ & $\mathfrak{su}(2)_4 \boxtimes I_{4}$ & $(T^4/\mathbb{Z}_{2})\times T^2$ & $\to\!\mathrm{Rep}(S_3)$ & $(21,21)$ & 9 \\
 & $\mathfrak{su}(2)_4 \boxtimes I_{4}$ & $(T^4/\mathbb{Z}_{2})\times T^2$ & $\to\!\mathrm{Rep}(S_3)$ & $(21,21)$ & 13 \\
 & $\mathfrak{su}(2)_4 \boxtimes I_{4} \boxtimes \mathcal{D}^{(b)\boxtimes 2}$ & $(T^4/\mathbb{Z}_{4})\times T^2$ & $\to\!\mathrm{Rep}(S_3)$ & $(21,21)$ & 3 \\
\rule{0pt}{2.3ex}$(4)(2)^{2}(1)^{4}$ & $\mathfrak{su}(2)_4 \boxtimes \mathrm{TY}_4$ & $(T^4/\mathbb{Z}_{2})\times T^2$ & $\to\!\mathrm{Rep}(S_3)$ & $(21,21)$ & 13 \\
 & $\mathfrak{su}(2)_4 \boxtimes \mathrm{TY}_4$ & $(T^4/\mathbb{Z}_{3})\times T^2$ & $\to\!\mathrm{Rep}(S_3)$ & $(21,21)$ & 1 \\
\rule{0pt}{2.3ex}$(2)^{4}(1)^{3}$ & $I_{4}$ & $(T^4/\mathbb{Z}_{2})\times T^2$ & same & $(21,21)$ & 9 \\
 & $I_{4} \boxtimes \mathcal{D}^{(b)\boxtimes 2}$ & $(T^4/\mathbb{Z}_{4})\times T^2$ & same & $(21,21)$ & 3 \\
\rule{0pt}{2.3ex}$(2)^{2}(1)^{6}$ & $\mathrm{TY}_4$ & $(T^4/\mathbb{Z}_{3})\times T^2$ & same & $(21,21)$ & 1 \\
\midrule
\multicolumn{6}{@{}l}{\textbf{$\mathcal N=1$}}\\[2pt]
$(1)^{9}$ & $\text{--}$ & $T^6/\mathbb{Z}_{3}$ & same & $(36,0)$ & 0 \\
 & $\text{--}$ & $T^6/\mathbb{Z}_{3}\times \mathbb{Z}_{3}$ & same & $(84,0)$ & 0 \\
\rule{0pt}{2.3ex}$(2)^{6}$ & $I_{6}$ & $T^6/\mathbb{Z}_{2}\times \mathbb{Z}_{2}$ & same & $(51,3)$ & 3 \\
 & $I_{6} \boxtimes \mathcal{D}^{(b)\boxtimes 2}$ & $T^6/\mathbb{Z}_{2}\times \mathbb{Z}_{4}$ & same & $(61,1)$ & 1 \\
 & $I_{6} \boxtimes \mathcal{D}^{(b)\boxtimes 2}$ & $T^6/\mathbb{Z}_{4}$ & same & $(31,7)$ & 1 \\
 & $I_{6} \boxtimes \mathcal{D}^{(b)\boxtimes 3}$ & $T^6/\mathbb{Z}_{4}\times \mathbb{Z}_{4}$ & same & $(90,0)$ & 0 \\
\rule{0pt}{2.3ex}$(4)^{3}(1)^{3}$ & $\mathfrak{su}(2)_4^{\boxtimes 3}$ & $T^6/\mathbb{Z}_{2}\times \mathbb{Z}_{2}$ & $\to\!\mathrm{Rep}(S_3)$ & $(51,3)$ & 3 \\
 & $\mathfrak{su}(2)_4^{\boxtimes 3} \boxtimes \mathrm{Rep}(A_4)^{(a)\boxtimes 2}$ & $T^6/\mathbb{Z}_{2}\times \mathbb{Z}_{6}$ & $\to\!\mathrm{Rep}(S_3)$ & $(51,3)$ & 1 \\
 & $\mathfrak{su}(2)_4^{\boxtimes 3} \boxtimes \mathrm{Rep}(A_4)^{(a)\boxtimes 3}$ & $T^6/\mathbb{Z}_{2}\times \mathbb{Z}_{6}'$ & $\to\!\mathrm{Rep}(S_3)$ & $(36,0)$ & 0 \\
 & $\mathfrak{su}(2)_4^{\boxtimes 3}$ & $T^6/\mathbb{Z}_{3}$ & $\to\!\mathrm{Rep}(S_3)$ & $(36,0)$ & 0 \\
 & $\mathfrak{su}(2)_4^{\boxtimes 3}$ & $T^6/\mathbb{Z}_{3}\times \mathbb{Z}_{3}$ & $\to\!\mathrm{Rep}(S_3)$ & $(84,0)$ & 0 \\
 & $\mathfrak{su}(2)_4^{\boxtimes 3} \boxtimes \mathrm{Rep}(A_4)^{(a)\boxtimes 2}$ & $T^6/\mathbb{Z}_{3}\times \mathbb{Z}_{6}$ & $\to\!\mathrm{Rep}(S_3)$ & $(73,1)$ & 1 \\
 & $\mathfrak{su}(2)_4^{\boxtimes 3} \boxtimes \mathrm{Rep}(A_4)^{(a)\boxtimes 2}$ & $T^6/\mathbb{Z}_{6}\text{-I}$ & $\to\!\mathrm{Rep}(S_3)$ & $(29,5)$ & 1 \\
 & $\mathfrak{su}(2)_4^{\boxtimes 3} \boxtimes \mathrm{Rep}(A_4)^{(a)}$ & $T^6/\mathbb{Z}_{6}\text{-II}$ & $\to\!\mathrm{Rep}(S_3)$ & $(35,11)$ & 5 \\
 & $\mathfrak{su}(2)_4^{\boxtimes 3} \boxtimes \mathrm{Rep}(A_4)^{(a)\boxtimes 3}$ & $T^6/\mathbb{Z}_{6}\times \mathbb{Z}_{6}$ & $\to\!\mathrm{Rep}(S_3)$ & $(84,0)$ & 0 \\
\rule{0pt}{2.3ex}$(4)(1)^{7}$ & $\mathrm{Rep}(S_3)$ & $T^6/\mathbb{Z}_{3}$ & same & $(36,0)$ & 0 \\
 & $\mathrm{Rep}(S_3)$ & $T^6/\mathbb{Z}_{3}\times \mathbb{Z}_{3}$ & same & $(84,0)$ & 0 \\
\rule{0pt}{2.3ex}$(4)^{2}(1)^{5}$ & $\mathfrak{su}(2)_4^{\boxtimes 2}$ & $T^6/\mathbb{Z}_{3}$ & $\to\!\mathrm{Rep}(S_3)$ & $(36,0)$ & 0 \\
 & $\mathfrak{su}(2)_4^{\boxtimes 2}$ & $T^6/\mathbb{Z}_{3}\times \mathbb{Z}_{3}$ & $\to\!\mathrm{Rep}(S_3)$ & $(84,0)$ & 0 \\
 & $\mathfrak{su}(2)_4^{\boxtimes 2} \boxtimes \mathrm{Rep}(A_4)^{(a)\boxtimes 2}$ & $T^6/\mathbb{Z}_{3}\times \mathbb{Z}_{6}$ & $\to\!\mathrm{Rep}(S_3)$ & $(73,1)$ & 1 \\
 & $\mathfrak{su}(2)_4^{\boxtimes 2} \boxtimes \mathrm{Rep}(A_4)^{(a)\boxtimes 2}$ & $T^6/\mathbb{Z}_{6}\text{-I}$ & $\to\!\mathrm{Rep}(S_3)$ & $(29,5)$ & 1 \\
 & $\mathfrak{su}(2)_4^{\boxtimes 2} \boxtimes \mathrm{Rep}(A_4)^{(a)}$ & $T^6/\mathbb{Z}_{6}\text{-II}$ & $\to\!\mathrm{Rep}(S_3)$ & $(35,11)$ & 5 \\
\rule{0pt}{2.3ex}$(4)^{2}(2)^{2}(1)^{2}$ & $\mathfrak{su}(2)_4^{\boxtimes 2} \boxtimes \mathrm{TY}_4$ & $T^6/\mathbb{Z}_{2}\times \mathbb{Z}_{2}$ & $\to\!\mathrm{Rep}(S_3)$ & $(51,3)$ & 3 \\
 & $\mathfrak{su}(2)_4^{\boxtimes 2} \boxtimes \mathrm{TY}_4 \boxtimes \mathrm{Rep}(A_4)^{(a)\boxtimes 2}$ & $T^6/\mathbb{Z}_{2}\times \mathbb{Z}_{6}$ & $\to\!\mathrm{Rep}(S_3)$ & $(51,3)$ & 1 \\
 & $\mathfrak{su}(2)_4^{\boxtimes 2} \boxtimes \mathrm{TY}_4 \boxtimes \mathrm{Rep}(A_4)^{(a)}$ & $T^6/\mathbb{Z}_{6}\text{-II}$ & $\to\!\mathrm{Rep}(S_3)$ & $(35,11)$ & 3 \\
\rule{0pt}{2.3ex}$(4)(2)^{4}(1)$ & $\mathfrak{su}(2)_4 \boxtimes I_{4}$ & $T^6/\mathbb{Z}_{2}\times \mathbb{Z}_{2}$ & $\to\!\mathrm{Rep}(S_3)$ & $(51,3)$ & 3 \\
 & $\mathfrak{su}(2)_4 \boxtimes I_{4} \boxtimes \mathcal{D}^{(b)\boxtimes 2}$ & $T^6/\mathbb{Z}_{2}\times \mathbb{Z}_{4}$ & $\to\!\mathrm{Rep}(S_3)$ & $(61,1)$ & 1 \\
 & $\mathfrak{su}(2)_4 \boxtimes I_{4} \boxtimes \mathcal{D}^{(b)\boxtimes 2}$ & $T^6/\mathbb{Z}_{4}$ & $\to\!\mathrm{Rep}(S_3)$ & $(31,7)$ & 1 \\
\rule{0pt}{2.3ex}$(4)(2)^{2}(1)^{4}$ & $\mathfrak{su}(2)_4 \boxtimes \mathrm{TY}_4 \boxtimes \mathrm{Rep}(A_4)^{(a)}$ & $T^6/\mathbb{Z}_{6}\text{-II}$ & $\to\!\mathrm{Rep}(S_3)$ & $(35,11)$ & 3 \\
\end{longtable}
\endgroup

\bibliographystyle{Jhep}
\bibliography{refs}

\end{document}